%% file: main.tex
\PassOptionsToPackage{monochrome}{xcolor}
\documentclass[12pt,letterpaper]{article}
\usepackage{graphicx}
\usepackage{etoolbox}
\makeatletter
\@ifundefined{ifGread@transgroup}{
  \patchcmd{\Gread@@pdftex}{\pdfximage}
    {\pdfximage attr {/Group << /S /Transparency /I false /K false >>}}
    {}{\PackageError{weak-signals}{Unable to set the PDF figure transparency group}{}}
}{}
\makeatother
\graphicspath{{figure/}}
\usepackage{amsthm}
\usepackage{amssymb}
\usepackage{mathrsfs}
\usepackage{amsfonts}
\usepackage{amsmath}
\usepackage[onehalfspacing]{setspace}
\usepackage[margin=1.5in]{geometry}
\usepackage[comma]{natbib}
\usepackage{rotating}
\usepackage{float}
\usepackage{placeins}
\usepackage{needspace}
\usepackage[labelformat=simple]{subcaption}

\usepackage{multirow}
\usepackage{mathtools}
\usepackage[para,online,flushleft]{threeparttable}

\usepackage{titlesec}
\titleformat{\section}
  {\normalfont\large\bfseries}{\thesection}{1em}{}

\titleformat{\subsection}
  {\normalfont\normalsize\bfseries}{\thesubsection}{1em}{}


\usepackage{amsthm}
\usepackage{epsfig,lscape,rotate}
\usepackage{graphicx}
\usepackage{amsmath}
\usepackage{lscape}
\usepackage{rotating}
\usepackage{amssymb}
\usepackage{amsfonts}
\usepackage{mathrsfs}
\usepackage{natbib}
\usepackage{enumerate}
\usepackage{multirow}
\usepackage{array}
\usepackage{fullpage}
\usepackage{ifthen,latexsym,syntonly}
\usepackage[usenames]{color}
\makeatletter
\let\HigherOrderSetColor\set@color
\let\HigherOrderResetColor\reset@color
\newcommand{\HigherOrderRevision}[1]{{\let\set@color\HigherOrderSetColor
  \let\reset@color\HigherOrderResetColor
  {\color{red}#1}}}
\let\SparseExpectedSetColor\set@color
\let\SparseExpectedResetColor\reset@color
\newcommand{\SparseExpectedRevision}[1]{{\let\set@color\SparseExpectedSetColor
  \let\reset@color\SparseExpectedResetColor
  \hypersetup{linkcolor=SparseExpectedBlue,citecolor=SparseExpectedBlue,urlcolor=SparseExpectedBlue}{\color{SparseExpectedBlue}#1}}}
\let\SparseExpectedPlainStyle\ps@plain
\def\ps@plain{\SparseExpectedPlainStyle
  \def\@oddfoot{\reset@font\hfil{\let\set@color\SparseExpectedSetColor
    \let\reset@color\SparseExpectedResetColor
    {\color{black}\thepage}}\hfil}\let\@evenfoot\@oddfoot}
\AtBeginDocument{\pagestyle{plain}}
\makeatother
\usepackage{tabularx}

\usepackage{xr}
\makeatletter
\let\SavedExternalBibcite\bibcite
\let\bibcite\@gobbletwo
\let\bibcite\SavedExternalBibcite
\makeatother

\RequirePackage[colorlinks,citecolor=blue,linkcolor=blue,urlcolor=blue,filecolor=blue]{hyperref}
\usepackage{multirow}
\usepackage{booktabs}
\usepackage[labelformat=simple]{subcaption}

\usepackage{xr}

\newcommand{\norm}[1]{\left\lVert#1\right\rVert}

\usepackage[dvipsnames]{xcolor}
\definecolor{SparseExpectedBlue}{RGB}{0,90,200}
\definecolor{ResponseReviewColor}{RGB}{180,85,0}
\makeatletter
\newcommand{\ResponseReview}[1]{{\let\set@color\SparseExpectedSetColor
  \let\reset@color\SparseExpectedResetColor
  \hypersetup{linkcolor=ResponseReviewColor,citecolor=ResponseReviewColor,urlcolor=ResponseReviewColor}\leavevmode{\color{ResponseReviewColor}#1}}}
\makeatother
\definecolor{RobustnessRevisionGreen}{RGB}{0,128,0}
\makeatletter
\newcommand{\RobustnessRevision}[1]{{\let\set@color\SparseExpectedSetColor
  \let\reset@color\SparseExpectedResetColor
  \hypersetup{linkcolor=RobustnessRevisionGreen,citecolor=RobustnessRevisionGreen,urlcolor=RobustnessRevisionGreen}\leavevmode{\color{RobustnessRevisionGreen}#1}}}
\makeatother
\definecolor{IidAssumptionRevisionPurple}{RGB}{140,45,150}
\makeatletter
\newcommand{\IidAssumptionRevision}[1]{{\let\set@color\SparseExpectedSetColor
  \let\reset@color\SparseExpectedResetColor
  \hypersetup{linkcolor=IidAssumptionRevisionPurple,citecolor=IidAssumptionRevisionPurple,urlcolor=IidAssumptionRevisionPurple}\leavevmode{\color{IidAssumptionRevisionPurple}#1}}}
\makeatother
\definecolor{QRatePurple}{RGB}{140,45,150}
\makeatletter
\newcommand{\QRateRevision}[1]{{\let\set@color\SparseExpectedSetColor
  \let\reset@color\SparseExpectedResetColor
  {\color{QRatePurple}#1}}}
\let\QRateFootnoteRule\footnoterule
\renewcommand{\footnoterule}{{\let\set@color\SparseExpectedSetColor
  \let\reset@color\SparseExpectedResetColor
  {\color{black}\QRateFootnoteRule}}}
\makeatother
\usepackage{pdfcolfoot}
\input{revision_colors}
\newcommand{\Review}[1]{{\color{REVIEWcol}#1}}
\newcommand{\ProofFix}[1]{{\color{PROOFcol}#1}}
\newcommand{\Academic}[1]{{\color{STYLEcol}#1}}
\AtBeginDocument{\pdfstringdefDisableCommands{\def\Academic#1{#1}}}
\AtBeginDocument{\pdfstringdefDisableCommands{\def\ProofFix#1{#1}}}
\AtBeginDocument{\pdfstringdefDisableCommands{\def\Review#1{#1}}}

\DeclareMathOperator*{\argmin}{arg\,min}

\newtheorem{theorem}{Theorem}

\newtheorem{corollary}{Corollary}

\newtheorem{definition}{Definition}

\newtheorem{assumption}{Assumption}
\newcounter{covtrace}
\newcommand{\CovTrace}[1]{\refstepcounter{covtrace}\label{#1}(\arabic{covtrace})}
\newtheorem{proposition}{Proposition}

\newtheorem*{example*}{Example}

\def\R {\mathbb R}
\def\E {\mathbb E}
\newcommand{\pto}{\overset{\mathrm{P}}{\longrightarrow}}   \newcommand{\dto}{\overset{\mathrm{d}}{\longrightarrow}}   \def\A {A}
\def\y {y}
\def\x {x}
\def\v {v}
\def\h {h}
\def\g {g}

\def\X {X}
\def\be {\beta}
\def \w {w}
\def\Z {Z}
\def\z {z}

\def\ep {{\varepsilon}}

\def \I {\mathbb{I}}

\input{pagination}
\makeatletter
\renewcommand{\pagination@statementstart}{\@clubpenalty\@M
  \let\label\pagination@statementlabel
}
\makeatother
\makeatletter
\AddToHook{cmd/color/before}{\ifvmode\if@nobreak\leavevmode\fi\fi}
\makeatother
\usepackage{xr}
\makeatletter

\newcommand*{\addFileDependency}[1]{\typeout{(#1)}\@addtofilelist{#1}
\IfFileExists{#1}{}{\typeout{No file #1.}}
}\makeatother

\newcommand{\Empirical}[1]{{\color{EMPcol}#1}}
\AtBeginDocument{\pdfstringdefDisableCommands{\def\Empirical#1{#1}}}

\AtBeginDocument{\pdfstringdefDisableCommands{}}

\newcommand{\OLS}[1]{{\color{OLScol}#1}}
\AtBeginDocument{\pdfstringdefDisableCommands{\def\OLS#1{#1}}}

\definecolor{GreenRevision}{RGB}{0,128,0}
\newcommand{\NewRevision}[1]{{\color{GreenRevision}#1}}
\newcommand{\FinalRevision}[1]{{\color[RGB]{180,90,0}#1}}
\input{accepted_revision_colors}
\newcommand{\PresubRevision}[1]{{\color{red}#1}}
\newcommand{\PassTwoRevision}[1]{{\color[RGB]{0,128,0}#1}}
\newcommand{\MustFixRevision}[1]{{\color[RGB]{200,0,120}#1}}
\definecolor{CovAdjRevisionTeal}{RGB}{0,130,130}
\makeatletter
\newcommand{\CovAdjRevision}[1]{{\let\set@color\SparseExpectedSetColor
  \let\reset@color\SparseExpectedResetColor
  \hypersetup{linkcolor=CovAdjRevisionTeal,citecolor=CovAdjRevisionTeal,urlcolor=CovAdjRevisionTeal}\leavevmode{\color{CovAdjRevisionTeal}#1}}}
\makeatother
\makeatletter
\AtBeginDocument{\def\Hy@colorlink#1{\begingroup
    \let\set@color\SparseExpectedSetColor
    \let\reset@color\SparseExpectedResetColor
    \begingroup
    \color{blue}}\def\Hy@endcolorlink{\endgroup\endgroup}}
\makeatother
\renewcommand{\HigherOrderRevision}[1]{{\color{black}#1}}
\renewcommand{\SparseExpectedRevision}[1]{{\color{black}#1}}
\renewcommand{\ResponseReview}[1]{{\leavevmode\color{black}#1}}
\renewcommand{\RobustnessRevision}[1]{{\leavevmode\color{black}#1}}
\renewcommand{\IidAssumptionRevision}[1]{{\leavevmode\color{black}#1}}
\renewcommand{\QRateRevision}[1]{{\color{black}#1}}
\renewcommand{\CovAdjRevision}[1]{{\leavevmode\color{black}#1}}
\makeatletter
\newcommand{\CovariateSpecRevision}[1]{{\let\set@color\SparseExpectedSetColor
  \let\reset@color\SparseExpectedResetColor
  \leavevmode{\color{black}#1}}}
\makeatother
\makeatletter
\newcommand{\DistributionRevision}[1]{{\let\set@color\SparseExpectedSetColor
  \let\reset@color\SparseExpectedResetColor
  \leavevmode{\color{black}#1}}}
\makeatother
\makeatletter
\newcommand{\ShrinkageRevision}[1]{{\let\set@color\SparseExpectedSetColor
  \let\reset@color\SparseExpectedResetColor
  \leavevmode{\color{black}#1}}}
\makeatother
\colorlet{red}{black}
\makeatletter
\newcommand{\SubmissionReview}[1]{{\let\set@color\SparseExpectedSetColor
  \let\reset@color\SparseExpectedResetColor
  \leavevmode{\color{black}#1}}}
\makeatother
\makeatletter
\newcommand{\IdentitySimRevision}[1]{{\let\set@color\SparseExpectedSetColor
  \let\reset@color\SparseExpectedResetColor
  \leavevmode{\color{black}#1}}}
\makeatother
\begin{document}
\begingroup
\colorlet{RevisionColor}{black}
\colorlet{GreenRevision}{black}
\colorlet{XIUcol}{black}
\colorlet{SLIMcol}{black}
\colorlet{REVcol}{black}
\colorlet{DAYcol}{black}
\colorlet{REVIEWcol}{black}
\colorlet{PROOFcol}{black}
\colorlet{STYLEcol}{black}
\colorlet{EMPcol}{black}
\colorlet{DPLcol}{black}
\colorlet{OLScol}{black}
\colorlet{Purple}{black}
\colorlet{Change}{black}
\colorlet{ChangeQuote}{black}
\renewcommand{\FinalRevision}[1]{{\color{black}#1}}
\color{black}

\title{Can Machines Learn Weak Signals?\thanks{
We thank the editor, anonymous referees, Denis Chetverikov, \PassTwoRevision{Gustavo Freire}, \PresubRevision{Ulrich M{\"u}ller, Mikkel Plagborg-M{\o}ller}, Alberto Quaini, and Pragya Sur for helpful comments and discussions. 
We also thank seminar participants at Aarhus University, Bates White LLC, the Chinese University of Hong Kong, the City University of Hong Kong, Duke University, Fudan University, Harvard University, MIT, New York University, Peking University, Tsinghua University, the University of California, Riverside, Wuhan University, and Yale University. Additionally, we thank participants at the Applied Machine Learning, Economics, and Data Science Webinar; the \PresubRevision{Econometric Society} Asian Meeting in China; the \PresubRevision{Econometric Society} North American Winter Meeting; EDHEC Speaker Series ``The Future of Finance''; the ESIF Economics and AI+ML Meeting; the fifth International Workshop in Financial Econometrics; the International Conference on Quantitative Finance and Financial Econometrics; the Ninth PKU-NUS Annual International Conference on Quantitative Finance and Economics; the Second Joint Conference on Statistics and Data Science in China; the SoFiE Annual Conference; the Stevanovich Center Conference on Big Data and Machine Learning in Econometrics, Finance, and Statistics; the Triangle Econometrics Conference; and the Young Econometricians in Asia-Pacific Annual Meeting.
}}

\author{
Zhouyu Shen\thanks{Address: No. 5 Yiheyuan Road, Beijing 100871, CHN. Email:
\texttt{shenzhouyu@gsm.pku.edu.cn}.} \\ \footnotesize  Guanghua School of Management   \\ \footnotesize Peking University
\and Dacheng Xiu\thanks{Address: 5807 S Woodlawn Avenue, Chicago, IL 60637, USA. Email:
\texttt{dacheng.xiu@chicagobooth.edu}.} \\  \footnotesize  Booth School of Business \\ \footnotesize  University of Chicago and NBER
}

\date{}

\maketitle

\begin{abstract}
\setstretch{1}

In high-dimensional regressions with weak signals, appropriately tuned Ridge reduces expected prediction error relative to the zero predictor, whereas optimally tuned Lasso asymptotically matches it. In randomized experiments, covariate adjustment translates this advantage into higher-order gains in treatment effect precision and local power. In simulations, random forests outperform boosted trees, and neural networks with $\ell_2$ regularization are superior to those with $\ell_1$. These comparisons illustrate how suitable shrinkage helps even complex models learn weak signals. Our empirical analysis suggests that the weakness of signals, not necessarily the absence of sparsity, may be Lasso's major limitation in economic applications.\par\medskip

\end{abstract}

\section{Introduction}

In regression analysis, covariates with non-zero coefficients are identified as true signals, while those with zero coefficients are considered false signals.
In a population model, this distinction is clear-cut, resembling a
``black and white'' scenario.
However, in finite samples, the presence of minuscule non-zero coefficients introduces a ``gray'' area, blurring the boundary between true and false signals.\footnote{
The comparison of regression coefficients' magnitudes is meaningful only when predictor variables are normalized, an assumption implicitly adopted in the subsequent discussion.
}  This gray area represents weak signals---covariates that, individually, exert negligible influence on the outcome variable.

Understanding weak signals is important for economic and financial analysis, where regressions are used both to predict outcomes and to support causal inference. These regressions can have limited explanatory power.
\Revision{Figure~\ref{journal_R2} presents reported $R^2$ values from selected economics and finance journals in 2022--2025. About one-fifth of the values in economics and one-quarter in finance are at or below 5\%. Among finance papers using or analyzing machine-learning methods, the median reported $R^2$ is 7.8\%, compared with 21\% for the full finance sample.} \SubmissionReview{The frequency of low reported $R^2$ motivates our interest in settings where the covariates jointly explain little of the variation in the outcome.}

\Revision{The decision to incorporate weak signals into a regression model carries the risk of overfitting, potentially undermining predictive accuracy.
Overfitting arises when the increased variance from estimating the coefficients of additional covariates outweighs the bias reduction gained from their inclusion.
This trade-off becomes even more pronounced in high-dimensional settings,
where the limited sample size relative to the number of covariates amplifies prediction errors.}

\Revision{Machine-learning methods use regularization through shrinkage, variable selection, and dimension reduction to mitigate overfitting and improve prediction, particularly when signals are strong. Figure~\ref{fig:ml_methods} documents the use of machine-learning methods in the collected sample. The share of papers \SubmissionReview{that use or analyze} at least one listed method increases from 6\% in 2022 to 11\% in 2025. Lasso, which uses an $\ell_1$ penalty, is the most common listed method, appearing in 125 papers. By contrast, Ridge, which uses an $\ell_2$ penalty, appears in only 17 papers.}\footnote{{Online Appendix~\ref{app:journal_survey} describes the data collection and construction of Figures~\ref{journal_R2} and~\ref{fig:ml_methods}.}}

\Revision{A pivotal question emerges, however: can machines learn weak signals, or in other words, can they surpass the naive zero predictor, which disregards all covariates and always predicts zero? Surpassing this passive baseline indicates that a method has successfully extracted valuable signals; failing to exceed it highlights a limitation in its learning capacity. Our theoretical analysis compares Ridge and Lasso with the zero predictor; our simulations and empirical applications extend the comparison to other machine-learning methods.}

\begin{figure}[!htbp]
    \centering
    \setlength{\abovecaptionskip}{0pt}
    \setlength{\belowcaptionskip}{2pt}
    \caption{Histograms of $R^2$s in Selected Economics and Finance Journals\label{journal_R2}}
    \includegraphics[width=\textwidth]{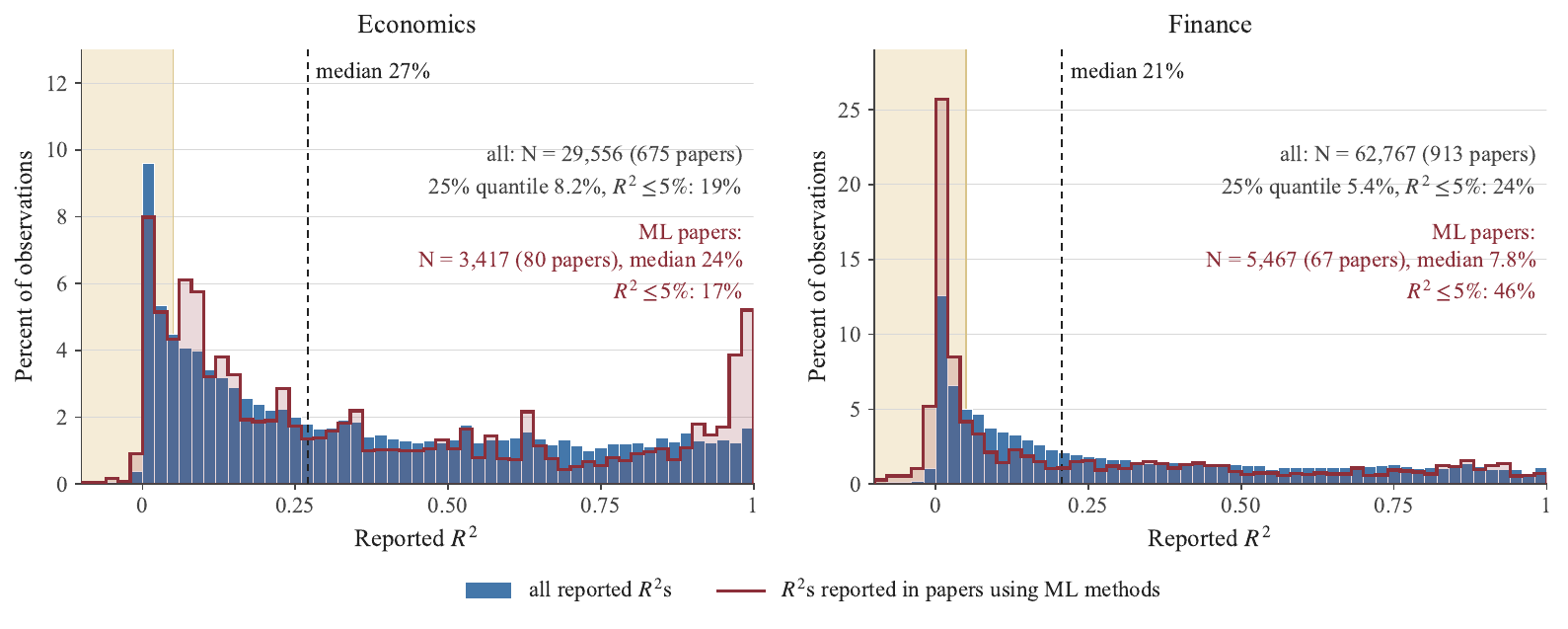}
    \par\smallskip
    {\leftskip=0pt\rightskip=0pt\parfillskip=0pt plus 1fil \footnotesize {Note: Filled histograms show the full sample of $R^2$ values; outlined histograms show values from papers that apply or analyze machine-learning methods, including their other models. Shading marks $R^2\leq5\%$, and dashed lines mark medians of the filled distributions.}\par}
    \par\addvspace{\floatsep}
    \nextfloat
    \caption{Machine Learning Methods in Selected Economics and Finance Journals\label{fig:ml_methods}}
    \includegraphics[width=\textwidth]{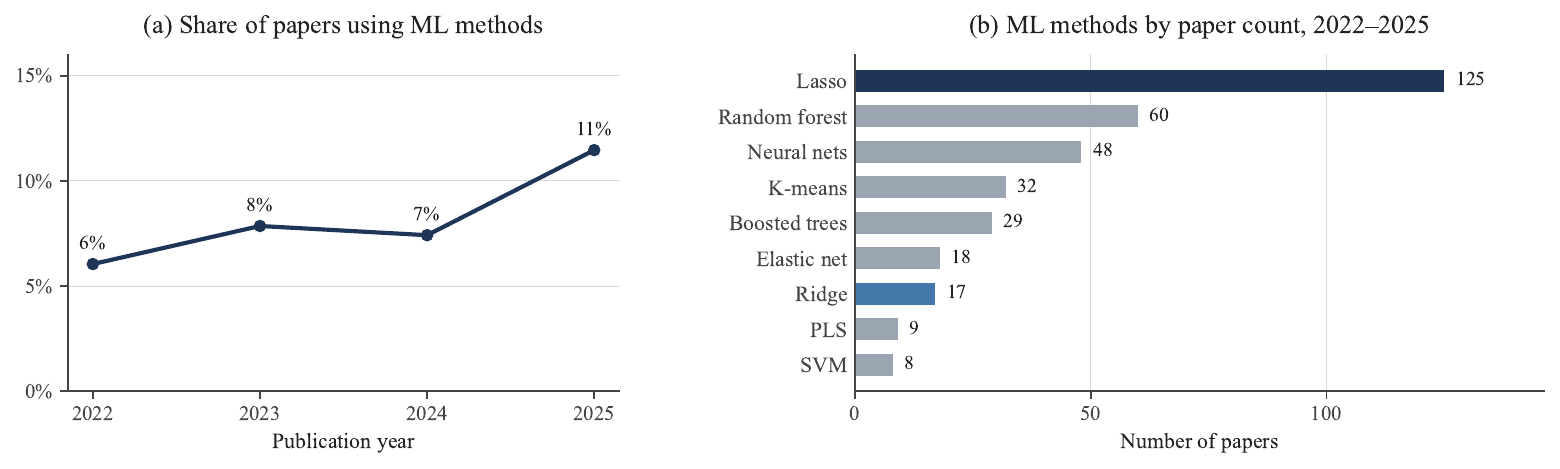}
    \par\smallskip
    {\leftskip=0pt\rightskip=0pt\parfillskip=0pt plus 1fil \footnotesize {Note: Panel (a) shows the annual share of papers with available full text that apply or analyze at least one listed method. Panel (b) counts papers by method; a paper may appear in several categories.}\par}
\end{figure}

{ \Revision{In scenarios with sufficiently strong signals, both Lasso and Ridge are expected to outperform zero by capturing at least some of these signals, so a precise definition of ``weak'' signals is crucial at the outset: it prevents trivial comparisons akin to strong-signal cases and ensures practical relevance to finite sample scenarios in economics and finance. We characterize a weak signal scenario as one in which the zero predictor achieves the minimal Bayes prediction risk asymptotically.} This setting encompasses a wide class of data generating processes (DGPs) and approximates a finite sample reality in which zero serves as a competitive benchmark. Throughout, we treat the coefficient vector as randomly drawn from a prior distribution; the Bayes prediction risk of a predictor is its mean-squared prediction error, net of the irreducible noise, averaged over both the data and this prior, and the Bayes-optimal predictor attains the smallest such risk. Defining signal weakness through the asymptotic Bayes optimality of the zero predictor formalizes a simple idea: to first order, no method can outperform one that ignores the covariates altogether, so any meaningful comparison among methods must take place at a higher order.}

In the defined weak signal scenarios, conventional error-bound analyses are insufficient in distinguishing the performance of different predictors. Considering the optimal Lasso and Ridge---each tuned to minimize prediction error---both can perform no worse than the zero predictor. Intuitively, as the tuning parameters for Ridge and Lasso approach infinity, Ridge converges to zero, while Lasso effectively becomes equivalent to zero. Consequently, all three predictors---optimal Lasso, optimal Ridge, and zero---can achieve the optimal Bayes prediction error, making them indistinguishable \Revision{at leading order}.

{\Academic{However, our higher-order analysis shows that appropriately tuned Ridge improves on zero in expected prediction error, whereas optimally tuned Lasso asymptotically matches zero.} \Revision{These results highlight the importance of how regularization controls estimation noise. \ShrinkageRevision{Lasso uses one penalty both to select predictors and to shrink the coefficients it retains. A high penalty can exclude a predictor with a weak but genuine effect. Lowering the penalty makes that predictor easier to retain, but can give too much weight to predictors that look strong by chance. Ridge can shrink those large estimates more heavily while still allowing a weak signal to contribute to the forecast.}}}

{\Revision{We establish the Ridge comparison using random matrix theory, requiring only finite fourth moments of the underlying \PresubRevision{i.i.d.\ }design entries and accommodating correlated covariates and errors. We also identify the signal-strength boundary at which the relative prediction error has a nondegenerate Gaussian limit.} \NewRevision{Ridge's expected improvement persists across this boundary, even when its realized relative error does not concentrate.} \Revision{For Lasso, we use the Convex Gaussian Minimax Theorem (CGMT) to characterize how relative prediction error varies with regularization.} \NewRevision{To address the sparsity restriction imposed by this argument, {we also compare expected prediction errors under greater sparsity in a more restrictive Gaussian setting.} As long as signals are sufficiently weak relative to sparsity, the contrast between Ridge and Lasso persists even when the DGP has only one nonzero coefficient on average.}}

\Revision{We also show that cross-validation (CV) can select Ridge's optimal tuning parameter even when signals are weak. Moreover, the out-of-sample $R^2$ from the optimal Ridge proves a relevant indicator of the signal-to-noise ratio in the DGP, despite a notable gap between its asymptotic limit and the population $R^2$. We also extend the framework to models with a mix of signal strengths, in which a benchmark model contains potentially strong signals. Applying Ridge to the ordinary least squares (OLS) residuals---purged of the benchmark covariates' impact---enhances predictive performance relative to the baseline OLS predictor that ignores the remaining weak signals, consistent with our earlier findings.}

\begingroup\widowpenalty=10000
\Revision{Finally, we study a model of a randomized experiment to illustrate how predictive performance can affect causal inference. We predict outcomes using pretreatment covariates and subtract these predictions before estimating treatment effects, while retaining baseline controls in the treatment regression. We establish a direct relation between prediction error and the asymptotic variance of treatment-effect estimates. Lower prediction error also increases the power to detect treatment effects close to the null, with the leading power gain proportional to the reduction in prediction error. Thus, the choice of regularization can affect estimation precision and statistical power even when the additional covariates have little predictive content.}\par
\endgroup

\SubmissionReview{In the baseline low-$R^2$ simulations, Ridge improves on zero on average, whereas Lasso does not. This predictive advantage carries over to simulated randomized experiments, where adjustment with Ridge gives greater power to detect small treatment effects than adjustment with Lasso. Among the tree methods, Random Forest (RF) improves on zero in most weak-signal replications, while Gradient Boosted Regression Trees (GBRT) generally do worse than zero. A neural network (NN) with an $\ell_2$ penalty also improves on zero in most replications and predicts better than the same architecture with an $\ell_1$ penalty. These results suggest that even complex models can learn weak signals when the form of shrinkage is well chosen.}

\Empirical{Our empirical analysis covers two applications each in finance, macroeconomics, and microeconomics. We study the market equity premium, individual stock returns, industrial production, cross-country growth, crime rates, and a randomized information experiment. The first five applications compare prediction methods. \SubmissionReview{In the randomized experiment, Ridge predicts better than Lasso and yields smaller mean standard errors for both treatment effects.}}

\Revision{The relevance of weak signals in datasets is contingent on the choice of benchmark models. For instance, comparisons with simple benchmarks suggest weak signals in several datasets. Further benchmarking against economically relevant covariates points to weak incremental signals, making these applications particularly well-suited for illustrating our asymptotic theory. \SubmissionReview{For the market equity premium, cross-country growth, and crime, the reported out-of-sample $R^2$ is positive for Ridge and negative for Lasso against the same benchmark in each application.}}
{\Revision{Based on their empirical analysis of economic datasets, \PresubCitation{\citet{Giannone:2021}} argue that sparsity may be an illusion. Our collective theoretical and empirical evidence points to signal weakness as a key factor in Lasso's underperformance. Ridge can outperform Lasso even when most coefficients are zero, provided the nonzero signals are sufficiently weak. Their comparative performance therefore does not, by itself, reveal the sparsity of the underlying DGP.}}

{\Revision{In light of our findings, a cautious approach to using Lasso in economic and financial contexts is warranted \MustFixRevision{when incremental signals are weak}. \SubmissionReview{When Lasso fails to improve on a benchmark out of sample, we recommend comparing Ridge with the same benchmark before concluding that the additional predictors have little predictive value.} This conclusion is corroborated by the work of \PresubCitation{\citet{Giannone:2021}}, whose empirical analysis also leads them to recommend caution with Lasso.} Our study further complements \cite{Muller:2024}, who highlight sparsity-based estimators' lack of invariance to reparametrization and their sensitivity to normalizations that are otherwise innocuous to OLS.}

Our paper is closely related to the literature on the theoretical performance of Ridge and Lasso, with two main threads being particularly relevant. The first focuses on error-bound analysis. \PassTwoRevision{For Ridge, introduced by \citet{Hoerl:1970}, prediction-error bounds depend on the eigen-structure of the design matrix (see, e.g., \citealp{Bartlett:2023}).} For Lasso, the prediction error vanishes if
$s\log p/n \to 0$, where
$s$ is the number of non-zero parameters (see, e.g., \cite{wainwright2019high}).
However, we consider an asymptotic setting where these error bounds fail to distinguish Ridge and Lasso from the zero predictor, as their leading-order prediction errors are identical. This motivates a more granular, higher-order analysis of prediction errors.

{ The second, more recent strand of research focuses on determining the precise probability limit of the prediction error for Ridge and Lasso.\footnote{Precise error analysis has also illuminated other methods: \PresubRevision{minimum $\ell_1$-norm interpolation and boosting in high-dimensional classification} (\citet{tengyuan:2022}), cross-validation for Lasso (\citet{Montanari:cv}), minimum $\ell_2$-norm interpolation and \PresubRevision{the double-descent phenomenon in linear and random-features models} (\citet{Montanari:2022}), and the false discovery rate of the Lasso path (\citet{Weijie:2017}).} \citet{Bayati:2012} employ approximate message passing algorithms to link them with Lasso and derive its error limit. Alternatively, \citet{pmlr-v40-Thrampoulidis15} use the CGMT to simplify Lasso's optimization problem, enabling precise error derivation. For Ridge, \citet{LeeDicker:2016} provides analogous insights into its prediction error. However, these precise error analyses often rely on stringent parametric assumptions, such as}
design matrices with \PresubRevision{i.i.d.\ }Gaussian entries.
Some recent work has also relaxed aspects of these benchmark assumptions. \citet{weiyuting:2023}, for example, extend the CGMT framework for Lasso to correlated Gaussian designs and analyze the distributional properties of the debiased Lasso. In a similar vein, \Revision{\citet{Dobriban:2015} use random matrix theory to derive first-order limits for Ridge's prediction risk with independent observations and correlated, non-Gaussian covariates.} {\citet{Arian:2020} use higher-order expansions of limiting estimation error to compare \HigherOrderRevision{optimally tuned} Ridge, Lasso, and other bridge estimators in low signal-to-noise settings. Their expansions follow a proportional-dimensional limit with fixed signal strength and sparsity. Our analysis allows signal strength, sparsity, and tuning to vary jointly with sample size. As signals weaken, the prediction-error difference between Ridge and zero shrinks. We characterize \HigherOrderRevision{how the magnitude and sign of the expected prediction-error difference depend on the choice of tuning parameter}, as well as how the realized difference varies across samples.}

{\label{intro:broader_lessons}Higher-order analysis refines comparisons of estimators and tests beyond first-order approximations (e.g., \citealp{Rothenberg:1984}; \citealp{NeweySmith:2004}). \MustFixRevision{In debiased machine learning, \citet{Velez:2026crossfitting} uses second-order bias and mean squared error to study cross-fitting choices. Our analysis examines how the choice of prediction method affects treatment-effect precision and local power in randomized experiments.}}

\Revision{This paper is organized as follows. {Section~\ref{Sec_Theory} presents our main theoretical results.} Section~\ref{Sec_simulation} presents simulation evidence for these results and comparisons with nonlinear methods. Section~\ref{Sec_empics} presents the empirical applications. The appendix contains proofs of the main results. \NewRevision{An Online Appendix provides tuning details, supplemental simulations, additional theoretical results, and supporting proofs.}}

{\bf Notation:} For any $x\in \R$, we refer to $\max(x,0)$ as $x_+$. For any vector $\x$, $\|\x\|_0$, $\|\x\|_1$, $\|\x\|$ and $\|\x\|_{\infty}$ represent its $\ell_0$, $\ell_1$, $\ell_2$ and $\ell_{\infty}$ norms, respectively. For a real matrix $\A$,
we use  $\left\Vert \A\right\Vert $ and $\left\Vert \A\right\Vert _{\mathrm{F}}$ to
denote its
spectral norm (or $\ell_{2}$ norm), and the Frobenius norm, that is, $\sqrt{\lambda _{\max }({\A}^{\top}\A)}$, and $\sqrt{\mathrm{Tr}(\A^{\top}\A)}
$, respectively.
In the case where $\A$ is a $p\times p$ matrix,
$\lambda_i(\A)$ denotes its $i$-th largest eigenvalue, for $1\leq i\leq p$. We use the notation $x_n\lesssim y_n$ when there exists a constant $C$ such that $x_n\le C y_n$ holds for sufficiently large $n$. Similarly, we use $x_n\lesssim_{\mathrm{P}} y_n$ to denote $x_n = O_{\mathrm P}(y_n)$.
 If $x_n\lesssim y_n$ and $y_n\lesssim x_n$, we write $x_n\asymp y_n$ for short. Similarly, we use $x_n\asymp_{\mathrm{P}} y_n$ if $x_n\lesssim_{\mathrm{P}} y_n$ and $y_n\lesssim_{\mathrm{P}} x_n$.

\section{Theoretical Results}\label{Sec_Theory}
\subsection{Model Setup}
We start with the following linear regression model:
\begin{align}
\y=\X\be_0+\ep,\label{dgp}
\end{align}
where $\y\in \R^{n}$, $\X\in \R^{n\times p}$, $\be_0\in  \R^{p}$ and $\ep\in \R^n$. Throughout our discussion, $X$, $\be_0$, and $\varepsilon$ are treated as random variables, mutually independent of one another. \Academic{Central to our analysis is the calculation of probability limits for prediction errors. To characterize these limits, we specify a prior distribution on the coefficients. This setting aligns with the literature on precise errors and connects our analysis of prediction error with Bayes risk.}

\Academic{We first study prediction in a high-dimensional regression setting with an increasing number of predictors, that is, $p\rightarrow\infty$.}\footnote{While \citet{DonohoJin:2004} and \citet{HallJin:2010} \PresubRevision{study the detection of rare and weak signals}, \Academic{our prediction analysis concerns} asymptotic settings where identifying nonzero coefficients is infeasible.}  In such a context, regularization techniques become not just relevant but often necessary. \NewRevision{Moreover, we characterize weak signals in our main framework by $\|\beta_0\|^2\asymp_{\mathrm P}\tau\to0$, where $\tau$ measures overall signal strength.}  The choice to use $\|{\beta}_0\|$  as the metric for characterizing weak signals is  due to its close relationship with the widely-adopted
$R^2$ metric in regression analysis, which provides a familiar and intuitive understanding of signal strength.
Our investigation then progresses to an asymptotic analysis under these two conditions. We will detail the specific requirements for $p$, $\tau$, and sample size $n$ after introducing the baseline predictor.

Now, we proceed to present the assumptions governing the DGP of $\X$:
\begin{assumption}\label{asp_X}
The covariates $\X\in\R^{n\times p}$ are generated as $\X=\Sigma^{1/2}_{1}\Z\Sigma^{1/2}_2$ for an $n\times p$ matrix $\Z$ with \PresubRevision{i.i.d.\ }mean-zero, variance-one entries with finite fourth moment, and deterministic $n\times n$ and $p\times p$ positive definite matrices $\Sigma_1$ and $\Sigma_2$.
In addition, there exist positive constants $c_1,C_1,c_2,C_2$ such that $c_1\le \lambda_{i}(\Sigma_1)\le C_1$, $i=1,2,\ldots,n$ and $c_2\le \lambda_{i}(\Sigma_2)\le C_2$, $i=1,2,\ldots,p$.
\end{assumption}
\ResponseReview{This assumption allows dependence across observations through $\Sigma_1$, whether cross-sectional or temporal, and correlation among predictors through $\Sigma_2$.}
 \Academic{The upper eigenvalue bounds control the strength of dependence, while the lower bounds keep the covariance matrices away from singularity. In assessing predictive performance, exact variable selection is not required: Lasso can achieve small prediction error even when strong dependence among covariates makes selecting the true variables difficult (see Sections~7.4--7.5 of \citet{wainwright2019high}).}

\Academic{\phantomsection\label{par:design_scope}Theorems~\ref{th:optimal}, \ref{th1_weak}, and \ref{th:} allow the non-Gaussian entries of $\Z$ specified in Assumption~\ref{asp_X}. \SparseExpectedRevision{Theorem~\ref{CV} assumes sub-Gaussian entries to control the cross-validation criterion uniformly over tuning parameters; Proposition~\ref{Rsqure} adopts the same assumption. The Lasso results impose Gaussian assumptions, enabling the CGMT argument in Theorem~\ref{th1_Lasso_weak} and direct calculations of conditional expectations in Proposition~\ref{pro:gaussian_expected}.}}

Next, we specify the assumption regarding $\ep$: \begin{assumption}\label{asp_ep} Let
$\ep=\Sigma^{1/2}_{\ep}\z$, where $\z$ comprises \PresubRevision{i.i.d.\ }variables with mean zero, variance one and finite fourth moment and $\Sigma_{\ep}$ is a positive definite matrix satisfying $c_{\ep}\le \lambda_i(\Sigma_{\ep})\le C_{\ep}$, $i=1,2,\dots,n$, for some fixed positive constants $c_{\ep}$ and $C_{\ep}$.
\end{assumption}

This  assumption allows for autocorrelations and heteroscedasticity. \Review{\Academic{For diagonal $\Sigma_{\varepsilon}$, these conditions require coordinate variances uniformly bounded above and away from zero.}}
\Academic{For serially correlated errors, the upper eigenvalue bound holds, for example, when $\varepsilon$ follows a stationary process with exponentially decaying autocorrelations.}

Under Assumptions~\ref{asp_X}--\ref{asp_ep}, it follows that
 $\norm{\X\be_0} \asymp_{\mathrm{P}} \sqrt{n}\norm{\be_0}$ and $\norm{\ep} \asymp_{\mathrm{P}} \sqrt{n}$. \Review{\Academic{These conditions ensure that the variance of each entry in $\X$ and $\varepsilon$ neither explodes nor vanishes asymptotically.}} \SubmissionReview{Under these bounds, the signal-to-noise ratio is of order $\norm{\be_0}^2$.}

Next, we impose an assumption that governs the properties of
$\be_0$:
\begin{assumption}\label{asp_beta}
{ Let $\mathcal{F}$ be the class of distributions of random variables of the form $q^{-1/2}b_1b_2$, where $b_1$ and $b_2$ are independent, $b_1$ follows a binomial distribution $B(1,q)$, and $b_2$ is sub-exponential with mean zero and variance \ResponseReview{$\sigma_\beta^2>0$}. We assume that the normalized coefficient vector $b_0=\sqrt{p\tau^{-1}}\beta_0$ has \PresubRevision{i.i.d.\ }entries drawn from some $F\in\mathcal{F}$. \PresubRevision{The distribution of $b_2$ does not depend on $n$; $F$ may vary with $n$ through $q$.}}
\end{assumption}

\Academic{Assumption~\ref{asp_beta} models the normalized regression coefficients as independent draws from a common prior distribution. \ResponseReview{The coefficient vector is drawn once and held fixed across observations. \SparseExpectedRevision{An independent prior does not rule out correlated contributions to the outcome through $\Sigma_2$.}}
The \PresubRevision{i.i.d.\ }assumption\footnote{\SparseExpectedRevision{Online Appendix Table~\ref{tab:robust}, Case VII, reports simulations with correlated regression coefficients.}} provides a transparent way to obtain the probability bounds needed for our analysis, while accommodating important classes of models.
\ResponseReview{In particular, our class generalizes the conditional Gaussian spike-and-slab prior used by \citet{Giannone:2021} to study sparsity in economic datasets, by allowing a mean-zero, sub-exponential slab distribution of unspecified form.}
With $q=1$ and $b_2$ drawn from $(1-\upsilon)\psi_0+\upsilon\psi_1$, one obtains the classical mixture of a spike ($\psi_0$) and a slab ($\psi_1$).
More extreme sparsity ($q\to0$) is captured through the component $q^{-1/2}b_1$, whose scaling keeps the variance of $q^{-1/2}b_1b_2$ finite and non-vanishing.
\NewRevision{When $\mathrm{P}(b_2=0)=0$, $q$ determines sparsity, with $pq$ nonzero coefficients on average. The normalization factor $\sqrt{p\tau^{-1}}$ ensures $\E\|\beta_0\|^2=\tau\sigma_\beta^2$.}
Under strong signals ($\tau=1$), small values of $q$ typically favor Lasso, while values near one favor Ridge.}

{ The assumptions justifying Ridge and Lasso in error-bound analysis are notably distinct: Lasso often requires the approximate sparsity condition and the restricted eigenvalue condition (see, e.g., \PresubCitation{\citet{belloni:2013}} and \citet{Peter:2009}), while the convergence rate of Ridge's prediction error hinges on intricate conditions on the eigenvalue structure of the design matrix, as discussed in \cite{Bartlett:2023}. \NewRevision{Our probability-limit analysis compares Ridge and Lasso within a common asymptotic framework, with the Lasso result requiring Gaussian covariates and a stronger rate restriction.}}

\subsection{Predictors}

\Academic{We consider linear predictors of the form
\[
\hat{y}^{\text{new}}=(x^{\text{new}})^\top\hat{\be},
\]
where $x^{\text{new}}$ is a new covariate vector and $\hat{\be}$ is estimated from the training sample.}

{ \SparseExpectedRevision{When signal strength vanishes, $\tau\to0$, we use the zero predictor as a benchmark. The zero estimator is consistent under squared $\ell_2$ loss because its estimation error is $\norm{\be_0}^2\pto0$.} The zero predictor serves as a passive benchmark under which no learning occurs; any predictor that surpasses it must have identified and leveraged some signals, so the question of whether machines can learn weak signals amounts to whether they can outperform zero.}

\FinalRevision{For a tuning parameter $\lambda_n>0$, define the Ridge and Lasso penalty functions by}
\begin{equation}\label{eqn:penalties}
\FinalRevision{\mathcal J_r(\be;\lambda_n):=\frac{p\lambda_n}{n}\|\be\|^2,
\qquad
\mathcal J_l(\be;\lambda_n):=\frac{\lambda_n}{\sqrt n}\|\be\|_1.}
\end{equation}
\FinalRevision{The factors $p/n$ and $1/\sqrt{n}$ specify the normalization of $\lambda_n$, which may be chosen separately for each method.} \FinalRevision{The corresponding estimators are}
\begin{equation}\label{eqn:estimators}
\FinalRevision{\hat{\be}_A(\lambda_n):=\argmin_{\be}\left\{\frac1n\|\y-\X\be\|^2+\mathcal J_A(\be;\lambda_n)\right\},\qquad A\in\{r,l\}.}
\end{equation}

{\Academic{At zero penalty, we use the minimum-$\ell_2$-norm least-squares estimator}
\begin{align}\label{mininorm}
\hat{\be}_r(0):=\X^{\dagger}\y,
\end{align}
where $\X^{\dagger}$ is the Moore--Penrose inverse. When $p\le n$ and $\X$ has full column rank, this is OLS; when $p>n$ and $\X$ has full row rank, it is equivalently the minimum-$\ell_2$-norm interpolator $\argmin_{\be}\{\|\be\|:\X\be=\y\}$, as noted by \citet{Bartlett:linear}.}

\subsection{Bayes Risk}

\NewRevision{We evaluate predictions at a new observation $(x^{\text{new}},y^{\text{new}})$ generated with the same coefficient vector, covariate covariance $\Sigma_2$, and noise variance $\sigma^2_{\ep}$. \PresubRevision{The new covariate vector and error are centered, mutually independent, and independent of $\be_0$, with $y^{\text{new}}=(x^{\text{new}})^\top\be_0+\varepsilon^{\text{new}}$.} Conditional on $\beta_0$, this observation is independent of the training sample. The conditional mean squared prediction error holds $(\X,\y,\beta_0)$ fixed and averages over the new observation:}
{\color{GreenRevision}
\[
\E\!\left[(y^{\text{new}}-\hat y^{\text{new}})^2\mid\X,\y,\beta_0\right]
=\sigma^2_{\ep}+\|\Sigma_2^{1/2}(\hat{\be}-\be_0)\|^2.
\]
}\NewRevision{Averaging further over the training sample and coefficient prior gives the unconditional mean squared prediction error:}
{\color{GreenRevision}
\begin{align}\label{Eq:pred_risk}
\E (y^{\text{new}}-\hat y^{\text{new}})^2
=\sigma^2_{\ep}+\E\|\Sigma_2^{1/2}(\hat{\be}-\be_0)\|^2.
\end{align}
}\NewRevision{The noise variance $\sigma^2_{\ep}$ is common to all predictors. We define the Bayes prediction risk by removing this term:}
\begin{align*}
\mathcal{R}(\hat{\be},F):=\E \|\Sigma^{1/2}_{2}(\hat{\be}-\be_0)\|^2.
\end{align*}
\NewRevision{Under the eigenvalue bounds in Assumption~\ref{asp_X}, this risk is comparable to the expected squared estimation error $\E\|\hat{\be}-\be_0\|^2$.}
The predictor that minimizes this Bayes risk is termed the Bayes predictor. In our framework,
 it is straightforward to show (see Chapter 4 of \cite{berger1985statistical}) that the Bayes predictor corresponds with the predictor that is derived from the posterior mean of  $\be_0$, which is represented as $\E (\be_0|\X,\y)$. We denote its Bayes risk as $\mathcal{R}(F)$, for a given $F$.\footnote{There exists an extensive body of literature focused on empirical Bayes methods, which explores feasible approaches for implementing  $\E (\be_0|\X,\y)$,
 when $F$ is unknown, see, e.g., \cite{Robbins:1964} and \citet{efron2012large}.
 }

\PresubRevision{Under strong signals ($\tau=1$), with $\Sigma_1$, $\Sigma_2$, and $\Sigma_{\ep}$ equal to identity matrices and $p/n\to c_0\in\R^+$, significant progress has been made in understanding the asymptotic behavior of Bayes risk.} For Ridge regression, notable studies by \citet{LeeDicker:2016} and \citet{Dobriban:2015} have  derived the asymptotic limit of the Bayes risk.\footnote{The exact form of the limit is given by
{\begin{align}
\lim_{n\to\infty} \mathcal{R}(\hat{\be}_r(\lambda_n),F) =c_0 m(-\lambda,c_0)+\lambda (\lambda\sigma^2_{\be}-c_0)\partial_1 m (-\lambda,c_0),\label{eqn:ridgestrongprecise}
\end{align}}where $\lambda = \lim_{n\to \infty}c_0\lambda_n$ and
$m(-\lambda,c_0) = \big({-(1-c_0+\lambda)+\sqrt{(1-c_0+\lambda)^2+4 c_0 \lambda}}\big)/\PresubRevision{(2 c_0 \lambda)}.$ \ResponseReview{Here $\partial_1$ denotes differentiation with respect to the first argument.}}
Similarly, in the case of Lasso, several studies, such as those conducted by \citet{Bayati:2012} and \citet{Babak:2018}, have established its asymptotic Bayes risk limit.\footnote{The limit in the case of Lasso can be explicitly written as follows:
$\lim_{n\to\infty}\mathcal{R}(\hat{\be}_l(\lambda_n),F) = ({\color{REVIEWcol}\alpha_l^*})^2$, where  \begin{align}
{\color{REVIEWcol}\alpha_l^*} = \argmin_{\alpha\ge 0} \left\{ \inf_{\tau_g>0}\sup_{\substack{\beta\ge 0\\\tau_h>0}} \frac{\beta\tau_g}{2}+\frac{1}{c_0}L\left(\alpha,\frac{\tau_g}{\beta}\right)-\frac{\alpha\tau_h}{2}-\frac{\alpha\beta^2}{2\tau_h}+\lambda G\left(\frac{\alpha\beta}{\tau_h},\frac{\alpha\lambda}{\tau_h}\right)\right\}.\label{eqn:lassostrongprecise}
\end{align}
Here $\lambda = \lim_{n\to \infty} \lambda_n/\sqrt{c_0}$, $L(c,\tau):=\E[ e_{x^2}(cZ+\varepsilon,\tau)-\varepsilon^2]$, and $G(c,\tau):=\E[ e_{|x|}(cZ+X_{b},\tau)-|X_{b}|],$
with $\mathrm{e}_f(y , \tau):=\min _{v}\PresubRevision{(y-v)^2/(2\tau)+f(v)}$,
where random variables $Z$, $\varepsilon$, and $X_{b}$ follow a standard normal distribution ($Z \sim \mathcal{N}(0,1)$), the distribution of the noise, and the distribution $F$, respectively.}

\begin{figure}[htbp]
    {\centering
  \caption{Comparison of Prediction Errors: Optimal Ridge and Lasso vs. the Zero Estimator\label{heatmap}}
       \includegraphics[width=0.333\textwidth]{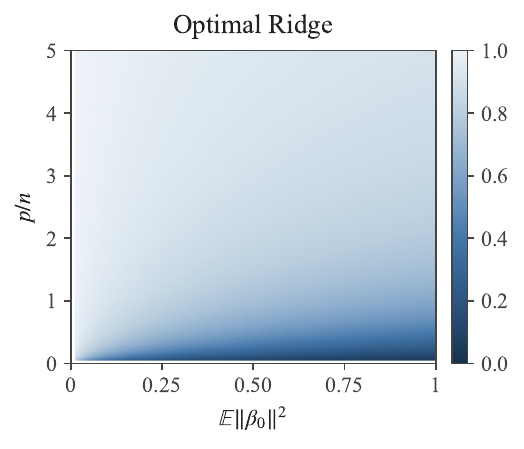}
     \quad\quad    \includegraphics[width=0.333\textwidth]{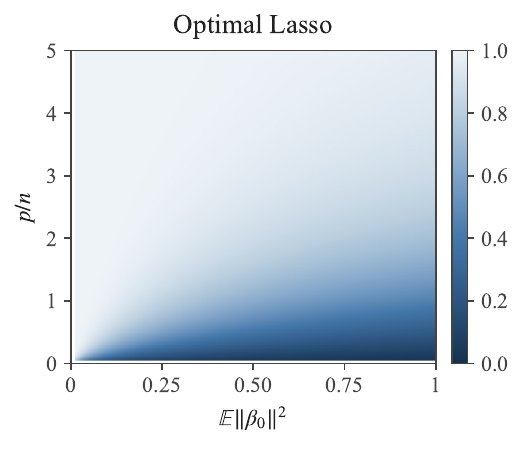}
    \par}
    {\footnotesize Note: \SubmissionReview{The panels show the limiting Bayes risk of optimally tuned Ridge (left) and Lasso (right), divided by the risk of zero. The horizontal axis gives expected squared signal strength $\E\norm{\be_0}^2=\tau\sigma_\beta^2$ and the vertical axis gives $p/n$. In \eqref{dgp}, all three covariance matrices are identity matrices and the prior has a Gaussian slab with $q=1/5$.}\par}
\end{figure}

{ Figure~\ref{heatmap} presents heatmaps of the Bayes risk ratios of optimal Ridge (left) and optimal Lasso (right) relative to the zero estimator, \SubmissionReview{across values of $p/n$ and $\E\norm{\be_0}^2$, with tuning parameters chosen to minimize the limiting Bayes risks in \eqref{eqn:ridgestrongprecise} and \eqref{eqn:lassostrongprecise}}; a ratio below 1 indicates that zero is outperformed. As anticipated, both optimal Ridge and Lasso surpass zero, most markedly under strong signals and relatively low dimensions, but the disparity fades as \SubmissionReview{$\E\norm{\be_0}^2$} approaches zero and $p/n$ increases---a shift toward weaker signals. The existing precise error results are built on the assumption of strong signals ($\tau=1$); discerning the estimators' performance under weak signals requires a more intricate analysis of the limiting case ($\tau\rightarrow0$ and $p/n\not\rightarrow0$).}

\subsection{Zero's Optimality and Relative Prediction Error}

\leavevmode\label{Subsection:regime_weak}\Academic{Figure~\ref{heatmap} also indicates that we should consider a regime in which the zero estimator remains meaningfully competitive. A definition of ``weak'' signals should exclude regimes in which machine learning methods can readily outperform zero by a wide margin.}\par

\Academic{One possible definition of weak signals uses a ``detection boundary'' for individual signals, below which they cannot be reliably distinguished from zero by hypothesis testing. For prediction, however, their collective contribution matters: signals that are individually difficult to detect may jointly allow a predictor to outperform zero. The zero predictor serves as a natural benchmark for assessing whether machine learning methods can learn weak signals.}

\Academic{We therefore consider a regime in which the zero predictor's Bayes risk is asymptotically equivalent to that of the Bayes predictor. This scenario is delineated more precisely by the assumption below:}
\begin{assumption}\label{rate}
$n^{-1}p\to c_0\in (0,\infty]$, $n^{-1}p\tau(\log p)^4\to0$, $n\tau(\log p)^4/(pq)\to0$, and $n^2q/p\to\infty$.
\end{assumption}
\Academic{Assumption~\ref{rate} provides common conditions for our general analysis of zero, Ridge, and Lasso, while accommodating a wide range of signal strengths and sparsity levels. The first two constraints imply $\tau\to0$ and restrict how quickly $p/n$ can grow relative to the decline in signal strength. \SparseExpectedRevision{Additional restrictions, including lower bounds on $\tau$, are imposed in the individual results as needed.}}

\Academic{\NewRevision{The last two constraints limit extreme sparsity relative to signal strength and dimension by requiring $pq$ to grow faster than both $n\tau(\log p)^4$ and $(p/n)^2$.} When $p/n$ remains bounded, the latter reduces to $pq\to\infty$ and is automatically satisfied if $q$ stays bounded away from zero. These restrictions remain compatible with the sparsity condition commonly adopted in Lasso analysis: $\norm{\beta_0}_0\log p/n\to0$, where $\norm{\beta_0}_0\asymp_{\mathrm P}pq$. The zero estimator is also consistent, with squared estimation error $\norm{\beta_0}^2\asymp_{\mathrm P}\tau$, and $\tau=o((pq)\log p/n)$. \NewRevision{Thus, the conventional $(pq)\log p/n$ bound on Lasso's squared estimation error is too coarse to determine whether Lasso outperforms zero.}}

To facilitate the discussion of the optimal estimator in our context, we refer to the definition provided by  \citet{Robbins:1964}.
\begin{definition}
We say $\hat{\be}$ is asymptotically optimal relative to $F$,\MustFixRevision{\footnote{The definition of asymptotic optimality is provided in terms of a ratio to accommodate more general scenarios where $\mathcal{R}(F)$ varies with the sample size $n$.}} if it satisfies
$$\lim_{n\to\infty}\frac{ \mathcal{R}(\hat{\be},F)}{\mathcal{R}(F)}=1.$$

\end{definition}
\begin{theorem}\label{th:optimal}
Suppose that Assumptions~\ref{asp_X}--\ref{rate} hold. {Furthermore, assume that the \PresubRevision{i.i.d.\ }entries of $\z$ in Assumption~\ref{asp_ep} have a common density $f_z$ such that, for $\ell_z=\log f_z$, $\ell_z$ is twice continuously differentiable, $\sup_t|\ell_z''(t)|<\infty$, and the score $\ell_z'(z_i)$ is sub-exponential with mean zero.\footnote{{\Academic{These regularity conditions hold for standardized Gaussian and logistic distributions, and for standardized Student-$t$ distributions with more than four degrees of freedom.}}}}
Under these conditions, the zero estimator is asymptotically optimal relative to any distribution $F\in\mathcal{F}$.
\end{theorem}
\Academic{\SparseExpectedRevision{This theorem shows that, unlike the Bayes predictor, which requires knowledge of the prior $F$, the zero predictor attains the same asymptotic Bayes prediction risk without such information. Theorem~\ref{th:optimal} motivates the weak-signal regime in Assumption~\ref{rate} by establishing zero's first-order Bayes optimality. The subsequent Ridge and Lasso comparisons do not rely on this optimality result or its additional error-density conditions.}}

\SubmissionReview{As the penalty grows, Ridge converges to zero, and Lasso equals zero for a sufficiently large finite penalty. The best Bayes risk of each method therefore lies between the minimum Bayes risk and the risk of zero. Since Theorem~\ref{th:optimal} shows that the ratio of these bounds converges to one, optimally tuned Ridge and Lasso both match zero's Bayes risk to first order.}

\SubmissionReview{We therefore compare $\hat{\be}$ with zero using the signed difference in their conditional prediction errors. To capture gains or losses of order $n\tau^2/p$ in the limit, we multiply this difference by $p/(n\tau^2)$ and define the relative prediction error as}
\begin{align}\label{Delta_beta}
\Delta(\hat{\be})=pn^{-1}\tau^{-2}(\|\Sigma^{{1}/{2}}_2(\hat{\be}-\be_0)\|^2-\|\Sigma^{{1}/{2}}_2\be_0\|^2).
\end{align}
\NewRevision{Thus, $\Delta(\hat{\be})<0$ indicates smaller conditional prediction error than zero, whereas $\E\Delta(\hat{\be})<0$ indicates smaller unconditional prediction error, equivalently smaller Bayes prediction risk.}

\Academic{To characterize the limiting relative prediction error, we impose the following conditions on the normalized traces of the covariance matrices and their products:}
{\color{RevisionColor}
\begin{assumption}\label{asp_Sigma}
There exist constants $\sigma_x^2$, $\sigma_{\ep}^2$, and $\theta_1,\ldots,\theta_5$ such that:
\par\nobreak\smallskip
\setcounter{covtrace}{0}
{\renewcommand{\arraystretch}{1.25}
\noindent\begin{tabular}{@{}l@{\ }l@{\qquad}l@{\ }l@{}}
\CovTrace{asp_Sigma_s1} & $n^{-1}\operatorname{Tr}(\Sigma_1)=1+O(n^{-1/2}),$ &
\CovTrace{asp_Sigma_s2} & $p^{-1}\operatorname{Tr}(\Sigma_2)=\sigma_x^2+O(p^{-1/2}),$ \\
\CovTrace{asp_Sigma_se} & $n^{-1}\operatorname{Tr}(\Sigma_{\ep})=\sigma_{\ep}^2+O(n^{-1/2}),$ &
\CovTrace{asp_Sigma_t1} & $n^{-1}\operatorname{Tr}(\Sigma_{\ep}\Sigma_1)=\sigma_{\ep}^2\theta_1+o(n\tau/p),$ \\
\CovTrace{asp_Sigma_t2} & $p^{-1}\operatorname{Tr}(\Sigma_2^2)=\sigma_x^4\theta_2+o(1),$ &
\CovTrace{asp_Sigma_t3} & $n^{-1}\operatorname{Tr}(\Sigma_{\ep}\Sigma_1^2)=\sigma_{\ep}^2\theta_3+o(n/p),$ \\
\CovTrace{asp_Sigma_t4} & $n^{-1}\operatorname{Tr}(\Sigma_1^2)=\theta_4+o(n/p),$ &
\CovTrace{asp_Sigma_t5} & $p^{-1}\operatorname{Tr}(\Sigma_2^3)=\theta_5+o(1).$
\end{tabular}}
\end{assumption}
}
\Academic{The spectral bounds in Assumptions~\ref{asp_X}--\ref{asp_ep} ensure that $\theta_1,\ldots,\theta_5$ are positive.}
\Academic{Under the spectral bounds in Assumption~\ref{asp_X}, convergence of the empirical spectral distribution of $\Sigma_2$ implies conditions (\ref{asp_Sigma_t2}) and (\ref{asp_Sigma_t5}), as well as the limit in (\ref{asp_Sigma_s2}), although (\ref{asp_Sigma_s2}) imposes a stronger condition on the rate of convergence (see \citet{Dobriban:2015}).} {\Academic{The mixed traces $\theta_1$ and $\theta_3$ depend on the joint eigenstructure of $(\Sigma_{\ep},\Sigma_1)$, including the alignment of their eigenvectors.} \Academic{For example, stationary AR(1) covariance matrices with fixed correlations satisfy these trace conditions when $p/n$ remains bounded and $n\tau\to\infty$.}}
In situations where all three matrices reduce to identity matrices, a common setting in the literature on precise error analysis, Assumption~\ref{asp_Sigma} holds trivially.

\subsection{Analysis of the Ridge Predictor}
\NewRevision{We characterize Ridge's relative prediction error under weak signals.}
{
{\color{RevisionColor}
\begin{theorem}\label{th1_weak}
\HigherOrderRevision{Suppose that Assumptions~\ref{asp_X}--\ref{asp_beta} and conditions (\ref{asp_Sigma_s1}), (\ref{asp_Sigma_t1}), and (\ref{asp_Sigma_t2}) of Assumption~\ref{asp_Sigma} hold, with $\tau\to0$ and $\liminf p/n>0$.}
For any fixed $\lambda\in(0,\infty)$, set $\lambda_n=\tau^{-1}\lambda$ and define
\[
\alpha^*:={2\theta_{2}\sigma^4_x}\left(\frac{\sigma^2_{\ep}\theta_{1}}{2\lambda^2}-\frac{\sigma^2_{\be}}{\lambda}\right).
\]
\HigherOrderRevision{Then
\begin{equation}\label{eq:ridge_expected}
\E\Delta(\hat\beta_r(\lambda_n))\longrightarrow\alpha^*.
\end{equation}
If Assumption~\ref{rate} also holds, the following conclusions apply:\par}
\begin{enumerate}
\item\label{th2_finite_rho} If $n\tau\to\rho\in(0,\infty)$ and condition (\ref{asp_Sigma_t5}) of Assumption~\ref{asp_Sigma} holds, then
\[
\Delta(\hat{\be}_r(\lambda_n))\dto
\mathcal{N}\left(\alpha^*,\frac{4\sigma^2_{\ep}\theta_1\sigma^2_{\be}\theta_5}{\lambda^2\rho}\right).
\]
\item\label{th2_infinite_rho} If $n\tau\to\infty$, then $\Delta(\hat{\be}_r(\lambda_n))\pto\alpha^*$.
\item\label{th2_zero_rho} If $n\tau\to0$ and condition (\ref{asp_Sigma_t5}) of Assumption~\ref{asp_Sigma} holds, then $\mathrm P\{\Delta(\hat{\be}_r(\lambda_n))<0\}\to\tfrac12$.
\end{enumerate}
\end{theorem}
}
}
\NewRevision{We first consider the expected relative prediction error, which converges to $\alpha^*$ in all three regimes. Minimizing $\alpha^*$ with respect to $\lambda$ gives $\lambda^{opt}_n=\tau^{-1}\sigma^2_{\ep}\theta_{1}/{\sigma^2_{\be}}$, at which $\alpha^*<0$. Thus suitably tuned Ridge has a smaller expected prediction error than zero in all three regimes.}

\Academic{As $\lambda\to\infty$, $\alpha^*$ converges to zero. This outcome is expected, as a large tuning parameter shrinks Ridge's coefficients toward zero, making its predictive performance increasingly resemble that of the zero predictor. The convergence is from below, $\alpha^*\to0^-$: the improvement over zero described by $\alpha^*$ gradually vanishes as regularization increases.}

\Academic{As $\lambda\to0^+$, the limiting expression $\alpha^*$ diverges to positive infinity. \NewRevision{The positive term in $\alpha^*$ is the leading contribution from estimation variance, while the negative term reflects the leading reduction in squared bias relative to zero.} As $\lambda\to0^+$, the former grows as $\lambda^{-2}$ and dominates the latter, whose magnitude grows as $\lambda^{-1}$. \NewRevision{Insufficient regularization therefore makes the limiting expected relative prediction error positive.}}

\Academic{The dispersion around $\alpha^*$ depends on both $n\tau$ and the tuning parameter. When $n\tau\to\rho\in(0,\infty)$, the limiting variance is $4\sigma_\ep^2\theta_1\sigma_\be^2\theta_5/(\lambda^2\rho)$. For a fixed $\lambda$, smaller $\rho$ produces greater dispersion; for a fixed $\rho$, stronger regularization reduces it. When $n\tau\to\infty$, the relative prediction error concentrates at $\alpha^*$. Figure~\ref{fg_ridgetuning} illustrates how the mean and dispersion vary with $\lambda$.}

\begin{figure}[!htbp]
{\centering
      \caption{\PresubRevision{Relative Prediction Error of Ridge versus Zero}\label{fg_ridgetuning}}
    \includegraphics[width=0.5\textwidth]{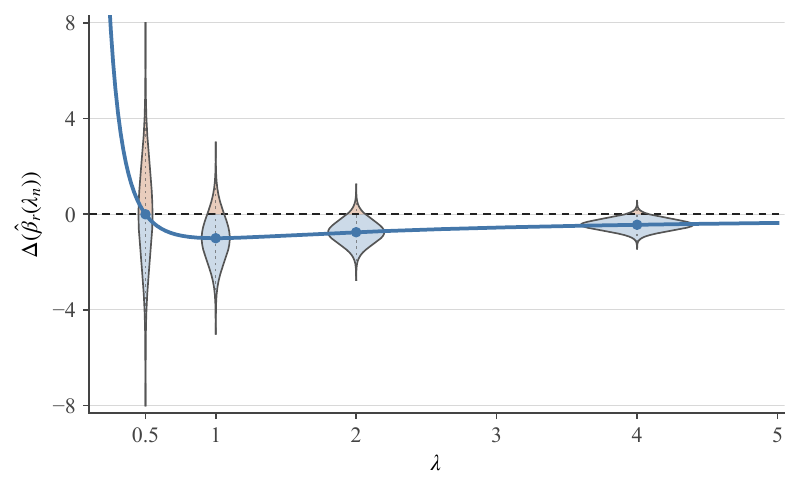}
 \par}
   {\footnotesize \Academic{Note: The solid curve shows $\alpha^*=\lambda^{-2}-2\lambda^{-1}$, the mean of the limiting distribution in Theorem~\ref{th1_weak}(\ref{th2_finite_rho}) and the probability limit in Theorem~\ref{th1_weak}(\ref{th2_infinite_rho}). We set $c_0,\theta_1,\theta_2,\theta_5,\sigma_x,\sigma_{\be},\sigma_{\ep}$ to one. The vertical profiles at $\lambda=0.5,1,2,4$ show $\mathcal N(\alpha^*,\lambda^{-2})$ for $n\tau\to\rho=4$. \NewRevision{At each value of relative prediction error, wider profiles indicate higher probability density. Equal widths represent equal densities across profiles.} Dots mark the means, with the minimum $\alpha^*=-1$ attained at $\lambda=1$. The dashed line marks zero. Blue and orange shading indicate that Ridge outperforms and underperforms zero, respectively.}\par}
\end{figure}

\Academic{The mean and variance of the Gaussian limit determine the asymptotic probability that Ridge outperforms zero. When $n\tau\to\rho\in(0,\infty)$, \HigherOrderRevision{part (\ref{th2_finite_rho}) gives}
\[
\mathrm P\{\Delta(\hat\be_r(\lambda_n))<0\}
\to\Phi\!\left(
\frac{-\lambda\alpha^*\sqrt\rho}
{2\sigma_\ep\sigma_\be\sqrt{\theta_1\theta_5}}
\right),
\]
where $\Phi$ is the standard normal distribution function. When $\alpha^*<0$, this limiting probability lies strictly between one-half and one. Thus Ridge can perform worse than zero \NewRevision{for individual realizations}, even at the tuning that minimizes $\alpha^*$, and the probability of doing so remains positive asymptotically. When $n\tau\to\infty$, a negative $\alpha^*$ instead implies improvement with probability approaching one. When $n\tau\to0$, \HigherOrderRevision{part (\ref{th2_zero_rho}) shows that,} for each fixed $\lambda>0$, Ridge is asymptotically equally likely to outperform or underperform zero. \NewRevision{At the tuning that minimizes $\alpha^*$, however, the expected relative prediction error still converges to a negative value, so Ridge improves on zero on average.}}

\begingroup\widowpenalty=10000
\Academic{For the zero-penalty estimator, the relative prediction error diverges to positive infinity. This is a significant departure from the strong-signal setup in which Ridgeless can still outperform the zero predictor, as shown by \citet{Montanari:2022}. When $p>n$, Ridgeless implicitly regularizes by minimizing the $\ell_2$-norm among interpolators. This form of regularization allows Ridgeless to effectively control variance, ensuring desirable performance in strong signal scenarios. However, under weak signals this implicit regularization fails to adequately control variance, causing $\|\hat{\be}\|$ to be much larger than $\|\be_0\|$, leading to poor performance of $\hat{\be}$.}\par
\endgroup

\Academic{The following corollary formalizes the comparison between Ridgeless and zero.}
\par
\begin{corollary}\label{ridgeless}
\Academic{Under Assumptions~\ref{asp_X}--\ref{rate}}, {the zero-penalty least-squares estimator} defined by \eqref{mininorm} satisfies:
$$\Delta(\hat{\be}_r(0))\pto\infty.$$
\end{corollary}

\Academic{Furthermore, Ridgeless minimizes the $\ell_2$-norm of the coefficient vector among linear interpolators. Under our weak-signal conditions, even this minimum norm is large relative to the true coefficient vector. Consequently, all linear interpolators, including the minimum-$\ell_1$-norm interpolator, have greater prediction error than zero with probability approaching one.}

{ Given Ridge's ability to learn weak signals with an appropriately tuned parameter, the data-dependent selection of this parameter becomes crucial; the paradigmatic approach is $K$-fold CV. Under strong signals, \citet{Montanari:2022} demonstrate the effectiveness of CV for Ridge: the cross-validated tuning parameter converges in probability to the optimal value within a pre-specified interval, a fact that simplifies the derivation of CV's theoretical properties. Under weak signals, by contrast, the optimal tuning parameter diverges as the sample size increases, at a rate depending on the unknown signal strength $\tau$. As we show next, CV remains a valid and useful tool in this case. \NewRevision{To simplify the exposition and avoid adjustments to the CV procedure for dependent data, we consider \PresubRevision{i.i.d.\ }observations, setting $\Sigma_1=\I$ and $\Sigma_{\ep}=\sigma_\ep^2\I$.}}

To determine the optimal tuning parameter using
\(K\)-fold CV, denoted as
 $\hat{\lambda}^{K-CV}$,  the rows of the design matrix
$\X$ are partitioned into  $K$ distinct subsets, labeled as
$\X_{(1)},\cdots,\X_{(K)}$.
{Throughout, $K\ge2$ is fixed, $K$ divides $n$, and the folds have the common size $n/K$.}
For each $i\in \{1,\cdots,K\}$, the submatrix $\X_{(-i)}$  is formed by excluding the rows corresponding to $\X_{(i)}$.  Similarly, the associated subvectors are $\y_{(i)}$, $\ep_{(i)}$, $\y_{(-i)}$, and $\ep_{(-i)}$.
The Ridge estimator for each fold, $\hat{\be}^{i}_{r}(\lambda_n)$, is defined as the solution to the optimization problem for $i=1,\cdots,K$:
$$\hat{\be}^{i}_{r}(\lambda_n)=\argmin\limits_{\be}\left\{\frac{1}{n}\|\y_{(-i)}-\X_{(-i)}\be\|^2+\FinalRevision{\mathcal J_r(\be;\lambda_n)}\right\}.$$
Consequently, the tuning parameter selected by $K$-fold CV is given by
$$\hat{\lambda}^{K-CV}_n=\argmin\limits_{\Review{\lambda_n\in [\epsilon,\infty]}}\frac{1}{n}\sum^{K}_{i=1}\|\y_{(i)}-\X_{(i)}\hat{\be}^{i}_{r}(\lambda_n)\|^2,$$
where $\epsilon>0$ is \Review{an arbitrarily small constant. The extended endpoint $\lambda_n=\infty$ denotes the zero predictor, with CV loss $n^{-1}\|y\|^2$; ties may be resolved by any measurable rule.}
The following theorem provides its justification: \begin{theorem}\label{CV}
 {\Academic{Suppose that Assumptions~\ref{asp_X}--\ref{rate} and condition (\ref{asp_Sigma_t2}) of Assumption~\ref{asp_Sigma} hold.} {Let $K\ge2$ be fixed and let the $K$ folds have equal size.} If we also assume that the entries of $\Z$ are sub-Gaussian, $\Sigma_1=\I$, $\Sigma_{\ep}=\sigma^2_{\ep}\I$, $\ep$ follows a sub-exponential distribution, {\FinalRevision{$p\log(p)/(n^{3/2}\tau^{3/2})\to0$},} and $n^{-1/2}\log(p)(q^{-1}\tau^{-1}+q^{-1/2}\tau^{-3/2})\to0$, then we can establish that:}
\[
\tau \hat{\lambda}^{K-CV}_n\pto\lambda^{opt}=\sigma^2_{\ep}/{\sigma^2_{\be}},
\qquad
\Delta(\hat{\beta}_r(\hat{\lambda}^{K-CV}_n))-\Delta(\hat{\beta}_r({\lambda}^{opt}_n))
\pto0.
\]
\end{theorem}

\Academic{Theorem~\ref{CV} shows that cross-validation recovers the tuning minimizing $\alpha^*$ and attains its strictly negative limiting relative prediction error. Ridge's improvement over zero is therefore achievable without knowing $\tau$ or $\sigma_\be^2$. \HigherOrderRevision{The additional rate conditions make sampling fluctuations in CV comparisons negligible relative to the prediction-error differences of order $n\tau^2/p$, allowing CV to recover the optimal tuning. These conditions imply $n\tau\to\infty$.}}

\subsection{Analysis of the Lasso Predictor}\label{sec:lasso_review}
\NewRevision{We next analyze Lasso using the CGMT, based on the Gaussian comparison inequality of \citet{Gordon1988}.} \PassTwoRevision{The tuning parameters in the following results do not depend on the observed data.}
\SparseExpectedRevision{\citet{Arian:2020} establish a higher-order advantage of Ridge over Lasso at low signal-to-noise ratios under i.i.d.\ Gaussian designs. With both methods optimally tuned, Ridge improves on zero at an order at which Lasso's gain is negligible. Their analysis first takes a proportional-dimensional limit with fixed signal and sparsity parameters, then expands the optimal asymptotic mean squared error as the signal-to-noise ratio vanishes. We study prediction-error differences from zero with correlated predictors and dependence across observations, allowing signal strength and sparsity to vary jointly with sample size and dimension. An approximation error can tend to zero yet remain larger than the shrinking gain $n\tau^2/p$. Fixed-parameter convergence alone therefore does not establish the comparisons along our joint sequences. \DistributionRevision{We characterize expected prediction-error differences and their variation across samples for different choices of the tuning parameter. When $n\tau$ converges to a positive constant, Ridge's relative prediction error has a nondegenerate Gaussian limit. This distributional conclusion cannot be inferred from an expansion of the deterministic limiting risk alone.} The following theorem gives the Lasso comparison.}

{\begin{theorem}\label{th1_Lasso_weak}
\Academic{Suppose that Assumptions~\ref{asp_X}--\ref{rate} and conditions (\ref{asp_Sigma_s1}), (\ref{asp_Sigma_s2}), and (\ref{asp_Sigma_t1}) of Assumption~\ref{asp_Sigma} hold} and, in addition, that the entries of $\Z$ in Assumption~\ref{asp_X} are standard Gaussian. Assume $n\tau p^{-2/3}(\log p)^{-4}\to\infty$. {\PassTwoRevision{For a sequence of tuning parameters $\lambda_n>0$,}} define
\begin{equation}
\label{th1_Lasso_weak_tuning}
C_{\lambda_n}:=
pn^{-2}\tau^{-2}\E_{U\sim \mathcal{N}(0,\Sigma_2)}
\norm{(2\sigma_{\ep}\sqrt{\theta_1}|U|-\lambda_n)_+}^2 .
\end{equation}
Here $|\cdot|$ and $(\cdot)_+$ are applied element by element. \Academic{Parts (a) and (b) additionally require conditions (\ref{asp_Sigma_t3}) and (\ref{asp_Sigma_t4}) of Assumption~\ref{asp_Sigma}.} Then there exist constants
$0<\underline{\kappa}<\overline{\kappa}<\infty$ such that:\footnote{
\SparseExpectedRevision{The constants $\underline{\kappa}$ and $\overline{\kappa}$ are the smaller and larger positive solutions, respectively, of
$z-\sqrt{2z/c_2}=-1/(100C_2)$, where $c_2$ and $C_2$ are defined in
Assumption~\ref{asp_X}.}}

\noindent(a) If $C_{\lambda_n}\to0$, then
$\Delta(\hat{\be}_l(\lambda_n))\pto0 .$\\
\noindent(b) If $C_{\lambda_n}\to C_{\lambda}\in(0,\infty)$, then, with probability approaching one,
$\underline{\kappa}C_{\lambda}\le
\Delta(\hat{\be}_l(\lambda_n))
\le \overline{\kappa}C_{\lambda} .$\\
\noindent(c) \ProofFix{If $C_{\lambda_n}\to\infty$,} then
$\Delta(\hat{\be}_l(\lambda_n))\pto+\infty .$ 
\par\noindent
{\color{GreenRevision}\FinalRevision{In addition, under the common assumptions of the theorem,}
$\inf_{\lambda>0}\E\Delta(\hat\be_l(\lambda))\longrightarrow0$\PassTwoRevision{.}}
\end{theorem}
}

{Equation \eqref{th1_Lasso_weak_tuning} summarizes the effective amount of Lasso regularization through $C_{\lambda_n}$. The three cases in Theorem~\ref{th1_Lasso_weak} make the comparison with the zero predictor explicit. When $C_{\lambda_n}$ converges to a positive constant, Lasso's relative error is bounded away from zero on the positive side. {When $C_{\lambda_n}\to\infty$,} which corresponds to too little regularization, Lasso performs increasingly worse than the zero predictor. When $C_{\lambda_n}\to0$, which corresponds to very strong regularization, Lasso becomes asymptotically equivalent to the zero predictor. Hence Lasso does not improve on the zero predictor in the weak-signal regime covered by the theorem.}

Figure~\ref{fg_lassotuning} illustrates  upper and lower bounds for the relative error of Lasso versus the zero predictor across different $\lambda_n$ values.
\begin{figure}[htbp]
{\centering
    \caption{\PresubRevision{Bounds on the Relative Prediction Error of Lasso versus Zero}   \label{fg_lassotuning}}

    \includegraphics[width=0.5\textwidth]{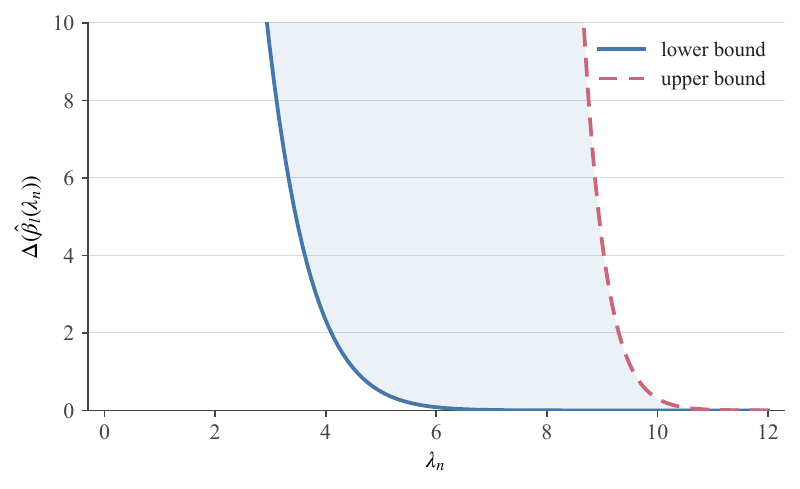}
\par}
    {\footnotesize \NewRevision{Note: The solid and dashed curves plot $\underline{\kappa}C_{\lambda_n}$ and $\overline{\kappa}C_{\lambda_n}$, respectively, illustrating the prediction-error bounds in Theorem~\ref{th1_Lasso_weak}. We evaluate $C_{\lambda_n}$ from \eqref{th1_Lasso_weak_tuning} at $n=p=2,000$ and $\tau=0.001$, with $\Sigma_2=\I$ and $c_2=C_2=1$. As in Figure~\ref{fg_ridgetuning}, $c_0,\theta_1,\theta_2,\sigma_x,\sigma_\be,\sigma_\ep$ are one. The normalized coefficients have a standard Gaussian distribution, giving a population $R^2$ around $0.1\%$. The shaded band marks the region between the two bounds.}\par}
\end{figure}

\ShrinkageRevision{When signals are weak, a large Lasso penalty can bring its predictions close to zero. A smaller penalty can retain a weak signal but give too much weight to predictors that look strong by chance. Ridge can shrink those estimates more heavily without dropping predictors whose estimated effects are small.}

{\color{GreenRevision}
The additional rate condition in Theorem~\ref{th1_Lasso_weak} requires $\tau$ to vanish more slowly than $p^{2/3}(\log p)^4/n$, or $n^{-1/3}(\log n)^4$ when $p$ and $n$ grow proportionally. Assumption~\ref{rate} also requires the expected number of nonzero coefficients to diverge. The following proposition relaxes these restrictions under Gaussian covariates, errors, and slabs, while retaining the dependence structure in Assumption~\ref{asp_X}.\footnote{\NewRevision{The proof in Online Appendix~\ref{app:gaussian_expected} does not use the CGMT. Gaussian errors and slabs allow us to bound expected prediction error directly using Stein's identity and explicit conditional posterior means.}}

\begin{proposition}\label{pro:gaussian_expected}
Suppose that Assumptions~\ref{asp_X}--\ref{asp_beta} hold, with the entries of $Z$ and $z$ standard Gaussian and the slab $b_2\sim\mathcal N(0,\sigma_\beta^2)$. \QRateRevision{Let $p\to\infty$, let $p/n$ remain bounded, and assume $q\ge p^{-1}$ for all sufficiently large $n$ and $n\tau\log p/(pq)\to0$.} Then
\begin{equation}\label{eq:gaussian_lasso_expected}
\inf_{\lambda>0}\E\Delta(\hat\beta_l(\lambda))\longrightarrow0.
\end{equation}
\end{proposition}

Proposition~\ref{pro:gaussian_expected} preserves the expected-error conclusion of Theorem~\ref{th1_Lasso_weak} under rate conditions that allow far fewer nonzero coefficients. Theorem~\ref{th1_Lasso_weak} requires $n\tau/[p^{2/3}(\log p)^4]\to\infty$ and $n\tau(\log p)^4/(pq)\to0$, which together imply $pq/[p^{2/3}(\log p)^8]\to\infty$. \SparseExpectedRevision{When $p$ and $n$ grow proportionally, this excludes the sparse region $(pq)^2\log p/n\to0$.} \ResponseReview{These rate restrictions make the stochastic errors in the CGMT argument negligible at the comparison scale $n\tau^2/p$.} \QRateRevision{Proposition~\ref{pro:gaussian_expected} removes the lower bound on $n\tau$, drops the requirement $n^2q/p\to\infty$, and weakens the signal-to-sparsity restriction to $n\tau\log p/(pq)\to0$, with $q\ge p^{-1}$. No polynomial lower bound on $\tau$ is imposed.}

\QRateRevision{Writing $s=pq$ for the expected number of nonzero coefficients, the rate condition requires signal strength to be weak relative to sparsity: $\tau=o(s/n)$, ignoring logarithmic factors. The restriction $pq\ge1$ ensures at least one true signal on average.} In particular, $pq=1$ is allowed if signal strength declines sufficiently quickly that $n\tau\log p=o(1)$. \QRateRevision{For example, $p=n$, $q=1/p$, and $\tau=p^{-2}$ satisfy the conditions of Proposition~\ref{pro:gaussian_expected}.} Here there is one nonzero coefficient on average; the realized support remains random. \SparseExpectedRevision{Under the trace conditions for \eqref{eq:ridge_expected}, appropriately tuned Ridge has a negative limiting expected relative error in this example, while Lasso's best expected relative error converges to zero.}

\NewRevision{Lasso is often viewed as a successor to OLS in predictive regressions with many covariates. Our analysis identifies a limitation of this approach when signals are weak. Under the common conditions of our Ridge and Lasso results, even Lasso tuned to minimize expected prediction error yields no improvement over zero at the higher-order scale, whereas appropriately tuned Ridge achieves a reduction in expected prediction error. This comparison favors Ridge in such settings and highlights the importance of assessing signal strength when choosing regularization methods in economic and financial applications.}

}

\subsection{Assessing Signal-to-Noise Ratio}\label{sec:snr}

\leavevmode\NewRevision{Out-of-sample $R^2$ measures the reduction in prediction error relative to a benchmark.} {\color{black}We index the $n$ training observations by $i=1,\ldots,n$ and the $N$ test observations by \mbox{$i=n+1,\ldots,n+N$}.} \NewRevision{Taking zero as the benchmark, we define}\normalcolor
\begin{align}\label{Roos}
R^2_{\text{oos}}(\hat{\beta})=1-\frac{\sum_{\textcolor{black}{i=n+1}}^{\textcolor{black}{n+N}} (y_i-X_i \hat{\beta})^2}{\sum_{\textcolor{black}{i=n+1}}^{\textcolor{black}{n+N}} y_i^2},
\end{align}
{\color{black}where, conditional on $\be_0$, the test observations are mutually independent and independent of the training sample.} \NewRevision{In a strong-signal setting, $R^2_{\mathrm{oos}}$ consistently estimates the population $R^2$ when the predictor is consistent and the test sample grows. Under weak signals, however, signal strength also vanishes, so consistency alone does not ensure that squared estimation error is negligible relative to the signal. Even a consistent predictor can therefore have a zero or negative out-of-sample $R^2$. The following proposition gives the relation between optimally tuned Ridge's out-of-sample $R^2$ and population $R^2$.}

\begin{proposition}\label{Rsqure}
\Academic{Under the assumptions of Theorem~\ref{CV} and condition (\ref{asp_Sigma_s2}) of Assumption~\ref{asp_Sigma},} and assuming that the out-of-sample data follows the same DGP as the in-sample data {and, conditional on $\be_0$, consists of mutually independent observations independent of the training sample}, if $\textcolor{black}{N} p^{-2} n^{2}\tau^{2}\to \infty$, then for the optimal Ridge predictor, it holds that
$$R^2_{\text{oos}}(\hat{\beta}_r({\lambda}^{opt}_n))=p^{-1}n\theta_2 ( R^2 )^2\left(1+o_{\mathrm P}(1)\right),$$
\NewRevision{where $R^2={\tau\sigma^2_x\sigma^2_{\be}}/({\tau\sigma^2_x\sigma^2_{\be}+\sigma^2_{\ep}})$.}
\end{proposition}

Interestingly, when $\textcolor{black}{N}$ is sufficiently large, to the extent that the estimation error in  $R^2_{\text{oos}}$ does not mask the performance differential between the optimal Ridge and the zero predictor,
 $R^2_{\text{oos}}$ is approximately proportional to  $(R^2)^2$.
\Academic{This quadratic relationship makes $R^2_{\text{oos}}$ a higher-order measure of signal strength.} The reason for their discrepancy is that in the weak signal case, the numerator of the $R^2_{\text{oos}}$---which reflects the relative prediction error between the two predictors---decreases more rapidly than the numerator of
$R^2$.  Therefore, the numerator of $R^2_{\text{oos}}$ only provides a higher-order characterization of signal strength.

\subsection{Mixed Signal Strengths and Alternative Benchmarks\label{sec:alterbench}}

In the preceding sections, our analysis primarily focuses on scenarios where all signals are weak, leading us to consider the zero predictor as our natural benchmark. This section, however, expands our analysis to include models where potentially strong signals serve as benchmarks.
Consider another DGP:
\begin{align}\label{eqn:newdgp}
y = W \gamma_0 + X \be_0 + \varepsilon,
\end{align}
where \( W\in \R^{n\times d} \) represents a predefined set of covariates. These covariates include potentially strong signals and form the basis of the benchmark model. \PresubRevision{We allow the dimension $d$ to increase to $\infty$; however, it does so more slowly than $n$}, ensuring that OLS of $y$ against $W$ remains a viable method for estimation.

In many cases,
$W$ could simply be a vector of ones, allowing us to remain agnostic about the magnitude of the regression's intercept. In our empirical analysis,
\PresubRevision{$W$ can be motivated by economic theory, and its impact on the response variable may be of central interest.}
Exploring the possibility of a data-driven selection of
$W$ is an intriguing direction for future research.

Building on these considerations, our focus now shifts to evaluating and comparing the performance against the OLS benchmark with covariates in $W$. In this context, the OLS benchmark predictor, $\hat{y}^{new}_b$, for a new observation $(w^{new}, x^{new})$ is defined as follows:
\begin{align}
\hat{y}^{new}_b = (w^{new})^{\top} \hat{\gamma}, \quad \mbox{where}\quad
\hat{\gamma} = (W^\top W)^{-1}W^\top y.\label{eqn:ybnew}
\end{align}

The inclusion of $W$ leads us to explore the following Ridge estimator with regularization only imposed on coefficients of $X$:
\begin{align}
    \hat{\beta}(\lambda_n) := &\argmin_{\beta} \left\{\min_{\gamma}\left( \frac{1}{n} \| y - W\gamma - X \beta \|^2 + \FinalRevision{\mathcal J_r(\beta;\lambda_n)} \right)\right\}\nonumber\\
    =&\argmin_{\beta} \left\{ \frac{1}{n} \| \mathcal{M}_W y -  \mathcal{M}_W  X \beta \|^2 + \FinalRevision{\mathcal J_r(\beta;\lambda_n)} \right\},\label{eqn:newridge}
\end{align}
where $\mathcal{M}_W = \mathbb{I} -W (W^\top W)^{-1} W^\top$.
Consequently, the estimator for $\gamma$ is thus given by
\begin{align}
\hat{\gamma}(\lambda_n) = (W^\top W)^{-1} W^\top(y - X  \hat{\beta}(\lambda_n)).
\end{align}
The construction for Lasso is similar.
Therefore, utilizing the estimated parameters
$(\hat{\beta}(\lambda_n), \hat{\gamma}(\lambda_n))$
we are able to formulate a predictor for  $y$  as
\begin{align}\hat{y}^{new} &= (w^{new})^\top \hat{\gamma}(\lambda_n) + (x^{new})^\top\hat{\beta}(\lambda_n)= \hat{y}^{new}_b + (\hat{x}^{new})^\top \hat{\beta}(\lambda_n),\label{eqn:newpred}
\end{align}
where
$\hat{x}^{new} = x^{new} -  X^{\top} W  (W^{\top}W)^{-1}  w^{new}.$

\NewRevision{In equation~\eqref{eqn:newpred}, Ridge augments the OLS benchmark by predicting its residuals using covariates residualized on $W$. The following theorem accounts for the error from estimating this projection and establishes the same limiting relative prediction error as in the zero-benchmark setting.}

\begin{theorem}\label{th:}
Suppose that $ X = W \eta_0 + U$.
\Academic{Assume that $U$, $\beta_0$, and $\ep$ are mutually independent and satisfy Assumptions~\ref{asp_X}--\ref{rate} and conditions (\ref{asp_Sigma_s1}), (\ref{asp_Sigma_t1}), and (\ref{asp_Sigma_t2}) of Assumption~\ref{asp_Sigma}, with $U$ replacing $X$.} Additionally, the matrix $W$ is independent from $U$, $\beta_0$, and $\ep$. {For the new observation,
\[
(x^{new})^\top=(w^{new})^\top\eta_0+(u^{new})^\top,
\]
where $w^{new}$, $u^{new}$, and $\varepsilon^{new}$ are mutually independent and jointly independent of {$(W,U,\be_0,\ep)$}. \FinalRevision{Assume $\E u^{new}=0$, $\E u^{new}(u^{new})^\top=\Sigma_2$, $\E\varepsilon^{new}=0$, and $\E(\varepsilon^{new})^2<\infty$.}} {The second-moment matrix $\E  w^{new} ( w^{new})^\top $ has bounded spectral norm.}
Each covariate within $W$ is assumed to have a finite second moment.  Furthermore, we assume that {$d\ge1$ and} $d=o(n^2p^{-1}\tau)$, and \NewRevision{the smallest eigenvalue of $n^{-1}W^\top W$ is bounded below by a positive constant almost surely, uniformly in $n$.}
Given these assumptions,  the predictor, $\hat{y}^{new}$, as defined in \eqref{eqn:newpred} and based on the Ridge estimator from \eqref{eqn:newridge}  with $\lambda_n = \tau^{-1}\lambda$ {for a fixed $\lambda\in(0,\infty)$}, and the benchmark predictor  $\hat{y}_b^{new}$ from \eqref{eqn:ybnew},  satisfy the following:
    \begin{equation}
        {p}{n}^{-1} {\tau^{-2}} \Big( \E\left[ (\hat{y}^{new} - y^{new})^2 \mid \mathcal{I}\right] - \E\left[ (\hat{y}^{new}_b - y^{new})^2 \mid \mathcal{I}\right] \Big) \pto \alpha^*,
    \end{equation}
    where \( \mathcal{I}\) denotes the information set generated by \( (W, X, \y, \gamma_0, \beta_0) \), \( \alpha^* \) is defined in Theorem~\ref{th1_weak}, and the tuple $(y^{new}, w^{new}, x^{new})$ satisfies \eqref{eqn:newdgp}.
    \NewRevision{The expectation of the normalized prediction-error difference over the training sample and coefficient draw also converges to $\alpha^*$.}
\end{theorem}
\NewRevision{The rate condition $d=o(n^2p^{-1}\tau)$ makes the contribution of benchmark estimation and covariate residualization negligible in the relative prediction-error comparison. Since $d\ge1$ and $p/n$ stays bounded away from zero, it also implies $n\tau\to\infty$. Relaxing this condition to allow a larger benchmark dimension or weaker signals may introduce additional terms in the limit. Under the stated conditions, Ridge improves on the benchmark both in expected prediction error and with probability approaching one for a suitably chosen $\lambda$, including the minimizer of $\alpha^*$.}

{\color{SLIMcol}
\subsection{\NewRevision{Prediction and Treatment-Effect Precision in Randomized Experiments}\label{sec:causal_rct}}

\CovAdjRevision{In randomized experiments, predictions based on pretreatment covariates can improve the precision of treatment-effect estimates. \citet{Wager:2016} establish how prediction risk affects this precision, and \citet{ListMuirSun:2025} develop and apply machine-learning adjustment in economic experiments.}

\CovAdjRevision{We build on this connection to compare Ridge and Lasso under weak signals, when their treatment-effect estimates have the same first-order asymptotic variance. Our higher-order analysis characterizes how their prediction-error differences translate into differences in precision and local power.}

{\color{RevisionColor}
\NewRevision{Motivated by the experiment of \citet{Armand:2020}, studied in Section~\ref{sec:causal_rct_emp}, we consider a randomized experiment with $J$ groups, including a control group. We randomly split its $n+N$ observations, independently of the data, into a training sample indexed by $i=1,\ldots,n$ and an evaluation sample indexed by $i=n+1,\ldots,n+N$, after relabeling.}

\NewRevision{Let $T_i\in\R^{J-1}$ be a vector of treatment indicators, with the control group omitted. The randomization design determines the corresponding assignment probabilities $\pi:=\E T_i$. Write $D_i:=T_i-\pi$ and $Q:=\E(D_iD_i^\top)$, which we assume is positive definite.} \FinalRevision{The coefficient draw is independent of $(D_i,W_i,X_i,\varepsilon_i)_{i=1}^{n+N}$. Conditional on that draw, observations are i.i.d., with $D_i$ independent of $(W_i,X_i,\varepsilon_i)$ by randomization.} \NewRevision{$W_i\in\R^d$ collects the \FinalRevision{potentially strong} controls, including an intercept, design covariates, and fixed effects for a fixed number of groups. The vector $X_i\in\R^p$ collects the additional pretreatment covariates. For $i=1,\ldots,n+N$, the baseline DGP under the null is}
\begin{equation}
\begin{aligned}
y_i&=D_i^\top\NewRevision{\rho_0}+W_i^\top\gamma_0+X_i^\top\be_0+\varepsilon_i,\\
&\E(\varepsilon_iW_i)=0,\quad \E(\varepsilon_iX_i)=0,\quad \sigma_{\varepsilon}^2:=\operatorname{Var}(\varepsilon_i)>0.
\end{aligned}
\label{eq:rct_dgp_main}
\end{equation}
\NewRevision{As in Section~\ref{sec:alterbench}, write $X_i=\eta_0^\top W_i+U_i$, where $\eta_0\in\R^{d\times p}$, $\E(U_iW_i^\top)=0$, and $\E(U_iU_i^\top)=\Sigma_2$.} \FinalRevision{The coefficient vector $\be_0$ satisfies} Assumption~\ref{asp_beta}, with $\|\be_0\|^2\asymp_{\mathrm P}\tau\to0$.

\NewRevision{Let $\theta$ denote the treatment contrast of interest, with null value $\theta_0=\iota^\top\rho_0$, where $\iota\in\R^{J-1}$ is a fixed nonzero vector specifying the linear combination of treatment effects to be tested. One entry equal to $1$, with zeros elsewhere, selects a treatment effect relative to control; two nonzero entries $1$ and $-1$ select the difference between two treatment effects.}

\NewRevision{Under a fixed alternative, the power of a consistent test converges to one. To compare power near the null, we consider alternatives approaching it. For each fixed $h$, replace $\rho_0$ in \eqref{eq:rct_dgp_main} by $\rho_N=\rho_0+h\,v/\sqrt N$, where the direction $v$ satisfies $\iota^\top v=1$. The resulting treatment contrast is $\theta=\theta_N:=\theta_0+h/\sqrt N$. Thus $h=0$ recovers the null DGP, while $h\ne0$ gives local alternatives.}
}

{\color{RevisionColor}
The procedure has two steps, and the treatment enters only the second. \NewRevision{On the training sample, regress the outcome on $W$ and $X$, leaving the coefficients on $W$ unpenalized and omitting treatment,}
{\color{GreenRevision}
\begin{equation}
(\hat\gamma_A,\hat\be_A)=\arg\min_{\gamma,\be}\Big\{\frac1n\sum_{i=1}^n(y_i-W_i^\top\gamma-X_i^\top\be)^2+\FinalRevision{\mathcal J_A(\be;\lambda_n)}\Big\},\qquad A\in\{r,l\}\mathpunct{\PresubRevision{.}}
\label{eq:rct_training_main}
\end{equation}
}\NewRevision{Form the prediction $\hat q_A(x)=x^\top\hat\be_A$.} On the evaluation sample, re-estimate the treatment effects and the coefficients on $W$ by least squares,
\begin{align}
(\hat\rho_A,\hat\delta_A)=\arg\min_{\rho,\delta}\NewRevision{\sum_{i=n+1}^{n+N}}\{y_i-\hat q_A(X_i)-D_i^\top\rho-W_i^\top\delta\}^2,
\qquad
\hat\theta_A=\iota^\top\hat\rho_A,
\label{eq:rct_final_main}
\end{align}
and test $H_0:\NewRevision{\theta=\theta_0}$ with the \textcolor{RevisionColor}{conventional homoskedastic least-squares standard error and \FinalRevision{$t$-statistic}} $(\hat\theta_A-\NewRevision{\theta_0})/\widehat{\operatorname{se}}_A$ at level $\alpha$. \Academic{Omitting treatment from the \NewRevision{training regression} gives the composite training error $\xi_i=D_i^\top\rho_N+\varepsilon_i$, \NewRevision{$i=1,\ldots,n$}.} \CovariateSpecRevision{The zero benchmark sets $\hat\beta_A=0$, retaining the treatment indicators and controls $W$ in the final regression.} \CovAdjRevision{Fitting the prediction on the training sample keeps its estimation error independent of treatment assignment in the evaluation sample.}
}

{\color{RevisionColor}
\NewRevision{Let $\mathcal T:=\sigma\{\be_0,(y_i,D_i,W_i,X_i)_{i=1}^n\}$ denote the information generated by the training sample and the random coefficient draw $\be_0$. Conditional on $\mathcal T$,} two identities connect the \NewRevision{fitted predictor} to the final regression (Lemma~\ref{lem:rct_normal} in Online Appendix \ref{app:B}). First, \NewRevision{for an evaluation observation $i>n$,} \NewRevision{the prediction error after linear adjustment for $W$ is}
\begin{align}
\color{RevisionColor}\begin{aligned}
R_A&:=\inf_b\E\big[\{X_i^\top(\hat\be_A-\be_0)-W_i^\top b\}^2\,\big|\,\mathcal T\big]
=\|\Sigma_2^{1/2}(\hat\be_A-\be_0)\|^2,\\
\Delta(\hat\be_A)&=\frac{p}{n\tau^2}\,(R_A-R_0)\mathpunct{\PresubRevision{,}}
\end{aligned}
\label{eq:rct_risk_main}
\end{align}
\NewRevision{with $R_0=\|\Sigma_2^{1/2}\be_0\|^2$ the risk of the zero rule, so that $\Delta(\hat\be_A)$ is exactly the relative prediction error \eqref{Delta_beta} at the training size and, because the treatment is omitted, at the target $\be_0$ itself.} {\color{black}Second, the asymptotic linear approximation to $\hat\theta_A$ has conditional variance $\operatorname{Avar}(\hat\theta_A\mid\mathcal T)=\kappa_\iota S_A/N$, where $\kappa_\iota:=\iota^\top Q^{-1}\iota$ and}
\begin{align}
S_A:=\sigma_{\varepsilon}^2+R_A,
\qquad
S_A-S_{A'}=R_A-R_{A'}=\frac{n\tau^2}{p}\big\{\Delta(\hat\be_A)-\Delta(\hat\be_{A'})\big\}.
\label{eq:rct_loss_main}
\end{align}
\NewRevision{Thus a lower prediction error $R_A$ yields a more precise treatment-effect estimate.} \CovAdjRevision{When $R_A-R_0=O_{\mathrm P}(n\tau^2/p)=o_{\mathrm P}(1)$, the resulting estimators, including the zero benchmark, have the same first-order variance. Their differences in precision and local power arise at higher order.}
}

{\color{RevisionColor}
The following assumption states the moment and rate conditions for the comparison. Write $e_{A,i}:=\varepsilon_i-U_i^\top(\hat\be_A-\be_0)$, \NewRevision{$i=n+1,\ldots,n+N$,} for the adjusted regression error and $S_0:=\sigma_{\varepsilon}^2+R_0$.
\begin{assumption}\label{asp:rct_power}
The following hold uniformly over $A\in\{r,l\}$ and $h$ in compact sets.\\
(a)  \NewRevision{$J$ and $d$ are fixed.}
For fixed constants $0<\underline c<\overline c<\infty$, with probability tending to one,
$\underline c\le\min\{\lambda_{\min}(Q),\lambda_{\min}\{\E(W_iW_i^\top)\},\min_AS_A\}
\le\max\{\lambda_{\max}(Q),\lambda_{\max}\{\E(W_iW_i^\top)\},\max_AS_A\}\le\overline c$, and
\begin{align}
\max_A\E\Big[
\big(
\|Q^{-1/2}D_i\|_2
+\|\{\E(W_iW_i^\top)\}^{-1/2}W_i\|_2
+|e_{A,i}|/\sqrt{S_A}
\big)^6
\,\Big|\,\mathcal T
\Big]=O_{\mathrm P}(1).
\label{eq:rct_moments}
\end{align}
(b) \NewRevision{$n/N$ is bounded away from zero and infinity, $p/n\to c_0\in(0,\infty]$,} \NewRevision{$\|\be_0\|_2^2\asymp_{\mathrm P}\tau$, $\tau\to0$}, $n\tau^2/p\to0$,
$R_A=R_0+(n\tau^2/p)\Delta(\hat\be_A)$ with $\max_A|\Delta(\hat\be_A)|=O_{\mathrm P}(1)$,
$S_0$ ranges in a compact subset of $(0,\infty)$, and
\begin{align}
N^{-1/2}=o\big(n\tau^2/p\big).
\label{eq:rct_resolution}
\end{align}
\end{assumption}
}

\NewRevision{Part (a) rules out collinearity and vanishing residual variance and supplies the moments needed for a conditional normal approximation to the \FinalRevision{$t$-statistic} with error $O_{\mathrm P}(N^{-1/2})$. The bounds on $Q$ hold when the assignment probabilities for all treatment groups and the control group are bounded away from zero. Part (b) places the predictors in the weak-signal regime, requiring $R_A-R_0=O_{\mathrm P}(n\tau^2/p)$ after estimating the adjustment for $W$. The prediction-error bound is established in the settings of Theorem~\ref{th1_weak} when $n\tau\to\infty$ and parts (a) and (b) of Theorem~\ref{th1_Lasso_weak}. Under its stated conditions, Theorem~\ref{th:} shows that estimating the adjustment for $W$ preserves this bound for Ridge. The final condition imposes an additional lower bound on signal strength so that the normal-approximation error is $o_{\mathrm P}(n\tau^2/p)$, smaller than the scale of the local-power comparison. When $n$, $N$, and $p$ are of the same order, it requires $n^{1/4}\tau\to\infty$.}

{\color{RevisionColor}
\begin{theorem}\label{th:rct_power}
Let Assumption~\ref{asp:rct_power} hold.
{\color{black}The difference in conditional asymptotic variances satisfies
\begin{equation}
\frac{Np}{n\tau^2}\big\{\operatorname{Avar}(\hat\theta_l\mid\mathcal T)-\operatorname{Avar}(\hat\theta_r\mid\mathcal T)\big\}
=\kappa_\iota\big\{\Delta(\hat\be_l)-\Delta(\hat\be_r)\big\}.
\label{eq:rct_avar}
\end{equation}
}Consider the two-sided \FinalRevision{asymptotic $t$-tests at level $\alpha$} of $H_0:\NewRevision{\theta=\theta_0}$ based on the \NewRevision{predictors} $A\in\{r,l\}$.\par\nopagebreak
Under the null ($h=0$), both tests have size $\alpha$ \NewRevision{up to an $o_{\mathrm P}(n\tau^2/p)$ error}:
\begin{align}
\max_{A\in\{r,l\}}\left|
\mathrm P\!\left(
\left|\frac{\hat\theta_A-\NewRevision{\theta_0}}{\widehat{\operatorname{se}}_A}\right|
>z_{1-\alpha/2}\,\middle|\,\mathcal T
\right)-\alpha\right|
=o_{\mathrm P}\Big(\frac{n\tau^2}{p}\Big)\FinalRevision{.}
\label{eq:rct_size}
\end{align}

Under the local alternative $\NewRevision{\theta=\theta_N=\theta_0+h/\sqrt N}$, for each fixed $h\ne0$, their local-power difference satisfies
\begin{equation}
\begin{aligned}
&\frac{p}{n\tau^2}\Bigg\{
\mathrm P\!\left(
\left|\frac{\hat\theta_r-\NewRevision{\theta_0}}{\widehat{\operatorname{se}}_r}\right|
>z_{1-\alpha/2}\,\middle|\,\mathcal T\right)
-\mathrm P\!\left(
\left|\frac{\hat\theta_l-\NewRevision{\theta_0}}{\widehat{\operatorname{se}}_l}\right|
>z_{1-\alpha/2}\,\middle|\,\mathcal T\right)
\Bigg\}\\[0.4em]
&\qquad=C_\alpha(h)\,\big\{\Delta(\hat\be_l)-\Delta(\hat\be_r)\big\}+o_{\mathrm P}(1)\FinalRevision{,}
\end{aligned}
\label{eq:rct_power}
\end{equation}
\NewRevision{where $C_\alpha(h)$, defined in Appendix~\ref{pf:rct_power}, is positive and bounded away from zero for each fixed $h\ne0$.} \NewRevision{All probabilities are evaluated under the corresponding sequence $\rho_N$ and conditional on $\mathcal T$.} The same conclusions hold for any pair of \NewRevision{predictors} satisfying Assumption~\ref{asp:rct_power}, including the \NewRevision{zero predictor}, for which $\Delta=0$.
\end{theorem}
}

{\color{black}
Equation~\eqref{eq:rct_avar} translates prediction-error differences into differences in treatment-effect precision. If the fitted adjustments satisfy $\Delta(\hat\be_r)\pto\alpha^*<0$ and $\max\{-\Delta(\hat\be_l),0\}\pto0$, Ridge reduces asymptotic variance relative to the benchmark that adjusts only for $W$, while Lasso yields no reduction at this order. Theorems~\ref{th1_weak} and \ref{th1_Lasso_weak} establish these signs in their stated prediction settings. Theorem~\ref{th:} extends the Ridge comparison to estimated controls; for Lasso, the comparison applies when adjustment for $W$ preserves the sign condition.

The corresponding local-power comparison in equation~\eqref{eq:rct_power} gives Ridge a gain over the benchmark test proportional to $|\alpha^*|$, while Lasso's gain is nonpositive at the same order. In contrast, both tests have size $\alpha+o_{\mathrm P}(n\tau^2/p)$. These comparisons complement existing results on the first-order efficiency of covariate adjustment \citep{Wager:2016,Bloniarz:2016}.

}

}

\section{Monte Carlo Simulations\label{Sec_simulation}}
In this section, we conduct simulation experiments to assess the finite sample relevance of our asymptotic theory. We begin by examining Ridge and Lasso in a linear model setup.

\subsection{Ridge and Lasso for Linear Models\label{sec:linearDGP}}
{ We now detail the DGP specified by \eqref{dgp} for the first simulation exercise. We set $(\Sigma_{1})_{ij}=2^{-|i-j|}$, take $\Sigma_{\varepsilon}$ to be diagonal with \PresubRevision{i.i.d.\ }entries drawn from $U(0.5,1.5)$, and construct $\Sigma_2$ from eigenvalues drawn from $U(0.5,1.5)$ and the eigenvectors of a randomly generated orthogonal matrix; these matrices remain fixed throughout the simulations. By direct calculation, $\theta_1=1$, $\theta_2 = 13/12$, and $\theta_3=\theta_4=5/3$.}

{We experiment with $n = 500$ and $p = 300$, dimensions that align closely with the first microeconomic example studied below.}
For each simulated sample, we construct $\be_0$ as $\sqrt{p^{-1} \tau} b_0$, with $b_0$ drawn from a spike-and-slab distribution: $(1-q)\delta_0 + q \mathcal{N}(0,q^{-1}\sigma^2_{\beta})$. \PresubRevision{Here, $\delta_0$ denotes a point mass at zero}, and we set $\sigma^2_{\beta} = 1$. \Review{We generate independent standard Gaussian entries for $z$ and $Z$, and set $\varepsilon=\Sigma_{\varepsilon}^{1/2}z$ and $X=\Sigma_1^{1/2}Z\Sigma_2^{1/2}$.} We consider two cases for the sparsity parameter,  $q = 0.2$ and $q = 0.8$, \textcolor{black}{corresponding to $60$ and $240$ nonzero coefficients on average}. To represent weak and strong signal scenarios,
we calibrate two values of $\tau$ to achieve $R^2 = 5\%$ and $50\%$, respectively. The parameters $q$ and $\tau$ (through $R^2$) are varied as they are critical to the asymptotic performance, as highlighted in Assumption~\ref{rate}.
A total of $1,000$ Monte Carlo repetitions are conducted. \PresubRevision{The out-of-sample evaluations below use independent draws of $X$ with covariance $\Sigma_2$ and standard Gaussian errors.}

For each simulated sample, we compute the relative prediction error, $\Delta(\hat{\be}(\hat{\lambda}^{K-CV}_n))$, as defined in equation \eqref{Delta_beta}, with the tuning parameter for each method selected via 10-fold CV. The histograms of these errors are presented in Figure~\ref{fg2}. Additionally,
Table~\ref{tab:simu2} provides summary statistics, including quantiles and \textcolor{black}{the number of computed relative prediction errors equal to zero}.

{ The histograms show that when $R^2$ is high, both methods outperform the zero predictor. \MustFixRevision{At $R^2=50\%$ and $q=0.2$, Lasso has the lower relative prediction error at all three quartiles, so the ranking in favor of Ridge is specific to weak signals.} When $R^2$ is low, their performance diverges: Ridge places clear probability mass on the negative side of the error distribution even in weak-signal settings and is largely unaffected by the sparsity level, whereas Lasso struggles to capture weak signals, \SubmissionReview{with substantial mass to the right of zero}. Increasing sparsity (lowering $q$) improves Lasso only modestly, and it still lags behind Ridge overall, as the quantiles in Table~\ref{tab:simu2} confirm. In finite samples with high sparsity, some of Lasso's mass can fall on the negative side; nevertheless, Lasso \NewRevision{places more probability mass at zero than Ridge.}}

\FinalRevision{\SubmissionReview{In the fixed-tuning simulations of Online Appendix~\ref{appendix:additional}, the Gaussian approximation from Theorem~\ref{th1_weak}(\ref{th2_finite_rho}) captures the overall shape of the Ridge histograms. Online Appendix~\ref{app:r2simu} finds that the approximation to out-of-sample $R^2$ is close to the simulated mean at low signal strengths.} The robustness simulations in Online Appendix~\ref{sec:robucheck} show that, holding sparsity fixed, weaker signals shift the comparison in Ridge's favor. The baseline ranking persists with a larger $p/n$ and with \PassTwoRevision{Bernoulli entries of $Z$} and heteroskedastic errors. \RobustnessRevision{Table~\ref{tab:robust} also considers heavy-tailed coefficient slabs and error innovations. In both cases, Ridge retains a negative median relative prediction error and a lower mean error than Lasso. Under Pareto covariates, Ridge continues to compare favorably with Lasso on average, but at $\alpha=2.1$ both methods have positive mean relative prediction errors. Ridge therefore also fails to learn weak signals on average relative to zero in this heaviest-tailed design.}}

\begin{figure}[htbp]
{\centering
\caption{Simulation Results for Ridge and Lasso in Linear DGPs\label{fg2}}
\includegraphics[width=0.7\textwidth]{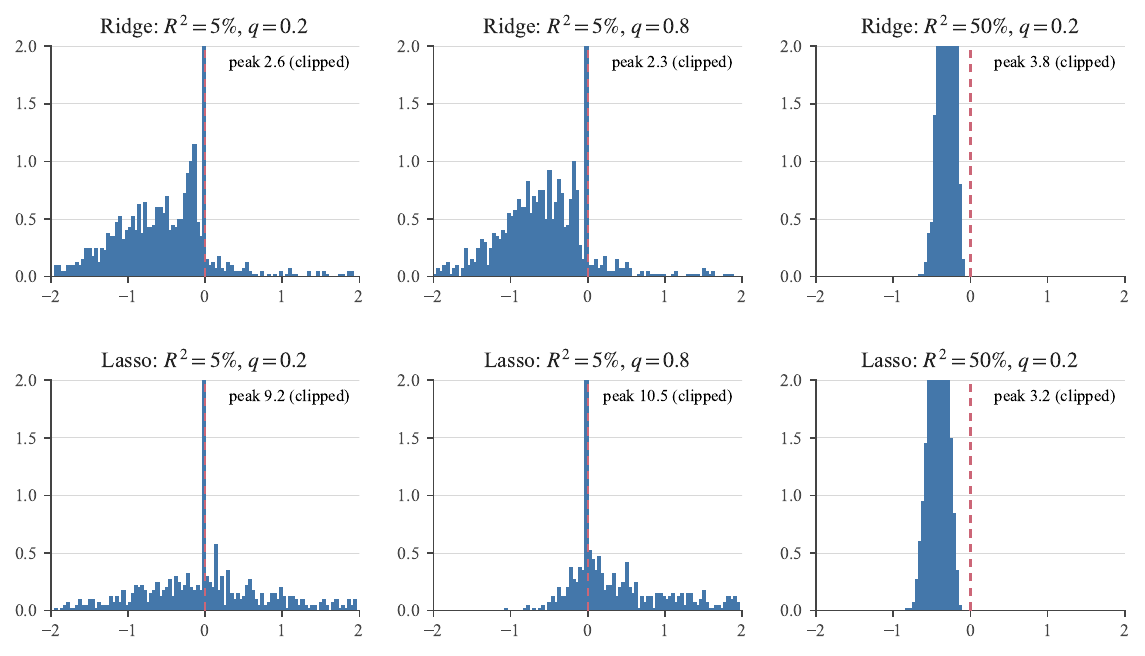}
\par}
{\footnotesize Note: The histograms depict the relative prediction error $\Delta(\hat{\be}_r(\hat{\lambda}^{K-CV}_n))$ (top) and $\Delta(\hat{\be}_l(\hat{\lambda}^{K-CV}_n))$ (bottom) following equation \eqref{Delta_beta} across $1,000$ Monte Carlo samples.
We analyze three  setups of $(R^2, q)$. {\color{SLIMcol}The red dashed line marks the y axis for reference. Bars exceeding the vertical range are truncated at the frame, with the peak density annotated in the affected panels.}\par}
\end{figure}

\begin{table}[htbp]
{\centering
\caption{Summary Statistics for Ridge and Lasso in Linear DGPs\label{tab:simu2}}
\begingroup
\scriptsize\color{GreenRevision}
\setlength{\tabcolsep}{3pt}
\renewcommand{\arraystretch}{1.06}
\noindent\begin{tabular*}{\textwidth}{@{\extracolsep{\fill}}cccccccccc@{}}
\toprule
$q$ & $R^2$ (\%) & \multicolumn{4}{c}{Lasso} & \multicolumn{4}{c}{Ridge} \\
\cmidrule(lr){3-6}\cmidrule(lr){7-10}
 & & Q1 & Q2 & Q3 & \#Zero & Q1 & Q2 & Q3 & \#Zero \\
\midrule
$0.20$ & $5$ & $-0.127$ & $0.000$ & $0.521$ & $360$ & $-0.992$ & $-0.501$ & $-0.129$ & $97$ \\
$0.80$ & $5$ & $0.000$ & $0.000$ & $0.975$ & $400$ & $-0.918$ & $-0.541$ & $-0.169$ & $88$ \\
$0.20$ & $50$ & $-0.508$ & $-0.414$ & $-0.331$ & $0$ & $-0.375$ & $-0.300$ & $-0.233$ & $0$ \\
\bottomrule
\end{tabular*}
\par
\endgroup
\par}
\smallskip
{\footnotesize Note: \textcolor{black}{The table reports quantiles and the number of computed zeros (\#Zero, out of 1,000 repetitions)} of relative prediction error $\Delta(\hat{\be}(\hat{\lambda}^{K-CV}_n))$ \NewRevision{for Ridge and Lasso.}
 \par}
\end{table}

\FloatBarrier
\subsection{Advanced Machine Learning Methods for Nonlinear Models}

{ \Academic{We next compare RF, GBRT, and NNs in nonlinear simulation designs. \FinalRevision{Our linear results highlight the importance of how regularization controls estimation noise, providing a useful perspective for interpreting these comparisons.}}}

We simulate the following DGP, expressed explicitly in element-wise form:
\begin{align}\label{eqn:generalDGP}
y_i= \sum^p_{j=1} \beta_{0,j} f(Z_{ij})+\varepsilon_i, \quad i=1,\dots,n,
\end{align}
{where $y_i$ denotes the $i$th observation of the response and $\beta_{0,j}$ the coefficient on a function $f(\cdot)$ of the predictor $Z_{ij}$. We simulate the model by setting $Z_{ij} = f^{-1}(X_{ij})$, where $X$, $\beta_0$, and $\varepsilon_i$ are drawn from the same baseline DGP as in Section~\ref{sec:linearDGP}.\footnote{We present results for $f(x) = \tan(x)$. \Academic{Cubic and hyperbolic sine transformations yield similar results.}} This construction exactly replicates the earlier simulation results when regressing $y$ on $X$. \ResponseReview{The signal-to-noise ratio is unchanged, but predicting $y$ from $Z$ now requires learning the nonlinear regression function.}}

\subsubsection{Simulations with Tree Algorithms}

{ Because single trees often underperform, ensemble methods are standard for handling complex DGPs with nonlinearities and intricate interactions. RF relies on bagging---averaging trees trained independently on bootstrap samples---whereas GBRT relies on boosting, iteratively fitting residuals from prior trees to \NewRevision{combine individual trees into an ensemble}.}

\SubmissionReview{Because $f^{-1}$ preserves predictor ranks, corresponding tree splits group the same training outcomes in both designs. We therefore report results for the linear DGP, where RF and GBRT may underperform Ridge and Lasso because their fits are piecewise constant.} \Academic{We compare the two ensemble methods with each other and with the zero predictor to assess their ability to learn weak signals.}

\Review{We repeat the experiments from Section~\ref{sec:linearDGP}, generating an additional set of $\textcolor{black}{N}=10{,}000$ out-of-sample observations to evaluate predictive performance.}
As illustrated in Figure~\ref{rfxgb}, RF demonstrates its ability to learn  weak signals when $R^2 = 5\%$, with more than half of the probability mass located to the left of the y-axis. In contrast, GBRT struggles at this signal strength level. Sparsity does not appear to significantly impact either method. Nonetheless, both methods markedly outperform the zero predictor as
 $R^2$  increases to 50\%.

\begin{figure}[htbp]
{\centering
\caption{Simulation Results for RF and GBRT in Linear DGPs\label{rfxgb}}
\includegraphics[width=0.7\textwidth]{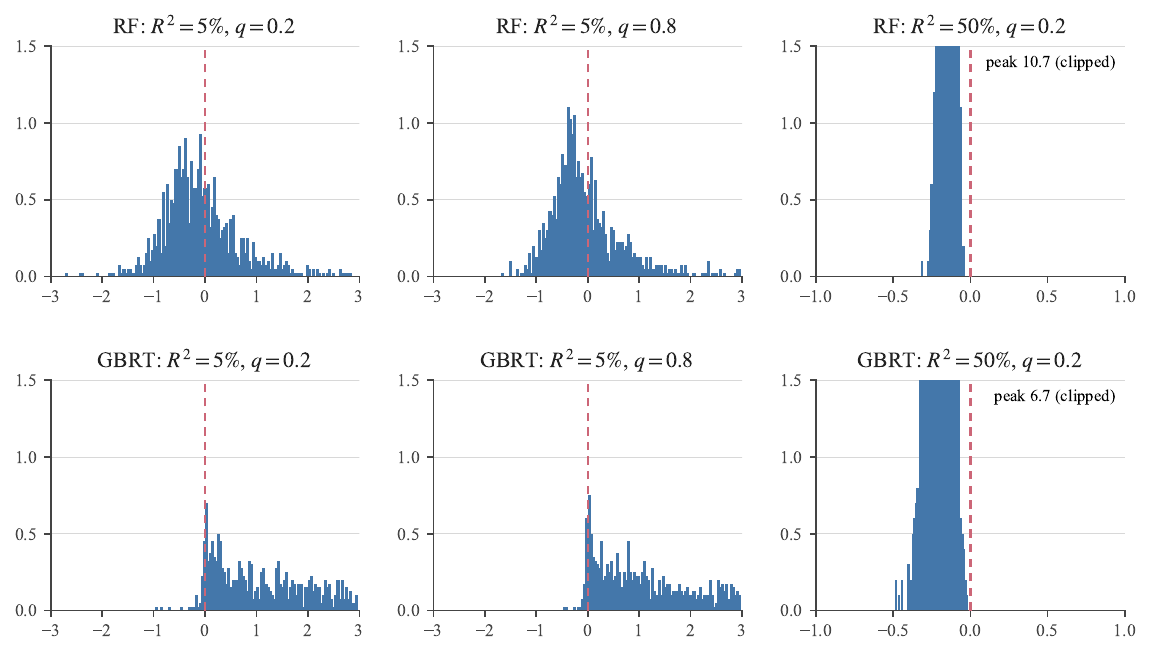}
\par}
{\footnotesize Note: The histograms depict the relative prediction error, $pn^{-1}\tau^{-2}\textcolor{black}{N^{-1}}\sum_{\textcolor{black}{i=n+1}}^{\textcolor{black}{n+N}}((y_i-\hat{y}_i)^2 -y^2_i )$, from $1,000$ Monte Carlo samples. We consider RF and GBRT in settings of $n=500$, {\color{SLIMcol}$p=300$}, $\textcolor{black}{N}= 10,000$, across three $(R^2, q)$ configurations.  The red dashed line marks the y axis for reference. {\color{SLIMcol}Bars exceeding the vertical range are truncated at the frame, with the peak density annotated in the affected panels.}\par}
\end{figure}

{ A possible explanation for the differing performance of RF and GBRT lies in their implicit regularization: we conjecture that GBRT's boosting embeds an inherent $\ell_1$-like regularization, whereas RF's bagging is analogous to $\ell_2$-regularization, echoing the parallel between boosting and the Lasso path \citep{LARS} and \PresubRevision{the connection between subsampled OLS ensembles and Ridge} \citep{lejeune2020implicit}. The number of active variables (those with non-zero importance scores) in our benchmark case ($q = 0.2$, $R^2 = 5\%$) supports this conjecture: RF uses on average all 300 features---shrinking without selecting, like Ridge---whereas GBRT selects a much sparser model with on average only 27.9 active variables, mirroring Lasso's variable selection. \Academic{This difference in variable usage is consistent with a shrinkage-based interpretation of RF's advantage in these simulations.}}

\subsubsection{Simulations with Neural Networks}

Next,
we study fully-connected feed-forward NNs.
{\PresubRevision{Still}, we fix $n=500$ and $p=300$. Such parameters lead to an input layer in the NN configured with 300 neurons.} Our chosen architecture features a single hidden layer, which includes 16 neurons.

{ \Academic{To compare $\ell_1$- and $\ell_2$-regularization, we train both networks with stochastic gradient descent under a common architecture and optimization protocol, without dropout, batch normalization, or early stopping.\footnote{Early stopping can itself regularize the fitted network; in additional simulations \PassTwoRevision{(not included here)}, it produces shrinkage toward the initial parameter values.}}}

\begin{figure}[htbp]
{\centering
\caption{Simulation Results for NNs in Nonlinear DGPs\label{simu_nn}}
\includegraphics[width=0.7\textwidth]{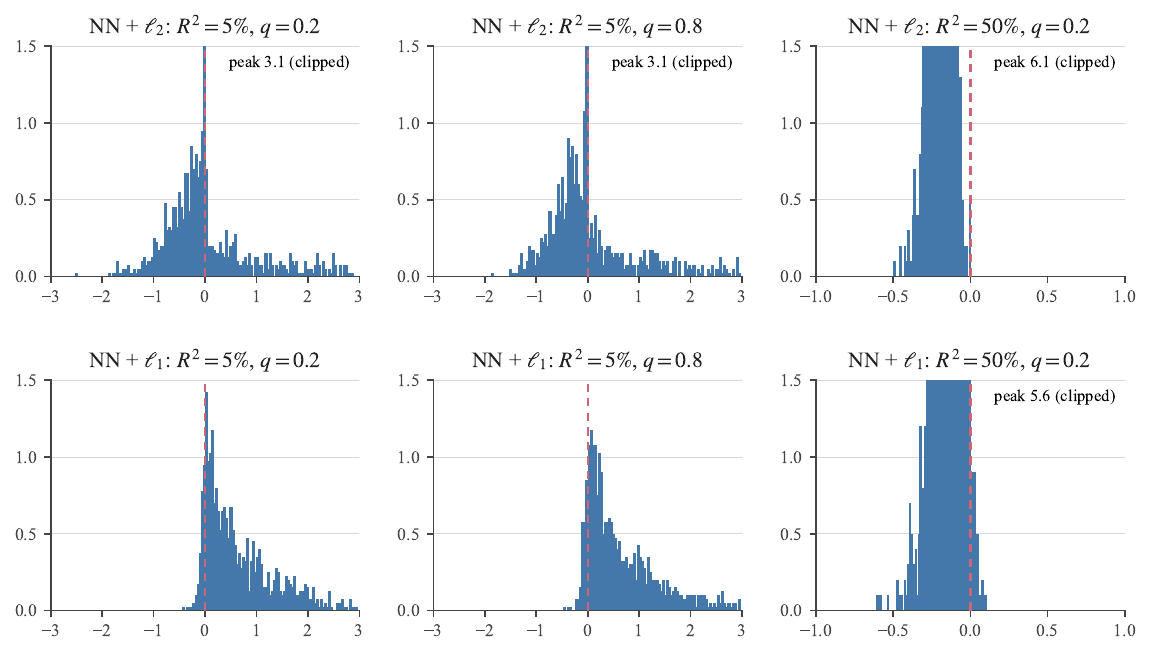}
\par}
{\footnotesize Note: The histograms show the relative prediction error, $pn^{-1}\tau^{-2} \textcolor{black}{N^{-1}}\sum_{\textcolor{black}{i=n+1}}^{\textcolor{black}{n+N}}((y_i-\hat{y}_i)^2 -y^2_i )$, across $1,000$ Monte Carlo samples, using $\ell_2$ (top) and $\ell_1$ (bottom) penalties. The settings include  $n=500$, {\color{SLIMcol}$p=300$}, $\textcolor{black}{N}= 10,000$ for three $(R^2,q)$ configurations. The red dashed line marks the y axis for reference. {\color{SLIMcol}Bars exceeding the vertical range are truncated at the frame, with the peak density annotated in the affected panels.}\par}
\end{figure}

The histograms in Figure~\ref{simu_nn} display the relative prediction errors of NNs.  \PresubRevision{With $\ell_2$ regularization, the network outperforms zero in most replications at $R^2=5\%$.} In contrast, $\ell_1$-regularization shows a notable decline in performance, which is consistent with our theoretical insights from linear models.

\PassTwoRevision{This parallel can be understood through random-features models. Specifically, if a single-hidden-layer NN has fixed random weights between the input and hidden layers, fitting the output layer with an $\ell_2$ penalty is equivalent to Ridge regression on a random feature map of the input. This equivalence allows its generalization properties to be analyzed using the theory of random-features Ridge regression, as developed in \citet{RandomFeature:Montanari}.}

{\color{SLIMcol}
\subsection{\NewRevision{Treatment-Effect Precision and Local Power}\label{sec:causal_sim}}

\PassTwoRevision{We examine how predictive performance affects treatment-effect precision and local power in a design calibrated to the Micro 2 application. We set $n=N=100$, $p=150$, and nominal $R^2=20\%$, with $q=0.2$ and $\tau=R^2/(1-R^2)$. Ridge's \ResponseReview{mean population out-of-sample $R^2$} under $h=0$ is 1.57\%, close to the 1.87\% in Micro 2. \IdentitySimRevision{In both the training and evaluation samples, we set $\Sigma_1=\Sigma_{\ep}=\I$: covariate vectors are independent with the same covariance $\Sigma_2$, and errors are independent standard Gaussian draws.} \SubmissionReview{Treatment} is assigned independently with probability $1/2$ and excluded from the prediction regressions; $W$ contains only an intercept.}

\PassTwoRevision{We conduct 1{,}000 training replications. Within each replication, we hold the coefficient vector fixed and generate 10{,}000 independent evaluation samples of size $N$. We set $\theta=h/\sqrt N$ for $h=0,-3,-5,-7$ and refit Ridge and Lasso at each value. In each evaluation sample, we regress the adjusted outcome on an intercept and treatment and conduct two-sided tests of $H_0:\theta=0$ at the 1\%, 5\%, and 10\% levels.}

\begin{table}[htbp]
{\centering
\caption{\PassTwoRevision{Size and Local Power in the Randomized Experiment}\label{tab:causal_precision_sim}}
\PresubRevision{
\par
\begingroup
\scriptsize
\setlength{\tabcolsep}{3pt}
\renewcommand{\arraystretch}{1.06}
\noindent\begin{tabular*}{\textwidth}{@{\extracolsep{\fill}}cccccc@{}}
\toprule
\PassTwoRevision{Nominal level (\%)} & \PassTwoRevision{Ridge size (\%)} & \PassTwoRevision{Lasso size (\%)} & \multicolumn{3}{c}{Rejection-rate improvement (\%)} \\
\cmidrule(lr){4-6}
 & & & $h=-3$ & $h=-5$ & $h=-7$ \\
\midrule
$1$ & \IdentitySimRevision{$1.15$} & \PassTwoRevision{$1.15$} & \IdentitySimRevision{$2.73$} & \IdentitySimRevision{$2.73$} & \IdentitySimRevision{$1.96$} \\
$5$ & \PassTwoRevision{$5.28$} & \PassTwoRevision{$5.28$} & \IdentitySimRevision{$1.94$} & \IdentitySimRevision{$1.75$} & \IdentitySimRevision{$1.01$} \\
$10$ & \PassTwoRevision{$10.32$} & \PassTwoRevision{$10.31$} & \IdentitySimRevision{$1.64$} & \IdentitySimRevision{$1.32$} & \IdentitySimRevision{$0.65$} \\
\bottomrule
\end{tabular*}
\par
\endgroup
}
\par}
\smallskip
{\footnotesize
\PassTwoRevision{Note: Size is the rejection frequency when the null is true. Rejection-rate improvement is the percentage increase in Ridge's rejection frequency relative to Lasso under each alternative. Rejection frequencies are averaged over training replications and evaluation samples.}
\par}
\end{table}

\PassTwoRevision{Ridge reduces the mean standard error of the treatment-effect estimate by about \IdentitySimRevision{1.3\%} relative to Lasso. Table~\ref{tab:causal_precision_sim} shows that both tests have size close to their nominal levels, while Ridge has higher power at every alternative and significance level considered. These results illustrate how predictive gains can improve treatment-effect estimation and testing.}
}
\FloatBarrier

\section{\texorpdfstring{\Empirical{Empirical Analysis}}{Empirical Analysis}}\label{Sec_empics}

\Empirical{We compare seven prediction methods---Ridge, Lasso, OLS/Ridgeless, RF, GBRT, and neural networks with $\ell_1$ and $\ell_2$ penalties---in six applications. Four draw on the datasets studied by \PresubCitation{\citet{Giannone:2021}}, with updates where available; the individual-stock-return application follows \citet{GKX:2020}; and the final application uses the randomized information experiment of \citet{Armand:2020}. Together they provide two examples each from finance, macroeconomics, and microeconomics.}

\Empirical{For the first five applications, \PresubRevision{we follow the splitting procedures and preprocessing conventions of} \PresubCitation{\citet{Giannone:2021}} and \citet{GKX:2020}. \textcolor{black}{The randomized experiment uses two-way cross-fitting on the same 100 random 50:50 partitions for prediction and inference, with partitions drawn independently of treatment assignment.} Covariate normalization uses training-sample means and standard deviations; model configurations and tuning grids appear in Online Appendix~\ref{app:tuning}. Table~\ref{empirics_summary} summarizes out-of-sample prediction performance. The final application then relates the Ridge--Lasso prediction comparison to treatment-effect precision.}

\subsection{Finance 1: Market Equity Premium}\label{sec:finance1}

{ In the first analysis, we predict market equity returns using 16 financial and macroeconomic predictors compiled by \PresubCitation{\citet{Goyal:2008}}, with 74 annual observations covering 1948 to 2021.\footnote{The data, sourced from Amit Goyal's website, \PresubRevision{were processed} using \PresubCitation{\citet{Giannone:2021}}'s methodology.} Although \PresubCitation{\citet{Goyal:2008}} report a consistently negative $R^2_{\text{oos}}$ for this dataset, many other studies, such as \citet{Campbell:2007}, have developed forecasting strategies with economically meaningful $R^2_{\mathrm{oos}}$ values, which translate into significant economic gains through simple market timing strategies.}

\begin{table}[htbp]
{\centering
\caption{Out-of-Sample $R^2$ Values in Empirical Studies\label{empirics_summary}}
{\scriptsize\begin{tabular*}{\textwidth}{@{\extracolsep{\fill}}lccccccc}
\toprule
& {Ridge} & {Lasso} & {OLS/Ridgeless} & {RF} & {GBRT} & {NN}($\ell_2$) & {NN}($\ell_1$) \\
\midrule
{Finance 1} & $0.80$ & $-12.19$& $-81.08$ & $1.30$ &$-14.21$ & $1.41$& $-10.31$ \\
{Finance 2}&  $0.19$ & $0.10$ & $-1.25$  & $0.10$ &$-0.30$ & $0.26$& $0.14$ \\
\hline
{Macro 1a} & $15.29$ & $15.40$ & $-1375$ & $25.04$ & $16.44$  & $16.94$&$19.09$ \\
\NewRevision{Macro 1b} & \NewRevision{$3.72$} & \NewRevision{$3.59$} & \NewRevision{$-2938.78$} & \NewRevision{$8.61$} & \NewRevision{$2.54$} & \NewRevision{$6.24$} & \NewRevision{$4.86$}\\
\multirow{2}*{{Macro 2}} & $6.58$& $-14.58$& $-837$  & $9.03$ & $1.28$ & $4.00$ & $1.92$ \\
 & (4.83)& (43.74) & (854) & (9.92) & (14.04) & (18.42) &(13.36)\\
\hline
\multirow{2}*{{Micro 1}} &$0.48$ & $-1.01$ & $-13198$  & $-1.75$& $-5.07$ & $0.49$ & $-6.77$ \\
 &   (0.84)    &   (2.01)      &   (12479)     &      (2.70) &   (6.60)   &     (0.27)   &  (17.87) \\
\textcolor{black}{Micro 2} & \textcolor{black}{$1.87$} & \textcolor{black}{$-6.75$} & \textcolor{black}{$-210.84$} & \textcolor{black}{$4.77$} & \textcolor{black}{$-1.57$} & \textcolor{black}{$0.84$} & \textcolor{black}{$-1.50$}\\
 & \textcolor{black}{(2.83)} & \textcolor{black}{(12.15)} & \textcolor{black}{(73.24)} & \textcolor{black}{(4.53)} & \textcolor{black}{(9.13)} & \textcolor{black}{(1.86)} & \textcolor{black}{(5.72)}\\
\bottomrule
\end{tabular*}}
\par}
\smallskip
{\footnotesize \NewRevision{Note: Entries are out-of-sample $R^2$ values in percent. Macro 1a uses an intercept benchmark; \PresubRevision{Macro 1b uses an autoregressive benchmark; both Macro 1 specifications pool squared errors across the same 45 windows.} \textcolor{black}{Micro 2 reports mean $R^2_{\mathrm{oos}}$ over 100 two-way cross-fitting partitions, pooling squared prediction errors from both halves within each partition, relative to the baseline OLS model.} Parentheses report standard deviations across repetitions in Macro 2, Micro 1, and Micro 2.}\par}
\end{table}
{ We revisit this exercise by following the empirical framework of \PresubCitation{\cite{Giannone:2021}}, and evaluate $R^2_{\text{oos}}$ based on 57 different predictions using annually expanding windows.\footnote{In this example, $R^2_{\text{oos}} = 1 - \sum_{t=1965}^{2021} (y_t - \hat{y}_t)^2/\sum_{t=1965}^{2021} (y_t - \bar{y}_t)^2$, where $\bar{y}_t = \sum_{s = 1948}^{t-1} y_s/(t-1948)$.} The results, summarized in Table~\ref{empirics_summary}, align with our theoretical predictions. Ridge records an $R^2_{\text{oos}}$ of 0.80\%, \Review{exceeding Lasso's} $-12.19$\%. With the smallest sample size being 17---just sufficient to run OLS with 16 predictors---OLS produces a highly negative $R^2_{\text{oos}}$ of $-81.08$\%. RF attains an $R^2_{\text{oos}}$ of 1.30\% while GBRT shows performance similar to Lasso, with an $R^2_{\text{oos}}$ of $-14.21$\%. NN($\ell_2$) achieves the highest $R^2_{\text{oos}}$ of 1.41\%, whereas NN($\ell_1$) has $-10.31$\%.}
\FloatBarrier
\subsection{Finance 2: Cross-Section of Expected Returns}
{ In our second analysis, we build upon the predictors utilized by \citet{GKX:2020} for predicting monthly individual equity returns. Our dataset spans from March 1957 to December 2021, incorporating a total of 920 covariates and averaging over 6,200 stocks per month. Following \cite{GKX:2020}, we employ an expanding-window procedure annually. Table~\ref{empirics_summary} compares model performance in terms of $R^2_{\mathrm{oos}}$, where the zero predictor serves as the benchmark.\footnote{In this pooled regression setting, we define $R^2_{\text{oos}} = 1-{\sum_{{i,t}\in \text{OOS}} (y_{i,t}-\hat{y}_{i,t})^2}/{\sum_{{i,t}\in \text{OOS}} y_{i,t}^2}$, {\color{black}where ``OOS'' denotes the stock-month observations used for evaluation.}} NN($\ell_2$) emerges as the leading model with an $R^2_{\mathrm{oos}}$ of 0.26\%, closely followed by Ridge at 0.19\%; these dominate NN($\ell_1$) at 0.14\% and Lasso at 0.10\%. \HigherOrderRevision{The large pooled training sample may reduce estimation noise, helping Lasso and NN($\ell_1$) achieve positive $R^2_{\mathrm{oos}}$.} OLS continues to be underwhelming. Among tree-based models, RF outperforms GBRT, achieving 0.10\% versus $-0.30$\%.}

\subsection{Macro 1: Macroeconomic Forecasting}

{ The prediction of US macroeconomic activity using a wide range of predictors has been a topic of significant interest since \citet{stockwatson:2002}. We use the \href{https://research.stlouisfed.org/econ/mccracken/fred-databases/}{FRED-MD} dataset compiled by \citet{Macro1data}---119 potential predictors extending from February 1960 to December 2019---to forecast the monthly growth rate of US industrial production (IP), with an evaluation methodology that aligns with the prediction procedure outlined by \PresubCitation{\citet{Giannone:2021}}. \PresubRevision{The initial training sample spans February 1960 to December 1974; expanding it annually gives 45 evaluation windows covering 1975--2019.}}

{ We start with a benchmark predictor that only uses an intercept term. \Review{All six regularized or nonlinear methods outperform this benchmark}, achieving $R^2_{\mathrm{oos}}$ values ranging from 15.29\% to 25.04\%,\footnote{In this case, the definition of $R^2_{\mathrm{oos}}$ is similar to how it is defined in the Finance 1 case.} whereas OLS overfits the data, resulting in an extremely negative $R^2_{\mathrm{oos}}$ of $-1375\%$. \NewRevision{These results indicate substantial predictive content relative to the intercept benchmark, consistent with the temporal dependence in macroeconomic time series.}

We thereby propose an alternative benchmark that incorporates lagged values of IP growth. Within each training sample, we fit an AR model to the IP growth, selecting the order based on the AIC, and use the residuals as our prediction target. As discussed in Section~\ref{sec:alterbench}, this approach combines the predictions from the AR model with those from our machine-learning methods, yielding a hybrid out-of-sample forecast,\footnote{In implementing advanced machine-learning methods alongside a linear component $W\gamma$, we adopt a methodology that parallels the one used in \eqref{eqn:newridge}. This approach is based on a DGP assumption that $\mathcal{M}_W y$ is a general function of $\mathcal{M}_W X$. This assumption plays a critical role in streamlining the implementation of these machine-learning methods, ensuring that the results are directly comparable to those obtained in linear settings. However, it is generally not equivalent to the assumption that $y - W\gamma$ is a function of $X$.} so the new benchmark becomes the direct use of AR model predictions. \NewRevision{Pooling forecast errors across 45 windows gives $R^2_{\mathrm{oos}}$ of $3.72\%$ for Ridge and $3.59\%$ for Lasso. RF achieves $8.61\%$, NN($\ell_2$) $6.24\%$, NN($\ell_1$) $4.86\%$, and GBRT $2.54\%$. OLS/Ridgeless has $R^2_{\mathrm{oos}}=-2938.78\%$. Predictive gains relative to this benchmark are smaller, and Ridge and Lasso perform similarly.}}

\subsection{Macro 2: Economic Growth Across Countries}\label{sec:macro2}

{ Next, we explore a dataset originally compiled by \citet{BARRO19941}, which includes 60 socio-economic, institutional, and geographical covariates across 90 countries, used to predict long-term economic growth as measured by the growth rate of GDP per capita from 1960 to 1985. A pivotal aspect of this analysis involves testing a key prediction of the classical Solow-Swan-Ramsey growth model, which concerns the effect of an initial (lagged) GDP per capita level on subsequent growth rates. By incorporating the logarithm of each country's GDP per capita in 1960 alongside a constant term, our prediction model includes a total of 62 potential covariates.

\PresubCitation{\citet{belloni:2013}} implement the Square-root-Lasso technique in this regression, anticipating sparsity among the control variables, and obtain a remarkably sparse model that includes a single control variable: the log of the black market premium, a measure of trade openness. In contrast, \PresubCitation{\citet{Giannone:2021}} employ a Bayesian approach with a spike-and-slab prior, concluding that a dense model, which includes all covariates, yields the best log-predictive score.

In our predictive analysis, we adopt the same empirical strategy as \PresubCitation{\citet{Giannone:2021}}: we randomly select half of the data for model estimation and assess performance on the remaining half, repeating this process 100 times. The average $R^2_{\text{oos}}$ from these 100 repetitions, in comparison to a benchmark model that includes only the intercept, is presented in Table~\ref{empirics_summary}, with standard deviations in parentheses.\footnote{{\color{black}After relabeling observations within each split,} $R^2_{\mathrm{oos}} = 1 - \sum_{\textcolor{black}{i=n+1}}^{\textcolor{black}{n+N}}{(y_i - \hat{y}_i)^2}/\sum_{\textcolor{black}{i=n+1}}^{\textcolor{black}{n+N}}{(y_i - \bar{y})^2}$, {\color{black}where $\bar{y}$ is the average outcome in the training sample $i=1,\ldots,n$.}}\textsuperscript{,}\footnote{We may also consider a benchmark model with GDP per capita in 1960 included, as predicted by theory. Interestingly, mandating this variable's inclusion reduces predictive performance in all models, resulting in a negative $R^2_{\mathrm{oos}}$ compared to a model with just an intercept.}}

\NewRevision{Ridge outperforms Lasso, RF outperforms GBRT, and NN($\ell_2$) outperforms NN($\ell_1$). Both networks have lower average $R^2_{\mathrm{oos}}$ than Ridge.} RF demonstrates strong performance, achieving an $R^2_{\mathrm{oos}}$ of 9.03\%, although it concurrently introduces a twofold increase in the variability of  $R^2_{\mathrm{oos}}$ values compared to those based on Ridge.   \Revision{Lasso exhibits substantial variation in out-of-sample $R^2$ across the 100 partitions.}

\subsection{Micro 1: Crime Rates across US States}

{ Our first microeconomic case revisits the study by \PresubCitation{\citet{Donohue:2001}}, which investigates the impact of abortion legalization post-\PresubRevision{Roe v. Wade} on the decline in crime rates, analyzing the change in log per-capita murder rates from 1986 to 1997 across 48 states, totaling 576 observations. \PresubCitation{\citet{Belloni2:2013}} expand this analysis by including a broader set of 284 control variables, such as interactions and higher-order terms, to mitigate potential confounders. They apply Lasso to select control variables, finding none selected.\footnote{\PresubCitation{\citet{Belloni2:2013}} \PresubRevision{propose} a double-Lasso estimator to make inference on the effect of abortion on murder rate. Part of their procedure involves a Lasso regression of murder rate on control variables. Notably, they use differences as the dependent variable, but observe no substantial changes when using levels instead.} Similarly, \PresubCitation{\citet{Giannone:2021}} observe from their Bayesian analysis of this regression that the posterior density is concentrated on very low probability values of the slab component, suggesting the regression model is sparse with high likelihood.}

{ \PresubRevision{We use an intercept-only benchmark, with the abortion rate and year indicators included among the 297 candidate predictors. We use 13 repetitions of eight evaluation years, drawing a fresh random split of the states for each year within each repetition. Squared prediction errors are pooled over the eight evaluation samples to compute one $R^2_{\mathrm{oos}}$ per repetition. Table~\ref{empirics_summary} reports the mean and standard deviation of these 13 values.} NN($\ell_2$) exhibits a slight edge over Ridge, attaining an $R^2_{\mathrm{oos}}$ of 0.49\% compared to Ridge's 0.48\%, while all other models demonstrate negative $R^2_{\mathrm{oos}}$ values. \NewRevision{The predictive gains over the benchmark are therefore limited.} \FinalRevision{We interpret the scarcity of significant signals reported in the literature as reflecting their weakness. The evidence does not establish whether the DGP is dense or sparse; individual signals may simply be weak. Even so, their combined predictive power should not be overlooked.}}

\endgroup

\subsection{\texorpdfstring{\FinalRevision{Micro 2: Information and Violence in Mozambique}}{Micro 2: Information and Violence in Mozambique}}\label{sec:causal_rct_emp}

\NewRevision{Our final application studies the information experiment of \citet{Armand:2020} in 206 Mozambican communities. \FinalRevision{The leader treatment provided information about a natural-gas discovery only to local leaders, \PresubRevision{whereas the community treatment, pooling the study's two community groups, extended it to residents.} We compare both randomized treatments with a common control group that received neither intervention.} \FinalRevision{We use an indicator for whether a violent event is recorded within five kilometers of a community after the intervention.}\footnote{\FinalRevision{The indicator combines records from the Armed Conflict Location and Event Data Project (ACLED) and the Global Database of Events, Language, and Tone (GDELT), taking value one if either source records such an event.}}}

\OLS{\FinalRevision{We use the original study's OLS controls $W$:} ten leader characteristics, seven community characteristics, three randomization-stratum indicators, and the corresponding lagged outcome, giving 21 variables in total. All regressions include a separate intercept. The \NewRevision{covariate matrix} $X$ contains the 149 columns \FinalRevision{used in the study's robustness analysis}, formed from leader and community characteristics, community averages of household characteristics, and their quadratic terms.}

\textcolor{black}{We compare the same seven methods using two-way cross-fitting over 100 common random 50:50 partitions, with treatment excluded from prediction. For each partition, we fit on one half to predict the other and then reverse their roles. Within each training half, we project the outcome and $X$ on $W$, fit each predictor to the residuals, and add its prediction to the $W$-only OLS forecast, which serves as the benchmark. We pool the squared prediction errors for each method and its benchmark across both held-out halves before computing one $R^2_{\mathrm{oos}}$ per partition.}

\textcolor{black}{Table~\ref{empirics_summary} reports the mean and standard deviation of $R^2_{\mathrm{oos}}$ across the 100 partitions. Ridge has mean $R^2_{\mathrm{oos}}=1.87\%$, whereas Lasso has $-6.75\%$. RF achieves $4.77\%$, GBRT $-1.57\%$, NN($\ell_2$) $0.84\%$, and NN($\ell_1$) $-1.50\%$. The minimum-norm OLS/Ridgeless fit has mean $R^2_{\mathrm{oos}}=-210.84\%$.}

\begin{table}[htbp]
\centering\color{GreenRevision}
\caption{\NewRevision{Robustness of Micro 2 Inference}}\label{tab:rct_inference}
{\scriptsize\begin{tabular*}{\textwidth}{@{\extracolsep{\fill}}lrrrrrr}
\toprule
\PassTwoRevision{Method} & \PassTwoRevision{Mean estimate} & \PassTwoRevision{Mean SE} & \PassTwoRevision{$p$-value range} & $p<1\%$ & $p<5\%$ & \FinalRevision{$p<10\%$}\\
\midrule
\multicolumn{7}{l}{\PassTwoRevision{Panel A: Leader treatment}} \\
\FinalRevision{Zero} & \FinalRevision{$-4.72$} & \FinalRevision{$3.46$} & \FinalRevision{$0.174$} & \FinalRevision{---} & \FinalRevision{---} & \FinalRevision{---}\\
\FinalRevision{Ridge} & \FinalRevision{$-4.70$} & \FinalRevision{$3.43$} & \FinalRevision{$0.081$--$0.333$} & \FinalRevision{0/100} & \FinalRevision{0/100} & \FinalRevision{4/100}\\
\FinalRevision{Lasso} & \FinalRevision{$-4.31$} & \FinalRevision{$3.65$} & \FinalRevision{$0.080$--$0.681$} & \FinalRevision{0/100} & \FinalRevision{0/100} & \FinalRevision{1/100}\\
\midrule
\multicolumn{7}{l}{\PassTwoRevision{Panel B: Community treatment}} \\
\FinalRevision{Zero} & \FinalRevision{$-8.53$} & \FinalRevision{$3.17$} & \FinalRevision{$0.008$} & \FinalRevision{---} & \FinalRevision{---} & \FinalRevision{---}\\
Ridge & \FinalRevision{$-8.43$} & \FinalRevision{$3.14$} & \FinalRevision{$0.003$--$0.023$} & 77/100 & 100/100 & \FinalRevision{100/100}\\
Lasso & \FinalRevision{$-8.18$} & \FinalRevision{$3.34$} & \FinalRevision{$0.002$--$0.261$} & 49/100 & 90/100 & \FinalRevision{96/100}\\
\bottomrule\end{tabular*}}
\par\smallskip
\parbox{\textwidth}{\footnotesize \FinalRevision{\PassTwoRevision{Note: Estimates and standard errors (SE) are in percentage points.} Each panel reports a treatment effect relative to control. \textcolor{black}{For Ridge and Lasso, estimates and standard errors are means across the same 100 two-way cross-fitting partitions used for prediction, and $p$-values are minimum--maximum ranges.} Both treatment effects use the same fitted prediction and are estimated jointly. The last three columns count significance at 1\%, 5\%, and 10\% across partitions. \CovariateSpecRevision{Zero denotes the full-sample OLS regression on the treatment indicators and $W$, corresponding to Table~1, column~(3), of \citet{Armand:2020}.}}}
\end{table}

\NewRevision{\textcolor{black}{For inference, we use the same cross-fitted Ridge and Lasso predictions.} We regress the outcome adjusted by the cross-fitted prediction based on $X$ on both treatment indicators and $W$. \FinalRevision{The zero benchmark is the original full-sample OLS regression, without cross-fitting.}} \CovAdjRevision{Theorem~\ref{th:rct_power} covers a single training and evaluation sample. The application uses each half in both roles and pools them, as in cross-fitting \citep{DML}.}

\FinalRevision{Table~\ref{tab:rct_inference} shows that Ridge's predictive advantage over Lasso is accompanied by smaller mean standard errors for both treatment effects. Ridge's precision remains close to that of the original OLS benchmark, whereas Lasso increases mean standard errors relative to this benchmark. \CovariateSpecRevision{When additional covariates have weak predictive content, estimation noise can offset the precision gains from adjustment.} \textcolor{black}{For the community treatment, the effect is significant at 1\% in 77 of the 100 partitions with Ridge, compared with 49 with Lasso, and all Ridge $p$-values are below 5\%.}}

\section{Conclusion}

\FinalRevision{We characterize the predictive performance of Ridge and Lasso in high-dimensional regressions with weak signals. Appropriately tuned Ridge improves on the zero predictor in expected prediction error, whereas Lasso does not deliver a comparable predictive gain. This limitation of Lasso persists as signals weaken further, even in highly sparse models with only one nonzero coefficient on average. Our analysis of covariate adjustment in randomized experiments connects these prediction differences to treatment-effect precision and local power.

The simulations and empirical comparisons reinforce the importance of signal strength, alongside sparsity, in choosing regularization methods. In the nonlinear simulations, RF and $\ell_2$-regularized NNs exhibit related advantages over GBRT and $\ell_1$-regularized NNs. Our empirical findings complement the analysis of \PresubCitation{\citet{Giannone:2021}} and likewise suggest caution in using Lasso in economics and finance \MustFixRevision{when incremental signals are weak}. These performance comparisons do not, by themselves, reveal the sparsity of the underlying DGP.

\SparseExpectedRevision{Future research could extend our theoretical analysis to random forests and boosted trees, examining how their regularization affects prediction under weak signals. Another direction is to study how errors from multiple first-stage estimates jointly affect the precision and bias of the final estimator in double/debiased machine learning.}

}\bibliographystyle{chicago}
\bibliography{references}

\begin{appendix}
\section{Mathematical Proofs\label{app:A}}
\PresubRevision{The lemmas cited in this appendix are in Online Appendix~\ref{app:B}.}
\begingroup
\setlength{\abovedisplayskip}{5pt plus 2pt minus 1pt}
\setlength{\belowdisplayskip}{5pt plus 2pt minus 1pt}
\setlength{\abovedisplayshortskip}{4pt plus 1pt}
\setlength{\belowdisplayshortskip}{5pt plus 1pt minus 1pt}
\setlength{\jot}{2pt}
\titlespacing*{\subsection}{0pt}{1.1\baselineskip}{0.35\baselineskip}
\subsection{Proof of Theorem~\ref{th:optimal}}
\begin{proof}
Write ``w.p.a.1'' for ``with probability approaching one.'' For random variables $X$ and $Y$, write $X\perp Y$ when they are independent and $X\overset{d}{=}Y$ when they have the same distribution.

We show that
\[
\frac{\E \|\Sigma^{1/2}_2(\E(\be_0|\X,\y)-\be_0)\|^2}{\E \|\Sigma^{1/2}_2 \be_0 \|^2} \to 1, \quad \text{as } n\to\infty.
\]
It suffices to show $\E \|\Sigma^{1/2}_2 \E(\be_0|\X,\y) \|^2=o( \E \|\Sigma^{1/2}_2 \be_0 \|^2 )$.
The uniform eigenvalue bounds on $\Sigma_2$ reduce this to $\E \|\E(\be_0|\X,\y)\|^2=o(\tau)$. It therefore suffices to prove {uniformly over $1\le i\le p$} that $\E (\E(\be_{0,i}|\X,\y))^2=o(p^{-1}\tau)$,
or, equivalently,  $   {\sup_{1\le i\le p}}\E (\E(b_{0,i}|\X,\y))^2=o(1)$.

By the inequality $\E(\E(A|\mathcal{F})^2)\leq \E(\E(A|\mathcal{G})^2)$ for $\mathcal{F}\subset \mathcal{G}$, and that $\beta_{0}$ is i.i.d., we have $\E (\E(b_{0,i}|\X,\y))^2 \le \E (\E(b_{0,i}|\X,\y,\be_{0,-i}))^2= \E (\E(b_{0,i}|\X_{\cdot,i}, \be_{0,i}\Sigma^{-1/2}_{\ep}\X_{\cdot,i}+\z ))^2$, where $z$ is defined in Assumption~\ref{asp_ep}, $\X_{\cdot,i}$ is the $i$-th column of $\X$, and $\beta_{0, -i}$ denotes \PresubRevision{the subvector of $\beta_0$} without the $i$th entry. 
Let $\mathcal{G}_{i}$ be generated by $\{\X_{\cdot,i}, \be_{0,i}\Sigma^{-1/2}_{\ep}\X_{\cdot,i}+\z\}$. By Assumption~\ref{asp_beta}, $b_{0,i}=q^{-1/2} b_{1i} b_{2i}$, where $b_{1i}\sim B(1,q)$ and $b_{2i}$ is sub-exponential with mean zero, variance $\sigma^2_{\be}$, and distribution function $F_{b_2}$. For any $M>0$, define $c_M:=\E b_{2i}\mathbf{1}_{|b_{2i}|\le M}$. Since $\E b_{2i}=0$ and $\E |b_{2i}|<\infty$, dominated convergence theorem yields $c_M=-\E b_{2i}\mathbf{1}_{|b_{2i}|> M}\to 0$ as $M\to\infty$.
Cauchy--Schwarz gives
\begin{align}
 \E (\E(b_{0,i}|\mathcal{G}_{i} ))^2
 \le& 3\E  \big(\E( b_{0,i} \mathbf{1}_{ q^{1/2}b_{0,i}\in[ -M,M] }|\mathcal{G}_{i} ) \big)^2+3\E \big(\E( b_{0,i} \mathbf{1}_{ q^{1/2}b_{0,i}> M }|\mathcal{G}_{i} ) \big)^2\notag\\
 &\quad+3\E \big(\E( b_{0,i} \mathbf{1}_{ q^{1/2}b_{0,i}< -M }|\mathcal{G}_{i} ) \big)^2=:3S_{1n}+3S_{2n}+3S_{3n}.\label{eqn:techni1}
\end{align}
Lemma~\ref{le:optimalle1} gives, for every $M>0$,
${\lim\sup_{n\to\infty}\sup_{1\le i\le p}} S_{1n}\le 4c_M^2.$ Observe that $S_{2n}=\E \big(\E( b_{0,i} \mathbf{1}_{ q^{1/2}b_{0,i}> M }|\mathcal{G}_{i} ) \big)^2\le \E b^2_{0,i}\mathbf{1}_{ q^{1/2}b_{0,i}> M }$. {The constants in Lemma~\ref{le:optimalle1} depend only on the common law of $b_{0,i}$ and the uniform eigenvalue bounds, so its estimate is uniform in $i$.} As a result, \eqref{eqn:techni1} implies
\begin{align*}
{\lim\sup_{n\to\infty}\sup_{1\le i\le p}} \E (\E(b_{0,i}|\mathcal{G}_{i} ))^2
\le  12 c_M^2+3 \E b^2_{2i}\mathbf{1}_{ b_{2i}> M }+3 \E b^2_{2i}\mathbf{1}_{ b_{2i}< -M }.
\end{align*}
Since $b_{2i}$ has finite variance, the right-hand side vanishes as {$M\to\infty$}.
\end{proof}
\subsection{Proof of Theorem~\ref{th1_weak}}\label{pf_th1_weak}
{
\begin{proof}
\MustFixRevision{Parts (\ref{th2_finite_rho})--(\ref{th2_zero_rho}) are proved under Assumption~\ref{rate}; the expected-error limit \eqref{eq:ridge_expected} is proved at the end without it.}
Let $c_n=p/n$ and define $S_n=n^{-1}\X^\top\X$, $\gamma_n=c_n\lambda_n$,
$M_n=(S_n+\gamma_n\I)^{-1}$, $\xi_n=n^{-1}\X^\top\ep$, and $\zeta_n=n^{-1}\X^\top\y$.
The first-order condition for Ridge gives $\hat\be_r(\lambda_n)=M_n\zeta_n$. Hence, by \eqref{Delta_beta},
\begin{align}\label{pf_rmt_delta_main}
\Delta(\hat\be_r(\lambda_n))
&=c_n\tau^{-2}\left(\zeta_n^\top M_n\Sigma_2M_n\zeta_n-2\be_0^\top\Sigma_2M_n\zeta_n\right). 
\end{align}
Iterating $M_n=\gamma_n^{-1}\I-\gamma_n^{-1}S_nM_n$ once gives the exact expansion
\begin{align}\label{pf_rmt_resolvent_main}
M_n=\gamma_n^{-1}\I-\gamma_n^{-2}S_n+\gamma_n^{-2}S_n^2M_n.
\end{align}
Lemma~\ref{lem:ridge_resolvent} substitutes this expansion and bounds the remainders, yielding
\begin{align}\label{pf_rmt_reduction_main}
\Delta(\hat\be_r(\lambda_n))=R_0+T_0+R_1+o_{\mathrm P}(1),
\end{align}
where $R_0=-2(\lambda\tau)^{-1}\be_0^\top\Sigma_2S_n\be_0$, $T_0=(c_n\lambda^2)^{-1}\xi_n^\top\Sigma_2\xi_n$, and $R_1=-2(\lambda\tau)^{-1}\be_0^\top\Sigma_2\xi_n$. It remains to find the probability limits of $R_0,T_0$ and the asymptotic behavior of $R_1$.

\Academic{Conditionally on $(\X,\be_0)$, $M_nS_n\be_0$ is the mean fitted coefficient vector and $M_n\xi_n$ is its noise component. The term $R_0$ is the leading scaled change in squared prediction bias relative to zero; $T_0$ is the leading scaled squared contribution from training noise, whose conditional expectation gives the leading variance contribution. The leading cross term is $R_1$.}

For $R_0$, $\be_0=\sqrt{\tau/p}\,b_0$ gives the signal quadratic form $R_0=-2(\lambda p)^{-1}b_0^\top\Sigma_2S_nb_0$. Lemma~\ref{lem:ridge_leading} applies Lemma~\ref{C_le2} conditionally on $\Z$ and then evaluates the normalized trace of $\Sigma_2S_n$, yielding
\begin{align}\label{pf_rmt_R0_main}
R_0\pto-\frac{2\theta_2\sigma_x^4\sigma^2_{\be}}{\lambda}.
\end{align}
For $T_0$, write $\ep=\Sigma_{\ep}^{1/2}\z$ and set $H_n=(np)^{-1}\Sigma_{\ep}^{1/2}\X\Sigma_2\X^\top\Sigma_{\ep}^{1/2},\qquad T_0=\lambda^{-2}\z^\top H_n\z$. Thus $T_0$ is a quadratic form in the noise vector, and Lemma~\ref{lem:ridge_leading} yields
\begin{align}\label{pf_rmt_T0_main}
T_0=\lambda^{-2}\operatorname{Tr}(H_n)+o_{\mathrm P}(1)\pto
\frac{\theta_1\theta_2\sigma_x^4\sigma^2_{\ep}}{\lambda^2}.
\end{align}

Finally, $R_1=-2(\lambda\tau n)^{-1}\be_0^\top\Sigma_2\X^\top\ep$ has mean zero given $(\X,\be_0)$. Lemma~\ref{lem:ridge_boundary} gives
\begin{align}\label{pf_rmt_R1_var_main}
\operatorname{Var}(R_1)
=\frac{4}{\lambda^2n\tau}\frac{\operatorname{Tr}(\Sigma_{\ep}\Sigma_1)}{n}\,\sigma^2_{\be}\frac{\operatorname{Tr}(\Sigma_2^3)}{p}.
\end{align}
{\color{RevisionColor}
Combining \eqref{pf_rmt_reduction_main}, \eqref{pf_rmt_R0_main}, and \eqref{pf_rmt_T0_main} gives $\Delta(\hat\be_r(\lambda_n))=\alpha^*+R_1+o_{\mathrm P}(1)$.
For the first claim, let $n\tau\to\rho\in(0,\infty)$ under Assumption~\ref{asp_Sigma}(\ref{asp_Sigma_t5}). Lemma~\ref{lem:ridge_boundary} gives
\begin{align}\label{pf_rmt_R1_clt_main}
\sqrt{n\tau}\,R_1\dto\mathcal N(0,V_\lambda),
\qquad V_\lambda:=\frac{4\sigma_\ep^2\theta_1\sigma_\be^2\theta_5}{\lambda^2}>0.
\end{align}
The lemma applies conditional Berry--Esseen to the weighted sum of independent noise coordinates. Slutsky's theorem gives $\Delta(\hat\be_r(\lambda_n))\dto\mathcal N(\alpha^*,V_\lambda/\rho)$, proving the first claim.

For the second claim, $n\tau\to\infty$. The normalized traces in \eqref{pf_rmt_R1_var_main} are bounded, so Chebyshev's inequality gives $R_1=o_{\mathrm P}(1)$. The same decomposition yields $\Delta(\hat\be_r(\lambda_n))\pto\alpha^*$.

For the third claim, suppose that $n\tau\to0$ and Assumption~\ref{asp_Sigma}(\ref{asp_Sigma_t5}) holds. The normalized limit \eqref{pf_rmt_R1_clt_main} remains valid. Since $\alpha^*$ is fixed,
\[
\sqrt{n\tau}\,\Delta(\hat\be_r(\lambda_n))
=\sqrt{n\tau}\,R_1+o_{\mathrm P}(1)
\dto\mathcal N(0,V_\lambda).
\]
The limiting distribution is continuous and symmetric about zero, so
$\mathrm P\{\Delta(\hat\be_r(\lambda_n))<0\}\to1/2$.
}
{\color{GreenRevision}
\SparseExpectedRevision{For expected error, we replace Assumption~\ref{rate} by $\tau\to0$ and $\liminf c_n>0$.}
Independence and $\E\be_0\be_0^\top=(\tau\sigma_\be^2/p)\I$ give
\begin{equation}\label{eq:ridge_expected_exact_new}
\E\Delta(\hat\beta_r(\lambda_n))=\frac{c_n}{\tau^2}\E\left[
 \frac{\tau\sigma_\be^2}{p}
 \operatorname{Tr}\{\Sigma_2(\gamma_n^2M_n^2-\I)\}
 +\frac1{n^2}\operatorname{Tr}
   (\Sigma_2M_n\X^\top\Sigma_\ep\X M_n)\right].
\end{equation}
The fourth design moment gives $\E\operatorname{Tr}(S_n^2)\le Cp(n+p)/n$. The inequality $0\le(1+x)^{-2}-1+2x\le3x^2$ for $x\ge0$ implies $0\preceq\gamma_n^2M_n^2-\I+2\gamma_n^{-1}S_n\preceq3\gamma_n^{-2}S_n^2$. \SparseExpectedRevision{Thus, replacing $\gamma_n^2M_n^2-\I$ by $-2\gamma_n^{-1}S_n$ in the first term of \eqref{eq:ridge_expected_exact_new} incurs an error of order $O(\tau(1+c_n^{-1}))=O(\tau)$.}
For the variance, the resolvent identity and spectral bounds give
\begin{align*}
 \E\left\|\frac1{n\gamma_n}
       \Sigma_\ep^{1/2}\X\Sigma_2^{1/2}\right\|_F^2
 &\le\frac{Cp}{n\gamma_n^2},\\
 \E\left\|\frac1n\Sigma_\ep^{1/2}\X
       (M_n-\gamma_n^{-1}\I)\Sigma_2^{1/2}\right\|_F^2
 &\le\frac{C}{n\gamma_n^3}\E\operatorname{Tr}(S_n^2).
\end{align*}
\SparseExpectedRevision{By Cauchy--Schwarz, replacing $M_n$ by $\gamma_n^{-1}\I$ in the variance term gives normalized expected error $O(\sqrt{\tau(1+c_n^{-1})}+\tau(1+c_n^{-1}))=O(\sqrt\tau+\tau)$.}
Since $\gamma_n=c_n\lambda/\tau$,
\[
 \E\Delta(\hat\beta_r(\lambda_n))=
 \frac{\operatorname{Tr}(\Sigma_2^2)}p
 \left\{-\frac{2\sigma_\be^2}{\lambda}
              \frac{\operatorname{Tr}(\Sigma_1)}n
       +\frac1{\lambda^2}
              \frac{\operatorname{Tr}(\Sigma_\ep\Sigma_1)}n\right\}
 +O(\sqrt\tau+\tau).
\]
\SparseExpectedRevision{The bounds are independent of $q$, and the trace limits and $\tau\to0$ prove \eqref{eq:ridge_expected}.}
}
\end{proof}
}

{
\subsection{Proof of Corollary~\ref{ridgeless}}
\begin{proof}
Let $\X^\dagger$ be the Moore--Penrose inverse and $P_X=\X\X^\dagger$. Since $P_X\X=\X$,
$\X\{\hat\be_r(0)-\be_0\}=P_X\ep$ and
$\|\hat\be_r(0)-\be_0\|^2\ge \ep^\top P_X\ep/\|\X\|^2$.
The moment bounds in Lemmas~\ref{C_le2}, \ref{C_le3}, and \ref{le_extreme_eigen} imply that, for some fixed constants $c,C>0$,
$\|\X\|_{\mathrm F}^2\ge cnp$ and
$\|\X\|^2\le C(n+p)$ w.p.a.1. Consequently,
$\operatorname{rank}(\X)\ge \|\X\|_{\mathrm F}^2/\|\X\|^2\ge cnp/(n+p)$ w.p.a.1, and in particular $\operatorname{rank}(\X)\to\infty$ in probability.
Conditional on $\X$, set
$B_X=\Sigma_{\ep}^{1/2}P_X\Sigma_{\ep}^{1/2}$. The eigenvalue bounds imply
$\operatorname{Tr}(B_X)\ge c_{\ep}\operatorname{rank}(\X)$ and
$\|B_X\|_{\mathrm F}^2\le C\operatorname{rank}(\X)$. Lemma~\ref{C_le2}, applied to $\ep=\Sigma_{\ep}^{1/2}\z$, therefore gives
$\ep^\top P_X\ep=\z^\top B_X\z
=\operatorname{Tr}(B_X)+O_{\mathrm P}(\|B_X\|_{\mathrm F})$, and hence
$\ep^\top P_X\ep/\operatorname{Tr}(B_X)=1+o_{\mathrm P}(1)$ because $\|B_X\|_{\mathrm F}/\operatorname{Tr}(B_X)\le C\operatorname{rank}(\X)^{-1/2}=o_{\mathrm P}(1)$. The lower eigenvalue bound on $\Sigma_2$ therefore yields, for another fixed $c>0$,
$\|\Sigma_2^{1/2}\{\hat\be_r(0)-\be_0\}\|^2\ge cnp/(n+p)^2=c\,c_n/(1+c_n)^2$ w.p.a.1.
On the other hand, $\|\Sigma_2^{1/2}\be_0\|^2=O_{\mathrm P}(\tau)$. If $c_n$ remains bounded, $\tau=o\{c_n/(1+c_n)^2\}$; if $c_n\to\infty$, the same conclusion follows from $c_n\tau(\log p)^4\to0$. Thus the baseline term is $o_{\mathrm P}\{c_n/(1+c_n)^2\}$ and, for some fixed $c>0$, $\Delta(\hat\be_r(0))\ge c\,c_n^2/\{(1+c_n)^2\tau^2\}$ w.p.a.1. The right-hand side diverges because $c_n\to c_0\in(0,\infty]$, proving $\Delta(\hat\be_r(0))\pto\infty$.

\Academic{The bounds hold simultaneously for every least-squares solution $\hat{\be}$: $\X\hat{\be}=P_X\y$ implies $\X(\hat{\be}-\be_0)=P_X\ep$. Thus every feasible linear interpolator has the same divergence.}
\end{proof}
}
\subsection{Proof of Theorem~\ref{CV}}
\begin{proof}
Write $\hat{\be}^i_{\lambda_n}:=\hat{\be}^{i}_r(\lambda_n)$ and define
$\hat{R}^{K-CV}(\lambda_n):=\frac{1}{n}\sum^{K}_{i=1}\|\y_{(i)}-\X_{(i)}\hat{\be}^{i}_{r}(\lambda_n)\|^2.$
{Let $n_{-i}=n(K-1)/K$. }
Lemmas~\ref{C_le2}, \ref{C_le3} and \ref{le_extreme_eigen} give, w.p.a.1,
\begin{align}
    &{n^{-1}}\|\X^\top_{(-i)} \X_{(-i)}\| \le n^{-1} C_2 \|\Z^\top_{(-i)}\Z_{(-i)}\| \le C_2 (1+\sqrt{c_n})^2, \quad i=1,\dots,K, \label{cv_pf_E1}\\
&n^{-1}\|\ep\|^2\le 2\sigma^2_{\ep} \quad \text{and}\quad n^{-1}\|\y\|^2 \le 2\sigma^2_{\ep}. \label{cv_pf_E2}
\end{align}
\FinalRevision{The bound in \eqref{cv_pf_E1} uses the smaller training-fold size. With $b=(K-1)/K<1$, the spectral edge for bounded $c_n$ is $(\sqrt b+\sqrt{c_n})^2$. For $c_n\to\infty$, \citet{Pan:2012} gives $n^{-1}\|\Z_{(-i)}^\top\Z_{(-i)}\|=c_n+2\sqrt{bc_n}+o_{\mathrm P}(\sqrt{c_n})$. Both bounds are below $(1+\sqrt{c_n})^2$ w.p.a.1.}
These bounds and Lemma~\ref{CV_le0.1} give
\begin{align}\label{cv_le0.1_eq}
\inf_{\lambda \in [\epsilon,\tilde{c}\tau^{-1}]} pn^{-1}\tau^{-2}\left\{ \hat{R}^{K-CV}(\lambda)-\frac{1}{n}\|\ep\|^2-\|\Sigma^{1/2}_2\be_0 \|^2\right\}>0,
\end{align}
w.p.a.1 for some $\tilde{c}>0$. For fixed $\lambda>0$, the same lemma gives
\begin{align}\label{cv_eq1}
pn^{-1}\tau^{-2}\left\{\hat{R}^{K-CV}(\tau^{-1}\lambda)-\frac{1}{n}\|\ep\|^2-\|\Sigma^{1/2}_2\be_0 \|^2\right\}\pto \frac{2(K-1)}{K}\theta_2\sigma^4_x\left(\frac{\sigma^2_{\ep}}{2\lambda^2}-\frac{\sigma^2_{\be}}{\lambda}\right).
\end{align}
Using \eqref{cv_eq1} and $\lambda^{opt}$'s definition, {$pn^{-1}\tau^{-2}\left\{\hat{R}^{K-CV}(\tau^{-1}\lambda^{opt})-\frac{1}{n}\|\ep\|^2-\|\Sigma^{1/2}_2\be_0 \|^2\right\}<0$ w.p.a.1.} By \eqref{cv_le0.1_eq}, the minimizer of $\hat{R}^{K-CV}(\lambda)$ satisfies \(\hat{\lambda}^{K-CV}_n\ge \tilde{c}\tau^{-1}\), w.p.a.1, so
$\hat{\lambda}^{K-CV}_n=\argmin_{\Review{\lambda_n\in [\tilde{c}\tau^{-1},\infty]}}\hat{R}^{K-CV}(\lambda_n)$.
Also, $\tau^{-1}\lambda^{opt}\notin [\epsilon, \tilde{c}\tau^{-1}]$, so $\lambda^{opt} \geq \tilde{c}$.

Next, we re-parametrize the above optimization problem: $
\widetilde{\mu}=\argmin_{\mu\in [0,\tilde{c}^{-1}]}\widetilde{R}(\mu)$, {where} $\widetilde{R}(\mu):=\hat{R}^{K-CV}(\tau^{-1}\mu^{-1}),$
and we extend the domain of $\widetilde{R}(\cdot)$ to include $0$: \(\widetilde{R}(0):= \lim_{\mu\rightarrow 0}\widetilde{R}(\mu) = \|\y\|^2/n\).
Lemma~\ref{cv_le2} implies that \(pn^{-1}\tau^{-2}\widetilde{R}(\mu)\) satisfies stochastic equicontinuity.
\FinalRevision{At the endpoint, $\widetilde R(0)=n^{-1}\|y\|^2$ and the fourth-moment bounds give
\[
\frac{c_n}{\tau^2}\left\{\widetilde R(0)-\frac{\|\ep\|^2}{n}
-\be_0^\top\Sigma_2\be_0\right\}
=O_{\mathrm P}\!\left(\frac{c_n}{\sqrt n\,\tau}
+\frac{c_n}{\sqrt n\,\tau^{3/2}}\right)=o_{\mathrm P}(1).
\]}Using this fact and \PresubRevision{Theorem 2.1 of \citet{Whitney:1991}}, the convergence of
\begin{align*}
&pn^{-1}\tau^{-2}\left\{\widetilde{R}(\mu)-\frac{1}{n}\|\ep\|^2- \|\Sigma^{1/2}_2\be_0 \|^2\right\}\\
&\quad\pto \frac{2(K-1)}{K}\theta_2\sigma^4_x\left(\frac{\sigma^2_{\ep}\mu^2}{2}-{\sigma^2_{\be}}\mu\right)
\end{align*}
holds uniformly on \([0,\tilde{c}^{-1}]\). The limit has unique nonzero minimizer \((\lambda^{opt})^{-1}\), so
$\widetilde{\mu}\pto (\lambda^{opt})^{-1}$ and $\widetilde{\mu} = \tau^{-1} (\hat{\lambda}^{K-CV}_n)^{-1}$, w.p.a.1, {giving $\hat{\lambda}^{K-CV}_n/\lambda_n^{opt} \pto 1$.}

Now we prove $\Delta(\hat{\beta}_r(\hat{\lambda}^{K-CV}_n))-\Delta(\hat{\beta}_r({\lambda}^{opt}_n))\pto 0$.
Write $\hat{\beta}_{cv}=\hat{\beta}_r(\hat{\lambda}^{K-CV}_n)$ and $\hat{\beta}_{opt}=\hat{\beta}_r(\lambda^{opt}_n)$. It suffices to prove
$c_n \tau^{-2}(\|\Sigma_2^{1/2}(\hat{\beta}_{cv}-\beta_0)\|^2-\|\Sigma_2^{1/2}(\hat{\beta}_{opt}-\beta_0)\|^2)=o_{\mathrm P}(1).$
By direct calculation, we have
\begin{align}
&c_n \tau^{-2}\big(\|\Sigma_2^{1/2}(\hat{\beta}_{cv}-\beta_0)\|^2-\|\Sigma_2^{1/2}(\hat{\beta}_{opt}-\beta_0)\|^2\big)\notag\\
=&c_n \tau^{-2}\big(\hat{\beta}_{cv}^\top \Sigma_2 \hat{\beta}_{cv}-\hat{\beta}_{opt}^\top \Sigma_2 \hat{\beta}_{opt}+2(\hat{\beta}_{opt}-\hat{\beta}_{cv})^\top\Sigma_2 \beta_0\big)\label{cv_le3_toprove}\\
=&c_n \tau^{-2}\big((\hat{\beta}_{cv}-\hat{\beta}_{opt})^\top \Sigma_2 \hat{\beta}_{cv}+\hat{\beta}_{opt}^\top \Sigma_2 (\hat{\beta}_{cv}-\hat{\beta}_{opt})+2(\hat{\beta}_{opt}-\hat{\beta}_{cv})^\top\Sigma_2 \beta_0\big)=:A_1+A_2+A_3.\notag
\end{align}
{Lemma~\ref{cv_le3} proves that each of these terms is $o_{\mathrm P}(1)$, which completes the proof.}
\end{proof}
\subsection{Proof of Theorem~\ref{th1_Lasso_weak}}
\begin{proof}
Write $\hat{\be}:=\hat{\be}_l(\lambda_n)$, $C_\alpha:=\overline{\kappa}C_{\lambda}$ and $c_\alpha:=\underline{\kappa}C_{\lambda}$.

First suppose $C_{\lambda_n}\to C_{\lambda}\in(0,\infty)$.
Set $\delta^*_1:=2\sqrt{\sigma^2_{\ep}\theta_1}$ and, for any $\delta_2$, let $\mu(\sigma_x\sigma_{\be},\delta^*_1,\delta_2):=\frac{\delta^*_1\delta_2/2-\sigma_x^2\sigma_{\be}^2\theta_4}{2\sigma_{\ep}^2\theta_3}$. Moreover, define $\delta^*_2  = 2\sigma^2_x\sigma^2_{\be}\theta_4/\delta^*_1$ and $C^{\phi}_n = c_n \tau^{-1}\sigma^2_x\sigma^2_{\be}$, respectively.
Let $d_n:=c_n\tau^{-1}\left(\tau^{-1/2}\|\Sigma_2^{1/2}(\hat\be-\be_0)\|-\sigma_x\sigma_{\be}\right)$. \Academic{By Lemma~\ref{C_le2}, Assumption~\ref{asp_Sigma}(\ref{asp_Sigma_s2}), and the rate conditions of Theorem~\ref{th1_Lasso_weak}}, $\|\Sigma_2^{1/2}\be_0\|^2=\tau\sigma_x^2\sigma_{\be}^2+o_{\mathrm P}(c_n^{-1}\tau^2)$. Moreover, the definition of $d_n$ implies $\|\Sigma_2^{1/2}(\hat\be-\be_0)\|=\tau^{1/2}\sigma_x\sigma_{\be}+c_n^{-1}\tau^{3/2}d_n$.
Consequently, whenever $d_n=O_{\mathrm P}(1)$,
\begin{align}\label{eq:lasso_radial_risk}
\Delta(\hat\be)
&=2\sigma_x\sigma_{\be}d_n+c_n^{-1}\tau d_n^2+o_{\mathrm P}(1)
=2\sigma_x\sigma_{\be}d_n+o_{\mathrm P}(1).
\end{align}
For part (b), it suffices to show that, for some small $\epsilon>0$, w.p.a.1,
\begin{align}\label{eqn:toprovewLasso}
\frac{c_{\alpha}}{2\sigma_{\be}\sigma_x}+\epsilon\le c_n\tau^{-1}(\tau^{-1/2}\|\Sigma^{1/2}_2(\hat{\be}-\be_0)\|-\sigma_x\sigma_{\be})\le \frac{C_{\alpha}}{2\sigma_{\be}\sigma_x}-\epsilon.
\end{align}
Indeed, the fixed margins in \eqref{eqn:toprovewLasso}, together with \eqref{eq:lasso_radial_risk}, place $\Delta(\hat\be)$ between $c_\alpha$ and $C_\alpha$ w.p.a.1.

Define ${\w}=\tau^{-3/2}\Sigma^{1/2}_2(\be-\be_0)$. \FinalRevision{Then \eqref{eqn:estimators} with $A=l$ becomes}
\begin{align*}
\hat{w}=\argmin_{{\w}}\frac{c_n}{n}\|\tau^{1/2}\Sigma^{1/2}_1\Z{\w}-\tau^{-1}\ep\|^2+\frac{c_n\tau^{-1/2}\lambda_n}{\sqrt{n}}\|\Sigma^{-1/2}_{2}{\w}+\tau^{-3/2}\be_0\|_1-\frac{c_n\tau^{-2}}{n}\|\ep\|^2-C^\phi_n.
\end{align*}
The two subtracted terms do not depend on $\w$ and hence do not change the optimizer. In addition, $c_n\|\hat\w\|-c_n\tau^{-1}\sigma_x\sigma_{\be}=d_n$, so \eqref{eqn:toprovewLasso} is exactly a localization statement for the norm of the optimizer in the transformed problem.

Lemma~\ref{th_lasso_weak_key}, which applies CGMT to the transformed problem, shows that \eqref{eqn:toprovewLasso} follows if the two scalar min--max values in \eqref{th1_Lasso_weak_le5_eq0} are strictly separated. Let $Q_n(\alpha,\delta,\gamma)$ denote the objective function in the following min--max problem:
\begin{align}
&\min\limits_{ \alpha\in K_{\alpha}}{\sup}_{\gamma>0\atop 0\le\delta \le 4\tau^{-1}\sqrt{C_1C_{\ep}} } -\frac{c_n\delta^2}{4}\mu_n(\alpha,\delta)+\frac{c_n}{n}(\tau^{1/2}\alpha\g-\tau^{-1}\Sigma^{-1/2}_{1}\ep)^{\top}(\Sigma^{-1}_{1}-\mu_n(\alpha,\delta)\I)^{-1}\notag\\*&\times(\tau^{1/2}\alpha\g-\tau^{-1}\Sigma^{-1/2}_{1}\ep)
-\frac{c_n\gamma}{2}+\frac{c_n\gamma \tau^{-3}}{2\alpha^2}\be_0^\top\Sigma_2\be_0+\frac{c_n\tau^{-1}\delta}{\sqrt{n}}\h^{\top}\Sigma^{1/2}_2\be_0\label{th1_Lasso_weak_eq5}\\&-\min_{\|\v\|_{\infty}\le 1}\frac{c_n\alpha^2}{2\gamma}\left\| {n^{-1/2}\tau^{-1/2}\lambda_n}\Sigma^{-1/2}_{2}\v-{n^{-1/2}\tau^{1/2}}\delta\h-\frac{\gamma}{\alpha^2}\tau^{-3/2}\Sigma^{1/2}_{2}\be_0 \right\|^2-\frac{c_n\tau^{-2}}{n}\|\ep\|^2-C^{\phi}_n\mathpunct{\PresubRevision{,}}\notag
\end{align}
where $K_{\alpha}:=\{\alpha | c_n\alpha-c_n\tau^{-1}\sigma_x\sigma_{\be}\in \PresubRevision{[c_{\alpha}/(4\sigma_{\be}\sigma_x),\,C_{\alpha}/(\sigma_{\be}\sigma_x)]}\}$, \( \mu_n \) is defined in \eqref{mu_n}, and \( \g \in \R^n \) and \( \h \in \R^p \) are standard Gaussian vectors independent of the other random variables.
Under the reparameterization $\gamma=\tau^{-1}\gamma_1$, $\delta=\tau^{-1}\delta^*_{1}+\delta^*_2+c_n^{-1/2}\delta_3$, and $\alpha=\tau^{-1}\sigma_x\sigma_{\be}+c_n^{-1}\alpha_2$, define
\begin{align}\label{th1_Lasso_weak_eq6}
\tilde{Q}_n(\alpha_2,\delta_3,\gamma_1):=Q_n\left(\tau^{-1}\sigma_x\sigma_{\be}+c_n^{-1}\alpha_2,\tau^{-1}\delta^*_{1}+\delta^*_2+c_n^{-1/2}\delta_3,\tau^{-1}\gamma_1\right).
\end{align}
Here $\delta_3\in K_{\delta_3}:=[-c_n^{1/2}(\tau^{-1}\delta^*_1+\delta^*_2), 4c_n^{1/2}\tau^{-1}\sqrt{C_1C_{\ep}}-c_n^{1/2}(\tau^{-1}\delta^*_1+\delta^*_2)]$. \PresubRevision{The required auxiliary-cost separation is that, with probability approaching one,}
\begin{align}\label{th1_Lasso_weak_le5_eq0}
&\min\limits_{\alpha_2\in [\frac{c_{\alpha}}{4\sigma_{\be}\sigma_x},\frac{C_{\alpha}}{\sigma_{\be}\sigma_x}]}\mathop{\FinalRevision{\sup}}\limits_{\gamma_1>0\atop\delta_3\in K_{\delta_3}}\tilde{Q}_n(\alpha_2,\delta_3,\gamma_1)<-\frac{C_{\lambda}}{8C_2}+\eta\notag,\\*
&\min\limits_{\alpha_2\in [\frac{c_{\alpha}}{4\sigma_{\be}\sigma_x},\frac{c_{\alpha}}{2\sigma_{\be}\sigma_x}+\epsilon]\cup[\frac{C_{\alpha}}{2\sigma_{\be}\sigma_x}-\epsilon,\frac{C_{\alpha}}{\sigma_{\be}\sigma_x}]}\mathop{\FinalRevision{\sup}}\limits_{\gamma_1>0\atop\delta_3\in K_{\delta_3}} \tilde{Q}_n(\alpha_2,\delta_3,\gamma_1) >-\frac{C_{\lambda}}{9C_2}-\eta,
\end{align}
for some small $\epsilon>0$ and every small $\eta>0$. \PresubRevision{Lemma~\ref{th_lasso_weak_key} transfers this separation to \eqref{eqn:toprovewLasso}, w.p.a.1.} Lemma~\ref{th1_Lasso_weak_le5} proves \eqref{th1_Lasso_weak_le5_eq0}, completing part (b).

{Next consider $C_{\lambda_n}\to0$. Lemma~\ref{th1_Lasso_weak_zero_le5} gives $d_n\pto0$ for the unrestricted transformed Lasso problem. The exact radial identity underlying \eqref{eq:lasso_radial_risk} therefore yields
$\Delta(\hat\be_l(\lambda_n))=2\sigma_x\sigma_\be d_n+c_n^{-1}\tau d_n^2+o_{\mathrm P}(1)\pto0$, which proves part (a).

\ProofFix{\Academic{For $C_{\lambda_n}\to\infty$, Lemma~\ref{lem:lasso_diverging} gives $d_n\pto\infty$.} \Academic{\PresubRevision{The exact radial identity underlying \eqref{eq:lasso_radial_risk} gives}}}
{\color{PROOFcol}$\Delta(\hat\be_l(\lambda_n))=2\sigma_x\sigma_\be d_n+c_n^{-1}\tau d_n^2+o_{\mathrm P}(1)$.} \ProofFix{\Academic{Since $d_n\pto\infty$ and the quadratic term is nonnegative, this proves part (c).}}}

{\color{GreenRevision}
It remains to prove the expectation assertion in
Theorem~\ref{th1_Lasso_weak}. Fix any deterministic penalty sequence
$\lambda_n>0$, retain $C_{\lambda_n}$ from
\eqref{th1_Lasso_weak_tuning}, and define
\[
 s_\beta=\left(\frac{\be_0^\top\Sigma_2\be_0}{\tau}\right)^{1/2},
 \qquad
 d_\beta=\frac{c_n}{\tau}
 \left\{\tau^{-1/2}\|\Sigma_2^{1/2}(\hat\be_l(\lambda_n)-\be_0)\|
 -s_\beta\right\}.
\]
The definition of $\Delta$ gives the exact identity and deterministic
bound
\[
 \Delta(\hat\be_l(\lambda_n))=2s_\beta d_\beta
       +\frac{\tau}{c_n}d_\beta^2,
 \qquad
 [\Delta(\hat\be_l(\lambda_n))]^-
 \le \frac{c_n}{\tau^2}\be_0^\top\Sigma_2\be_0,
 \quad x^-:=\max\{-x,0\}.
\]
For fixed $a>0$ and $C_{\lambda_n}$ bounded or diverging,
Lemma~\ref{lem:lasso_conditional_lower_tail} and its moment bounds give
\[
 \E\{[\Delta(\hat\be_l(\lambda_n))]^-\}
 \le 2s_+a+C_A\frac{c_n}{\tau}
 \left\{p^{-A}+\frac{(\log p)^2}{n}\right\}
 =2s_+a+o(1),
\]
where $s_+<\infty$ is the fixed upper bound from that lemma and $A$
is sufficiently large. Every subsequence of $C_{\lambda_n}$
has a further subsequence that is bounded or tends to infinity;
letting $a\downarrow0$ therefore proves
$\E\{[\Delta(\hat\be_l(\lambda_n))]^-\}\to0$ for every deterministic
sequence $\lambda_n>0$. \PassTwoRevision{Applying this conclusion to a deterministic
sequence whose expected relative prediction errors are within $1/n$ of the infimum
shows that the limit inferior of $\inf_{\lambda>0}\E\Delta(\hat\be_l(\lambda))$ is nonnegative.}
Conversely, comparison of the Lasso objective with its value at zero gives
$\|\hat\be_l(\lambda)\|_1\le\|y\|^2/(\sqrt n\,\lambda)$.
For each fixed sample size, $\E\|y\|^4<\infty$ and
$\E\|\be_0\|^2<\infty$, so Cauchy--Schwarz implies
$\E\Delta(\hat\be_l(\lambda))\to0$ as $\lambda\to\infty$.
Thus the infimum is at most zero, proving expectation convergence.}
\end{proof}
\subsection{Proof of Proposition~\ref{Rsqure}}\label{Pf_pro_Rsquare}
\begin{proof}
Let $\mathcal T$ be generated by the training sample and $\be_0$, write $\hat\be=\hat\be_r(\lambda_n^{opt})$, and set $D_i=y_i^2-(y_i-X_i\hat\be)^2$ {\color{black}for $i=n+1,\ldots,n+N$.} Conditional on $\mathcal T$, the out-of-sample observations are independent and
\(\E(y_i^2\mid\mathcal T)=\sigma_{\ep}^2+\be_0^\top\Sigma_2\be_0\) and
\(\E(D_i\mid\mathcal T)=-\tau^2\Delta(\hat\be)/c_n\).
The closed-form Ridge expression, Lemmas~\ref{C_le2} and \ref{le_extreme_eigen}, and the bounded eigenvalues give $\|\hat\be\|^2=O_{\mathrm P}(\tau^2/c_n)$; hence conditional fourth-moment bounds yield
\(\operatorname{Var}(D_i\mid\mathcal T)=O_{\mathrm P}(\tau^2/c_n)\) and
\(\operatorname{Var}(y_i^2\mid\mathcal T)=O_{\mathrm P}(1)\).
\Academic{Assumption~\ref{asp_Sigma}(\ref{asp_Sigma_s2}) and Lemma~\ref{C_le2} give $\be_0^\top\Sigma_2\be_0=\tau\sigma_x^2\sigma_{\be}^2+o_{\mathrm P}(\tau)$}, while Theorem~\ref{th1_weak}, applicable because $n\tau\to\infty$ and $\theta_1=1$, gives
$\Delta(\hat\be)=-\theta_2\sigma_x^4\sigma_{\be}^4\sigma_{\ep}^{-2}+o_{\mathrm P}(1)$.
Conditional Chebyshev's inequality and $\textcolor{black}{N}\tau^2/c_n^2\to\infty$ therefore give
\begin{align*}
\sum_{\textcolor{black}{i=n+1}}^{\textcolor{black}{n+N}}y_i^2
&=\textcolor{black}{N}(\sigma_{\ep}^2+\tau\sigma_x^2\sigma_{\be}^2)+o_{\mathrm P}(\textcolor{black}{N}\tau),\\
\sum_{\textcolor{black}{i=n+1}}^{\textcolor{black}{n+N}}D_i
&=\textcolor{black}{N}\frac{\tau^2}{c_n}\theta_2\sigma_x^4\sigma_{\be}^4\sigma_{\ep}^{-2}\{1+o_{\mathrm P}(1)\}.
\end{align*}
Consequently,
$R^2_{\mathrm{oos}}=\sum_{\textcolor{black}{i=n+1}}^{\textcolor{black}{n+N}}D_i/\sum_{\textcolor{black}{i=n+1}}^{\textcolor{black}{n+N}}y_i^2
=c_n^{-1}\theta_2(R^2)^2\{1+o_{\mathrm P}(1)\}
=p^{-1}n\theta_2(R^2)^2\{1+o_{\mathrm P}(1)\}$, where the second equality follows from the definition of $R^2$ and $\tau\to0$.
\end{proof}

\subsection{Proof of Theorem~\ref{th:}}
\begin{proof}
\PresubRevision{Let $\hat{\be}:=\hat{\be}(\lambda_n)$ be the estimator in \eqref{eqn:newridge} and $A_W:=(W^\top W)^{-1}W^\top$.}
The benchmark prediction error is
\begin{align*}
y^{new} - \hat{y}_b^{new} =& (w^{new})^\top \gamma_0 + (x^{new})^\top \beta_0 + \varepsilon^{new} - (w^{new})^\top A_W(W \gamma_0 + X \be_0 + \varepsilon)\\
=& ((u^{new})^\top - (w^{new})^\top A_WU )\be_0 + (\varepsilon^{new} - (w^{new})^\top A_W\varepsilon).
\end{align*}
For Ridge,
\begin{align*}
y^{new} - \hat{y}^{new}
&=((u^{new})^\top - (w^{new})^\top A_WU )(\be_0-\hat{\be})
+(\varepsilon^{new} - (w^{new})^\top A_W\varepsilon).
\end{align*}
Thus the risk difference $\E\left[ (y^{new} - \hat{y}^{new})^2 | \mathcal{I}\right]-\E \left[(y^{new} - \hat{y}_b^{new})^2 | \mathcal{I}\right]$ equals \begin{align*}
&\E \left[ \left ((u^{new})^\top - (w^{new})^\top A_WU )(\be_0-\hat{\be}) \right)^2 |\mathcal{I}\right]
-\E \left[ \left ((u^{new})^\top - (w^{new})^\top A_WU )\be_0 \right)^2 |\mathcal{I}\right]\\
&\quad-2 \E \left[((u^{new})^\top - (w^{new})^\top A_WU )\hat{\be} (\varepsilon^{new} - (w^{new})^\top A_W\varepsilon)| \mathcal{I}\right]\\*:=&S_1-S_2-S_3.
\end{align*}
For $S_1$, note that $\hat{\be}=n^{-1}(n^{-1}X^\top \mathcal{M}_{W} X+n^{-1}p\tau^{-1}\lambda \I )^{-1}X^\top \mathcal{M}_{W} ( U\be_0+\ep).$
Define $R_{X}=(n^{-1}X^\top \mathcal{M}_{W} X+n^{-1}p\tau^{-1}\lambda \I )^{-1}$. {Since $\mathcal M_WX=\mathcal M_WU$, we also have
$R_X=R_U:=(n^{-1}U^\top\mathcal M_WU+n^{-1}p\tau^{-1}\lambda\I)^{-1}$. Moreover,
$\operatorname{Tr}(W^\top W)^{-1}=O_{\mathrm P}(d/n)=o_{\mathrm P}(p^{-1}n\tau)$.} By direct calculations, we have
\begin{align}
&\E\left[ \{(w^{new})^\top A_WU \hat{\be}\}^2 | \mathcal{I}\right] {\lesssim} \|A_WU \hat{\be}\|^2\notag\\
\le& 2n^{-2}\|A_WU R_{X}X^\top \mathcal{M}_{W}U\be_0 \|^2+2n^{-2}\|A_WU R_{X}X^\top \mathcal{M}_{W}\ep \|^2.\label{eqn:tech7}
\end{align}
For the second term in \eqref{eqn:tech7} and fixed $\lambda>0$,
{
\begin{align*}
\|R_XX^\top\mathcal M_WXR_X\|
&=\|R_UU^\top\mathcal M_WUR_U\|
=n\max_j\frac{t_j}{(t_j+a_n)^2}
\le \frac{n\|A_n\|}{a_n^2}
=O_{\mathrm P}(p^{-1}n^2\tau^2),
\end{align*}
}{where $A_n=n^{-1}U^\top\mathcal M_WU$, $a_n=n^{-1}p\tau^{-1}\lambda$, and $\{t_j\}$ are the eigenvalues of $A_n$; the final bound follows from $\|A_n\|=O_{\mathrm P}(1+c_n)$ and $c_n$ being bounded away from zero.} Lemma~\ref{C_le2} and $\operatorname{Tr}(AB)\leq \norm{A} \operatorname{Tr}(B)$ for $A=A^\top$, $B\geq0$ give
\begin{align*}
&n^{-2}\|A_WU R_{X}X^\top \mathcal{M}_{W}\ep \|^2\\
{\lesssim_{\mathrm{P}}}  & n^{-2}\operatorname{Tr} ((W^\top W)^{-1}W^\top U  R_{X}X^\top \mathcal{M}_{W} XR_{X} U^\top  W (W^\top W)^{-1} )\\
=&n^{-2}\operatorname{Tr} (R_{X}X^\top \mathcal{M}_{W} X R_{X} U^\top  W (W^\top W)^{-2}W^\top U   )\\
\le & n^{-2} \|R_{X}X^\top \mathcal{M}_{W} X R_{X} \| \operatorname{Tr} ( U^\top  W (W^\top W)^{-2}W^\top U)\\
\lesssim_{\mathrm{P}} & p^{-1}\tau^2 \operatorname{Tr} ( U^\top  W (W^\top W)^{-2}W^\top U) \le p^{-1}\tau^2 \|U^\top U\|\operatorname{Tr} ( (W^\top W)^{-1} ) =o_{\mathrm P}(p^{-1}n \tau^3).
\end{align*}
{For the first term in \eqref{eqn:tech7}, conditioning on $(W,U)$ and using $\E(\be_0\be_0^\top)=(\tau\sigma_{\be}^2/p)\I$ gives
\[
n^{-2}\|A_WUR_UU^\top\mathcal M_WU\be_0\|^2
=O_{\mathrm P}\!\left\{\frac{\tau}{pn^2}\|A_WU\|_{\mathrm F}^2
\|R_UU^\top\mathcal M_WU\|^2\right\}
=o_{\mathrm P}(p^{-1}n\tau^3),
\]
because $\|A_WU\|_{\mathrm F}^2=O_{\mathrm P}(c_nd)=o_{\mathrm P}(n\tau)$ and
$\|R_UU^\top\mathcal M_WU\|=O_{\mathrm P}(n\tau)$.}
Hence
\begin{align}
\E\left[ \{(w^{new})^\top A_WU \hat{\be}\}^2 | \mathcal{I}\right] = o_{\mathrm P}(p^{-1}n \tau^3).\label{eqn:tech7.5}
\end{align}
{Lemma~\ref{C_le2}, the bounded spectral norm of $\E w^{new}(w^{new})^\top$, and the eigenvalue bounds give
\begin{align}
\E\left[\{(w^{new})^\top A_WU\be_0\}^2\mid\mathcal I\right]
&\lesssim\|A_WU\be_0\|^2
=O_{\mathrm P}\!\left(\|\Sigma_2^{1/2}\be_0\|^2
\|A_W\Sigma_1^{1/2}\|_{\mathrm F}^2\right)\notag\\
&=O_{\mathrm P}\!\left(\tau\operatorname{Tr}(W^\top W)^{-1}\right)
=o_{\mathrm P}(p^{-1}n\tau^2).\label{eqn:tech8}
\end{align}
}With \eqref{eqn:tech7.5} and {\eqref{eqn:tech8}}, $\E\left[ \{(w^{new})^\top A_WU (\be_0-\hat{\be})\}^2 | \mathcal{I}\right]=o_{\mathrm P}(p^{-1}n \tau^2)$.
Independence of $u^{new}$ from $\mathcal{I}$ and $w^{new}$ gives
{$\E[\{(u^{new})^\top(\be_0-\hat\be)\}\{(w^{new})^\top A_WU(\be_0-\hat\be)\}\mid\mathcal I]=0$.}
Hence
$$S_1=\E \left[((u^{new})^\top (\be_0-\hat{\be}) )^2|\mathcal{I}\right]+o_{\mathrm P}(p^{-1}n \tau^2)= \| \Sigma^{1/2}_{2}  (\be_0-\hat{\be})\|^2+o_{\mathrm P}(p^{-1}n \tau^2).$$
{The same calculation with $\hat\be=0$ gives $S_2= \E [\{(u^{new})^\top \be_0\}^2|\mathcal{I}]+o_{\mathrm P}(p^{-1}n \tau^2) = \| \Sigma^{1/2}_{2}  \be_0\|^2+o_{\mathrm P}(p^{-1}n \tau^2)$.}
Finally we bound $S_3$. The zero means and independence of $u^{new}$ and $\varepsilon^{new}$ eliminate the other cross terms. {Conditioning on $W$ and applying Markov's inequality also gives
$\|A_W\ep\|=O_{\mathrm P}[\{\operatorname{Tr}(W^\top W)^{-1}\}^{1/2}]$.} Hence, by \eqref{eqn:tech7.5} and the Cauchy--Schwarz inequality,
\begin{align*}
|S_3|&=\Big|2\E \left[(w^{new})^\top A_WU \hat{\be}\,(w^{new})^\top A_W\varepsilon| \mathcal{I}\right]\Big|\\
&\le 2\left(\E \left[ \{(w^{new})^\top A_WU \hat{\be}\}^2| \mathcal{I}\right]\right)^{1/2} \left( \E\left[ \{(w^{new})^\top A_W\varepsilon\}^2 | \mathcal{I}\right] \right)^{1/2}\\
&{=o_{\mathrm P}(p^{-1/2}n^{1/2}\tau^{3/2})
\,O_{\mathrm P}\!\left[\{\operatorname{Tr}(W^\top W)^{-1}\}^{1/2}\right]}
=o_{\mathrm P}(p^{-1}n\tau^2).
\end{align*}
In sum, we have $S_1-S_2-S_3=\| \Sigma^{1/2}_{2}  (\be_0-\hat{\be})\|^2- \| \Sigma^{1/2}_{2}  \be_0\|^2+o_{\mathrm P}(p^{-1}n \tau^2).$
We next prove
\begin{align}\label{eqn:alphastar}
pn^{-1}\tau^{-2}(\|\Sigma^{{1}/{2}}_2(\hat{\be}-\be_0)\|^2-\|\Sigma^{{1}/{2}}_2\be_0\|^2)\pto\alpha^*.
\end{align}
{Since $d\ge1$ and $d=o(n^2p^{-1}\tau)$ imply $n\tau\to\infty$, Theorem~\ref{th1_weak} applies to
$\widetilde{\be}:=n^{-1}\widetilde R_UU^\top(U\be_0+\ep)$, where
$\widetilde R_U=(n^{-1}U^\top U+n^{-1}p\tau^{-1}\lambda\I)^{-1}$, and proves \eqref{eqn:alphastar} with $\hat\be$ replaced by $\widetilde\be$. Theorem~\ref{th1_weak} and Lemmas~\ref{C_le2} and~\ref{le:mixed} give
$\|\widetilde\be-\be_0\|=O_{\mathrm P}(\tau^{1/2})$ and
$\|\hat\be-\widetilde\be\|^2=o_{\mathrm P}(n^2p^{-2}\tau^3)$, so
\[
\left|\|\Sigma_2^{1/2}(\hat\be-\be_0)\|^2-\|\Sigma_2^{1/2}(\widetilde\be-\be_0)\|^2\right|
\le C\|\widetilde\be-\be_0\|\,\|\hat\be-\widetilde\be\|+C\|\hat\be-\widetilde\be\|^2
=o_{\mathrm P}(np^{-1}\tau^2),
\]
where the last equality uses $np^{-1}\tau\to0$. This proves \eqref{eqn:alphastar}.}
{\color{GreenRevision}
{For expected relative error,} write $C_w=A_W^\top\E[w^{new}(w^{new})^\top]A_W$.
The benchmark assumptions give $\operatorname{rank}(C_w)\le d$
and $\|C_w\|\le C/n$ almost surely.
Conditional on $W$, apply the expectation calculation in
Section~\ref{pf_th1_weak} with $S_n$, $\gamma_n$, and $M_n$
replaced by $A_n$, $a_n$, and $R_U$, respectively.
Its moment bounds remain uniform in $W$. The leading row traces
$\operatorname{Tr}(\mathcal M_W\Sigma_1)$ and
$\operatorname{Tr}(\mathcal M_W\Sigma_\ep\mathcal M_W\Sigma_1)$
differ from the original traces by $O(d)=o(n)$, giving
\[
 \frac{p}{n\tau^2}\E\left[
 \|\Sigma_2^{1/2}(\hat\be-\be_0)\|^2
 -\|\Sigma_2^{1/2}\be_0\|^2\right]\longrightarrow\alpha^*.
\]
The remaining unnormalized expected error difference is
\begin{align*}
 R_W=\E\bigg[&
 \frac{\tau\sigma_\be^2}{p}\operatorname{Tr}
 \{U^\top C_wU(a_n^2R_U^2-\I)\}
 -\frac2n\operatorname{Tr}(C_wUR_UU^\top\mathcal M_W\Sigma_\ep)\\
 &+\frac1{n^2}\operatorname{Tr}(U^\top C_wUR_UU^\top\mathcal M_W
                     \Sigma_\ep\mathcal M_WUR_U)\bigg].
\end{align*}
Here $\E\operatorname{Tr}(U^\top C_wU)=O(dp/n)$,
$0\preceq a_n^2R_U^2\preceq\I$, and
$R_UU^\top\mathcal M_WUR_U\preceq n(4a_n)^{-1}\I$.
The first and third terms are therefore $O(\tau d/n)$.
For the middle term, independence of $U$ and $W$ gives
\[
 0\preceq\frac1n\E[UR_UU^\top\mid W]
 \preceq\frac{\operatorname{Tr}(\Sigma_2)}{na_n}\Sigma_1,
\]
so its absolute value is at most
$C\tau\E\operatorname{Tr}(C_w)=O(\tau d/n)$ as well.
Thus $pR_W/(n\tau^2)=O(pd/(n^2\tau))=o(1)$, giving $p(n\tau^2)^{-1}\E(S_1-S_2-S_3)\longrightarrow\alpha^*$.
}
\end{proof}
{\color{RevisionColor}
\subsection{Proof of Theorem~\ref{th:rct_power}}\label{pf:rct_power}
\begin{proof}
Lemma~\ref{lem:rct_normal} in Online Appendix \ref{app:B} proves the risk identities and the conditional normal approximation. {\color{black}The OLS influence function is $\iota^\top Q^{-1}D_i e_{A,i}$, whose conditional variance is $\kappa_\iota S_A$ by randomization. Hence $\operatorname{Avar}(\hat\theta_A\mid\mathcal T)=\kappa_\iota S_A/N$, and \eqref{eq:rct_loss_main} gives \eqref{eq:rct_avar}.}

Let $\pi_A(h)$ denote the conditional rejection probability in \eqref{eq:rct_size}, and define $g_h(s):=1-\Phi(z_{1-\alpha/2}-|h|/\sqrt{\kappa_\iota s})+\Phi(-z_{1-\alpha/2}-|h|/\sqrt{\kappa_\iota s})$. The lemma gives $\pi_A(h)=g_h(S_A)+O_{\mathrm P}(N^{-1/2})$.
\NewRevision{Writing $a_0:=|h|/\sqrt{\kappa_\iota S_0}$, differentiation gives}
{\color{GreenRevision}
\[
C_\alpha(h):=-g_h'(S_0)
=\frac{|h|}{2\sqrt{\kappa_\iota}\,S_0^{3/2}}
\big[\phi(z_{1-\alpha/2}-a_0)-\phi(z_{1-\alpha/2}+a_0)\big].
\]
}

Write $b_n:=n\tau^2/p$. Assumption~\ref{asp:rct_power}(b) gives $S_A=S_0+b_n\Delta(\hat\be_A)$, $\max_A|\Delta(\hat\be_A)|=O_{\mathrm P}(1)$, and $b_n\to0$. With probability tending to one, all $S_A$ lie in a fixed compact subset of $(0,\infty)$, where $g_h''$ is bounded. Taylor expansion and $N^{-1/2}=o(b_n)$ give, \NewRevision{uniformly over $A\in\{r,l\}$,} $\pi_A(h)=g_h(S_0)-b_n C_\alpha(h)\Delta(\hat\be_A)+o_{\mathrm P}(b_n)$.
At $h=0$, $g_0\equiv\alpha$ and $C_\alpha(0)=0$, proving \eqref{eq:rct_size}. For fixed $h\ne0$, subtracting the expansions and dividing by $b_n$ proves \eqref{eq:rct_power}. Compactness of $(S_0,\kappa_\iota)$ gives $C_\alpha(h)\ge c_h>0$ for $h\ne0$. This covers any admissible pair, including zero.
\end{proof}
}

\endgroup
\end{appendix}

\end{document}

%% file: revision_colors.tex
\newif\ifshowchanges
\showchangestrue
\definecolor{RevisionInk}{RGB}{255,0,0}
\ifshowchanges
  \colorlet{RevisionColor}{RevisionInk}
\else
  \colorlet{RevisionColor}{black}
\fi
\newcommand{\Revision}[1]{{\color{RevisionColor}#1}}
\AtBeginDocument{\pdfstringdefDisableCommands{\def\Revision#1{#1}}}
\colorlet{XIUcol}{RevisionColor}
\colorlet{SLIMcol}{RevisionColor}
\colorlet{REVcol}{RevisionColor}
\colorlet{DAYcol}{RevisionColor}
\colorlet{REVIEWcol}{RevisionColor}
\colorlet{PROOFcol}{RevisionColor}
\colorlet{STYLEcol}{RevisionColor}
\colorlet{EMPcol}{RevisionColor}
\colorlet{DPLcol}{RevisionColor}
\colorlet{OLScol}{RevisionColor}
\colorlet{Purple}{RevisionColor}
\colorlet{Change}{RevisionColor}
\colorlet{ChangeQuote}{RevisionColor}

%% file: accepted_revision_colors.tex
\colorlet{RevisionColor}{black}
\colorlet{GreenRevision}{black}
\colorlet{XIUcol}{black}
\colorlet{SLIMcol}{black}
\colorlet{REVcol}{black}
\colorlet{DAYcol}{black}
\colorlet{REVIEWcol}{black}
\colorlet{PROOFcol}{black}
\colorlet{STYLEcol}{black}
\colorlet{EMPcol}{black}
\colorlet{DPLcol}{black}
\colorlet{OLScol}{black}
\colorlet{Purple}{black}
\colorlet{Change}{black}
\colorlet{ChangeQuote}{black}
\renewcommand{\FinalRevision}[1]{{\color{black}#1}}

\input{presubmission_bibliography_highlight}

%% file: main.bbl
\begin{thebibliography}{}

\bibitem[\protect\citeauthoryear{Armand, Coutts, Vicente, and Vilela}{Armand
  et~al.}{2020}]{Armand:2020}
Armand, A., A.~Coutts, P.~C. Vicente, and I.~Vilela (2020).
\newblock Does information break the political resource curse? {E}xperimental
  evidence from {M}ozambique.
\newblock {\em American Economic Review\/}~{\em 110\/}(11), 3431--53.

\bibitem[\protect\citeauthoryear{Barro and Lee}{Barro and
  Lee}{1994}]{BARRO19941}
Barro, R.~J. and J.-W. Lee (1994).
\newblock Sources of economic growth.
\newblock {\em Carnegie-Rochester Conference Series on Public Policy\/}~{\em
  40}, 1--46.

\bibitem[\protect\citeauthoryear{Bartlett, Long, Lugosi, and Tsigler}{Bartlett
  et~al.}{2020}]{Bartlett:linear}
Bartlett, P.~L., P.~M. Long, G.~Lugosi, and A.~Tsigler (2020).
\newblock Benign overfitting in linear regression.
\newblock {\em Proceedings of the National Academy of Sciences\/}~{\em
  117\/}(48), 30063--30070.

\bibitem[\protect\citeauthoryear{Bayati and Montanari}{Bayati and
  Montanari}{2012}]{Bayati:2012}
Bayati, M. and A.~Montanari (2012).
\newblock The lasso risk for {Gaussian} matrices.
\newblock {\em IEEE Transactions on Information Theory\/}~{\em 58\/}(4),
  1997--2017.

\bibitem[\protect\citeauthoryear{Belloni, Chernozhukov, and Hansen}{Belloni
  et~al.}{2014}]{Belloni2:2013}
Belloni, A., V.~Chernozhukov, and C.~Hansen (2014).
\newblock {Inference on Treatment Effects after Selection among
  High-Dimensional Controls}.
\newblock {\em The Review of Economic Studies\/}~{\em 81\/}(2), 608--650.

\bibitem[\protect\citeauthoryear{Belloni, Chernozhukov, and Hansen}{Belloni
  et~al.}{2013}]{belloni:2013}
Belloni, A., V.~Chernozhukov, and C.~B. Hansen (2013).
\newblock Inference for high-dimensional sparse econometric models.
\newblock In D.~Acemoglu, M.~Arellano, and E.~Dekel (Eds.), {\em Advances in
  Economics and Econometrics: Tenth World Congress}, Volume~3 of {\em
  Econometric Society Monographs}, pp.\  245--295. Cambridge: Cambridge
  University Press.

\bibitem[\protect\citeauthoryear{Berger}{Berger}{1985}]{berger1985statistical}
Berger, J. (1985).
\newblock {\em Statistical Decision Theory and Bayesian Analysis}.
\newblock Springer Series in Statistics. Springer.

\bibitem[\protect\citeauthoryear{Bickel, Ritov, and Tsybakov}{Bickel
  et~al.}{2009}]{Peter:2009}
Bickel, P.~J., Y.~Ritov, and A.~B. Tsybakov (2009).
\newblock {Simultaneous analysis of Lasso and Dantzig selector}.
\newblock {\em The Annals of Statistics\/}~{\em 37\/}(4), 1705 -- 1732.

\bibitem[\protect\citeauthoryear{Bloniarz, Liu, Zhang, Sekhon, and Yu}{Bloniarz
  et~al.}{2016}]{Bloniarz:2016}
Bloniarz, A., H.~Liu, C.-H. Zhang, J.~S. Sekhon, and B.~Yu (2016).
\newblock Lasso adjustments of treatment effect estimates in randomized
  experiments.
\newblock {\em Proceedings of the National Academy of Sciences\/}~{\em
  113\/}(27), 7383--7390.

\bibitem[\protect\citeauthoryear{Campbell and Thompson}{Campbell and
  Thompson}{2008}]{Campbell:2007}
Campbell, J.~Y. and S.~B. Thompson (2008).
\newblock Predicting excess stock returns out of sample: Can anything beat the
  historical average?
\newblock {\em The Review of Financial Studies\/}~{\em 21\/}(4), 1509--1531.

\bibitem[\protect\citeauthoryear{Celentano, Montanari, and Wei}{Celentano
  et~al.}{2023}]{weiyuting:2023}
Celentano, M., A.~Montanari, and Y.~Wei (2023).
\newblock The lasso with general {Gaussian} designs with applications to
  hypothesis testing.
\newblock {\em The Annals of Statistics\/}~{\em 51\/}(5), 2194--2220.

\bibitem[\protect\citeauthoryear{Chen and Pan}{Chen and Pan}{2012}]{Pan:2012}
Chen, B. and G.~Pan (2012).
\newblock {Convergence of the largest eigenvalue of normalized sample
  covariance matrices when $p$ and $n$ both tend to infinity with their ratio
  converging to zero}.
\newblock {\em Bernoulli\/}~{\em 18\/}(4), 1405 -- 1420.

\bibitem[\protect\citeauthoryear{Chernozhukov, Chetverikov, Demirer, Duflo,
  Hansen, Newey, and Robins}{Chernozhukov et~al.}{2018}]{DML}
Chernozhukov, V., D.~Chetverikov, M.~Demirer, E.~Duflo, C.~Hansen, W.~Newey,
  and J.~Robins (2018, 02).
\newblock Double/debiased machine learning for treatment and structural
  parameters.
\newblock {\em The Econometrics Journal\/}~{\em 21\/}(1), C1--C68.

\bibitem[\protect\citeauthoryear{Dicker}{Dicker}{2016}]{LeeDicker:2016}
Dicker, L.~H. (2016).
\newblock {Ridge regression and asymptotic minimax estimation over spheres of
  growing dimension}.
\newblock {\em Bernoulli\/}~{\em 22\/}(1), 1 -- 37.

\bibitem[\protect\citeauthoryear{Dobriban and Wager}{Dobriban and
  Wager}{2018}]{Dobriban:2015}
Dobriban, E. and S.~Wager (2018).
\newblock {High-dimensional asymptotics of prediction: Ridge regression and
  classification}.
\newblock {\em The Annals of Statistics\/}~{\em 46\/}(1), 247 -- 279.

\bibitem[\protect\citeauthoryear{Donoho and Jin}{Donoho and
  Jin}{2004}]{DonohoJin:2004}
Donoho, D. and J.~Jin (2004).
\newblock {Higher criticism for detecting sparse heterogeneous mixtures}.
\newblock {\em The Annals of Statistics\/}~{\em 32\/}(3), 962 -- 994.

\bibitem[\protect\citeauthoryear{Donohue and Levitt}{Donohue and
  Levitt}{2001}]{Donohue:2001}
Donohue, III, J.~J. and S.~D. Levitt (2001).
\newblock {The Impact of Legalized Abortion on Crime}.
\newblock {\em The Quarterly Journal of Economics\/}~{\em 116\/}(2), 379--420.

\bibitem[\protect\citeauthoryear{Efron}{Efron}{2012}]{efron2012large}
Efron, B. (2012).
\newblock {\em Large-Scale Inference: Empirical Bayes Methods for Estimation,
  Testing, and Prediction}.
\newblock Institute of Mathematical Statistics Monographs. Cambridge University
  Press.

\bibitem[\protect\citeauthoryear{Efron, Hastie, Johnstone, and
  Tibshirani}{Efron et~al.}{2004}]{LARS}
Efron, B., T.~Hastie, I.~Johnstone, and R.~Tibshirani (2004).
\newblock {Least angle regression}.
\newblock {\em The Annals of Statistics\/}~{\em 32\/}(2), 407 -- 499.

\bibitem[\protect\citeauthoryear{Giannone, Lenza, and Primiceri}{Giannone
  et~al.}{2021}]{Giannone:2021}
Giannone, D., M.~Lenza, and G.~E. Primiceri (2021).
\newblock Economic predictions with big data: The illusion of sparsity.
\newblock {\em Econometrica\/}~{\em 89\/}(5), 2409--2437.

\bibitem[\protect\citeauthoryear{Gordon}{Gordon}{1988}]{Gordon1988}
Gordon, Y. (1988).
\newblock On {Milman}'s inequality and random subspaces which escape through a
  mesh in $\mathbb{R}^n$.
\newblock In {\em Geometric Aspects of Functional Analysis}, Berlin,
  Heidelberg, pp.\  84--106. Springer Berlin Heidelberg.

\bibitem[\protect\citeauthoryear{Gu, Kelly, and Xiu}{Gu
  et~al.}{2020}]{GKX:2020}
Gu, S., B.~Kelly, and D.~Xiu (2020).
\newblock {Empirical Asset Pricing via Machine Learning}.
\newblock {\em The Review of Financial Studies\/}~{\em 33\/}(5), 2223--2273.

\bibitem[\protect\citeauthoryear{Hall and Jin}{Hall and
  Jin}{2010}]{HallJin:2010}
Hall, P. and J.~Jin (2010).
\newblock {Innovated higher criticism for detecting sparse signals in
  correlated noise}.
\newblock {\em The Annals of Statistics\/}~{\em 38\/}(3), 1686 -- 1732.

\bibitem[\protect\citeauthoryear{Hastie, Montanari, Rosset, and
  Tibshirani}{Hastie et~al.}{2022}]{Montanari:2022}
Hastie, T., A.~Montanari, S.~Rosset, and R.~J. Tibshirani (2022).
\newblock {Surprises in high-dimensional ridgeless least squares
  interpolation}.
\newblock {\em The Annals of Statistics\/}~{\em 50\/}(2), 949 -- 986.

\bibitem[\protect\citeauthoryear{Hoerl and Kennard}{Hoerl and
  Kennard}{1970}]{Hoerl:1970}
Hoerl, A.~E. and R.~W. Kennard (1970).
\newblock Ridge regression: Biased estimation for nonorthogonal problems.
\newblock {\em Technometrics\/}~{\em 12\/}(1), 55--67.

\bibitem[\protect\citeauthoryear{Koles{\'a}r, M{\"u}ller, and
  Roelsgaard}{Koles{\'a}r et~al.}{2026}]{Muller:2024}
Koles{\'a}r, M., U.~K. M{\"u}ller, and S.~T. Roelsgaard (2026).
\newblock The fragility of sparsity.

\bibitem[\protect\citeauthoryear{LeJeune, Javadi, and Baraniuk}{LeJeune
  et~al.}{2020}]{lejeune2020implicit}
LeJeune, D., H.~Javadi, and R.~Baraniuk (2020).
\newblock The implicit regularization of ordinary least squares ensembles.
\newblock In {\em International Conference on Artificial Intelligence and
  Statistics}, pp.\  3525--3535. PMLR.

\bibitem[\protect\citeauthoryear{Liang and Sur}{Liang and
  Sur}{2022}]{tengyuan:2022}
Liang, T. and P.~Sur (2022).
\newblock {A precise high-dimensional asymptotic theory for boosting and
  minimum-${\ell _{1}}$-norm interpolated classifiers}.
\newblock {\em The Annals of Statistics\/}~{\em 50\/}(3), 1669 -- 1695.

\bibitem[\protect\citeauthoryear{List, Muir, and Sun}{List
  et~al.}{2025}]{ListMuirSun:2025}
List, J.~A., I.~Muir, and G.~Sun (2025).
\newblock Using machine learning for efficient flexible regression adjustment
  in economic experiments.
\newblock {\em Econometric Reviews\/}~{\em 44\/}(1), 2--40.

\bibitem[\protect\citeauthoryear{McCracken and Ng}{McCracken and
  Ng}{2016}]{Macro1data}
McCracken, M.~W. and S.~Ng (2016).
\newblock {FRED-MD}: A monthly database for macroeconomic research.
\newblock {\em Journal of Business \& Economic Statistics\/}~{\em 34\/}(4),
  574--589.

\bibitem[\protect\citeauthoryear{Mei, Misiakiewicz, and Montanari}{Mei
  et~al.}{2022}]{RandomFeature:Montanari}
Mei, S., T.~Misiakiewicz, and A.~Montanari (2022).
\newblock Generalization error of random feature and kernel methods:
  Hypercontractivity and kernel matrix concentration.
\newblock {\em Applied and Computational Harmonic Analysis\/}~{\em 59}, 3--84.

\bibitem[\protect\citeauthoryear{Miolane and Montanari}{Miolane and
  Montanari}{2021}]{Montanari:cv}
Miolane, L. and A.~Montanari (2021).
\newblock {The distribution of the Lasso: Uniform control over sparse balls and
  adaptive parameter tuning}.
\newblock {\em The Annals of Statistics\/}~{\em 49\/}(4), 2313 -- 2335.

\bibitem[\protect\citeauthoryear{Newey}{Newey}{1991}]{Whitney:1991}
Newey, W.~K. (1991).
\newblock Uniform convergence in probability and stochastic equicontinuity.
\newblock {\em Econometrica\/}~{\em 59\/}(4), 1161--1167.

\bibitem[\protect\citeauthoryear{Newey and Smith}{Newey and
  Smith}{2004}]{NeweySmith:2004}
Newey, W.~K. and R.~J. Smith (2004).
\newblock Higher order properties of {GMM} and generalized empirical likelihood
  estimators.
\newblock {\em Econometrica\/}~{\em 72\/}(1), 219--255.

\bibitem[\protect\citeauthoryear{Robbins}{Robbins}{1964}]{Robbins:1964}
Robbins, H. (1964).
\newblock {The Empirical Bayes Approach to Statistical Decision Problems}.
\newblock {\em The Annals of Mathematical Statistics\/}~{\em 35\/}(1), 1 -- 20.

\bibitem[\protect\citeauthoryear{Rothenberg}{Rothenberg}{1984}]{Rothenberg:1984}
Rothenberg, T.~J. (1984).
\newblock Approximating the distributions of econometric estimators and test
  statistics.
\newblock In Z.~Griliches and M.~D. Intriligator (Eds.), {\em Handbook of
  Econometrics}, Volume~2, Chapter~15, pp.\  881--935. Elsevier.

\bibitem[\protect\citeauthoryear{Stock and Watson}{Stock and
  Watson}{2002}]{stockwatson:2002}
Stock, J.~H. and M.~W. Watson (2002).
\newblock Forecasting using principal components from a large number of
  predictors.
\newblock {\em Journal of the American Statistical Association\/}~{\em
  97\/}(460), 1167--1179.

\bibitem[\protect\citeauthoryear{Su, Bogdan, and Cand{\`e}s}{Su
  et~al.}{2017}]{Weijie:2017}
Su, W., M.~Bogdan, and E.~Cand{\`e}s (2017).
\newblock False discoveries occur early on the lasso path.
\newblock {\em The Annals of Statistics\/}~{\em 45\/}(5), 2133--2150.

\bibitem[\protect\citeauthoryear{Thrampoulidis, Abbasi, and
  Hassibi}{Thrampoulidis et~al.}{2018}]{Babak:2018}
Thrampoulidis, C., E.~Abbasi, and B.~Hassibi (2018).
\newblock Precise error analysis of regularized {$M$}-estimators in high
  dimensions.
\newblock {\em IEEE Transactions on Information Theory\/}~{\em 64\/}(8),
  5592--5628.

\bibitem[\protect\citeauthoryear{Thrampoulidis, Oymak, and
  Hassibi}{Thrampoulidis et~al.}{2015}]{pmlr-v40-Thrampoulidis15}
Thrampoulidis, C., S.~Oymak, and B.~Hassibi (2015).
\newblock Regularized linear regression: A precise analysis of the estimation
  error.
\newblock In {\em Proceedings of The 28th Conference on Learning Theory},
  Volume~40 of {\em Proceedings of Machine Learning Research}, Paris, France,
  pp.\  1683--1709. PMLR.

\bibitem[\protect\citeauthoryear{Tsigler and Bartlett}{Tsigler and
  Bartlett}{2023}]{Bartlett:2023}
Tsigler, A. and P.~L. Bartlett (2023).
\newblock Benign overfitting in ridge regression.
\newblock {\em Journal of Machine Learning Research\/}~{\em 24\/}(123), 1--76.

\bibitem[\protect\citeauthoryear{Velez}{Velez}{2026}]{Velez:2026crossfitting}
Velez, A. (2026).
\newblock Debiased machine learning with many cross-fitting folds.
\newblock Working paper, Cornell University.

\bibitem[\protect\citeauthoryear{Wager, Du, Taylor, and Tibshirani}{Wager
  et~al.}{2016}]{Wager:2016}
Wager, S., W.~Du, J.~Taylor, and R.~J. Tibshirani (2016).
\newblock High-dimensional regression adjustments in randomized experiments.
\newblock {\em Proceedings of the National Academy of Sciences\/}~{\em
  113\/}(45), 12673--12678.

\bibitem[\protect\citeauthoryear{Wainwright}{Wainwright}{2019}]{wainwright2019high}
Wainwright, M. (2019).
\newblock {\em High-Dimensional Statistics: A Non-Asymptotic Viewpoint}.
\newblock Cambridge Series in Statistical and Probabilistic Mathematics.
  Cambridge University Press.

\bibitem[\protect\citeauthoryear{Wang, Weng, and Maleki}{Wang
  et~al.}{2020}]{Arian:2020}
Wang, S., H.~Weng, and A.~Maleki (2020).
\newblock {Which bridge estimator is the best for variable selection?}
\newblock {\em The Annals of Statistics\/}~{\em 48\/}(5), 2791 -- 2823.

\bibitem[\protect\citeauthoryear{Welch and Goyal}{Welch and
  Goyal}{2008}]{Goyal:2008}
Welch, I. and A.~Goyal (2008).
\newblock {A Comprehensive Look at The Empirical Performance of Equity Premium
  Prediction}.
\newblock {\em The Review of Financial Studies\/}~{\em 21\/}(4), 1455--1508.

\end{thebibliography}
